\documentclass[12pt]{article}
\usepackage[a4paper,margin=25mm]{geometry}
\usepackage{amsmath,amssymb,graphicx,booktabs,array,longtable,url}
\usepackage{placeins}
\usepackage[hidelinks]{hyperref}
\hypersetup{unicode=true,pdfauthor={Jingyuan Tian, Shuhao Zhang, Xiaofei Liao},pdftitle={GenNova: Compute--State Disaggregation for Efficient LLM Serving},pdfsubject={},pdfkeywords={}}

\begin{document}
\title{\vspace{-30pt}GenNova: Compute--State Disaggregation\\for Efficient LLM Serving}
\author{Jingyuan Tian \qquad Shuhao Zhang \qquad Xiaofei Liao\\[4pt]
\small National Engineering Research Center for Big Data Technology and System\\[-3pt]
\small Services Computing Technology and System Lab\\[-3pt]
\small Cluster and Grid Computing Lab\\[-3pt]
\small School of Computer Science and Technology\\[-3pt]
\small Huazhong University of Science and Technology, Wuhan, 430074, China\\[2pt]
\small Corresponding author: Shuhao Zhang (\texttt{shuhao\_zhang@hust.edu.cn})}
\date{}
\maketitle\vspace{-18pt}
\begin{abstract}
Multi-turn language model serving must make session history available as users or tools return while keeping device memory free for active batches. We introduce compute--state (CS) disaggregation, which schedules computation and state maintenance independently. Each batch waits for its own state, and each copy remains allocated until its accesses finish. GenNova implements this design on Ascend using captured graphs and native transfers with shared state addressing. In paired tests on the same runtime, enabling CS increased throughput by geometric-mean factors of 1.33 at 64 sessions and 1.18 at 96, with longer first-token waits at 64. In 27 externally clocked runs, GenNova, vLLM and SGLang met the joint completion and latency target in nine, nine and six runs, respectively. GenNova led both baselines in throughput at all six concurrency settings on three of four models. The repaired Qwen runtime answered 9,576 of 12,032 MMLU-Pro questions correctly.
\end{abstract}
When a large language model (LLM) issues a tool call, it pauses generation for that session while the service retains its attention keys and values (KV cache) and, in hybrid models, recurrent state. Other sessions can use the accelerator during the wait. Keeping all histories resident leaves less memory for those active sessions, so a service may move inactive state to host memory or storage. When a tool returns, the runtime must restore that history while continuing to serve other requests.

Continuous batching improves device occupancy. Prefill--decode (PD) and attention--feed-forward (AF) disaggregation place phases and operators according to their resource demands~\cite{orca,sarathi,distserve,megascale-infer}. Asynchronous engines overlap host scheduling with device execution~\cite{nanoflow,vllm-mrv2,deepinfer}. For a runtime that preserves history across turns, the scheduling question is which work must wait for each state operation. Only batches that need the restored state have to wait for the transfer to finish. A device copy must stay allocated through the backup transfer and any other accesses. A storage writer can continue using the host copy after the device copy is released. Waiting for these operations at a common scheduling boundary can leave ready batches idle and retain memory past its last use.

We introduce \emph{compute--state (CS) disaggregation}, which lets the compute loop choose ready batches while the maintenance loop restores, backs up and reclaims session state. A completed restore makes its destination available for computation. The last access to a copy releases its memory for reuse. GenNova implements these rules on Ascend. Captured graphs and native transfer workers use a shared map of state locations and report their completions to the host. The design extends the separation of access and execution~\cite{smith-dae} to mutable history that persists across turns and moves between memory tiers.

To measure the effect of scheduling, we switched CS on and off in the same runtime with the model, numerical path and memory budgets fixed. Enabling CS increased throughput at 64 and 96 sessions. At 64 sessions it also increased the time to the first token. An engine can therefore deliver more tokens per second while returning a first token later. We examine both effects in retained-session replays and track how many sessions remain active when new work continues to arrive.

\section*{Results}\addcontentsline{toc}{section}{Results}
\subsection*{Scheduling computation around state readiness}
\begin{figure}[!htb]
\centering\includegraphics[width=\textwidth]{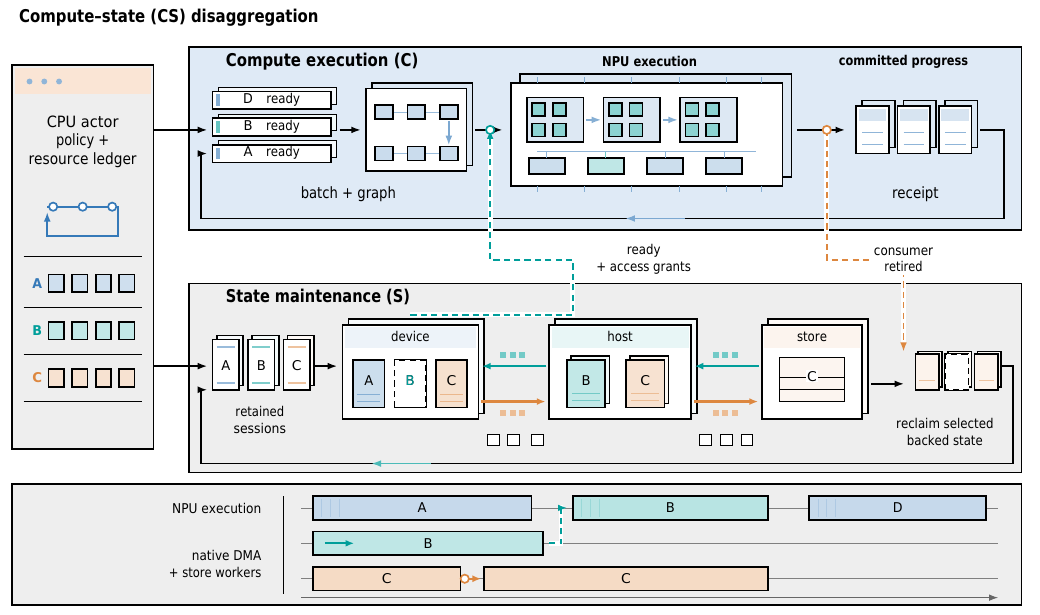}
\caption{Compute--state disaggregation. The host actor authorizes work and receives completions from the compute and maintenance loops. The timeline shows session A computing as B's state is restored and C's state is backed up.}
\label{fig:architecture}
\end{figure}

\addcontentsline{toc}{subsection}{Scheduling computation around state readiness}
Figure~\ref{fig:architecture} shows three sessions at different points in their lifetimes. A is ready to compute, B needs its history restored and C's history is being backed up. Computation for A can proceed during both transfers. B enters the ready set when its restore completes. C's device memory becomes reusable after the device-to-host (D2H) copy and any other device accesses finish, while a storage writer can still read the host copy.

The host coordinator, or \emph{actor}, tracks these events for each session. It admits requests, assigns state locations and authorizes accesses. Each session keeps its logical identity as its physical copies move. Completion events from device streams and native workers let the actor schedule the next ready batch and the next maintenance operation as memory and bandwidth permit.

\subsection*{State lifetime and graph continuation}
\begin{figure}[!htb]
\centering\includegraphics[width=\textwidth]{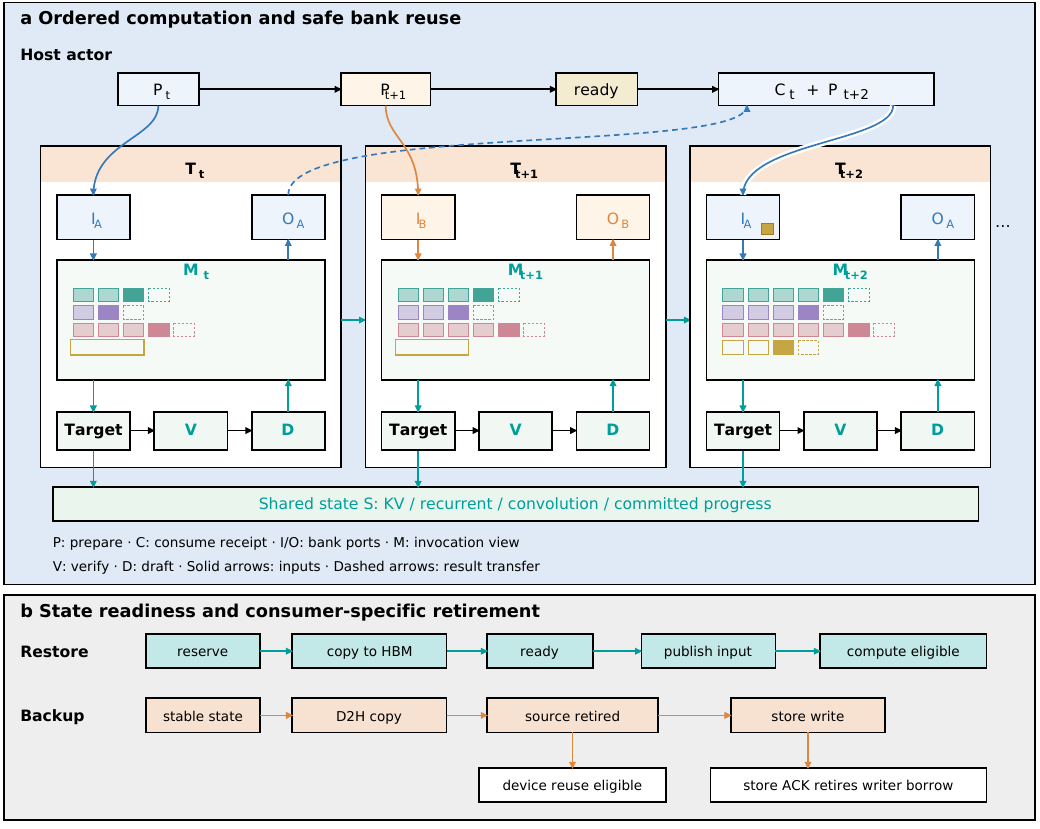}
\caption{Task execution and state dependencies. \textbf{a}, Successive invocations share persistent state $S$ and alternate temporary banks A/B. $P$, input preparation. $C$, receipt consumption. $V$, verification. $D$, drafting. Pale and solid blocks mark earlier and current history, dashed blocks mark growth, and gold frames mark reserved destinations. \textbf{b}, A completed restore enables computation. Device and host copies become reusable after their respective accesses finish.}
\label{fig:task-mechanisms}
\end{figure}

\addcontentsline{toc}{subsection}{State lifetime and graph continuation}
The actor needs to know which accesses protect each copy. It records them as \emph{leases} on the regions used by each operation (Fig.~\ref{fig:task-mechanisms}). A producer makes its output ready when its writes complete. In tensor-parallel restoration, the actor can admit a dependent batch once every participating rank has written its destination. When a D2H transfer completes it releases its lease on the device source. A store writer or host-to-device (H2D) transfer holds its own lease on the host copy. Each allocation becomes reusable when its last lease ends.

The same lifetime rule allows the host to prepare another graph while execution continues. In speculative decoding, each task commits the prefix accepted during verification, and its ordered successor derives positions and history selectors from that committed state on the device. The host can therefore select the next batch and its resource budget before learning the accepted length. Two alternating buffers, or \emph{banks}, hold inputs and results. Once a result is copied into an immutable host record, or \emph{receipt}, the bank is free for reuse. The actor can read the receipt and prepare a later task with another graph already submitted.

\begin{figure}[!htb]
\centering\includegraphics[width=\textwidth]{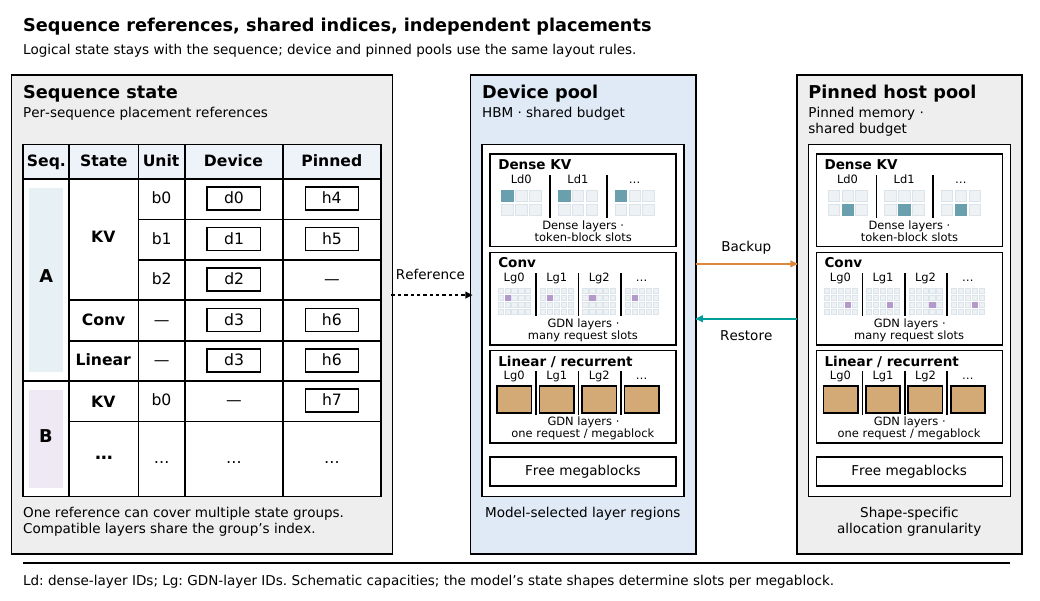}
\caption{Bookshelf Addressing. The same logical history can occupy device or pinned-host memory. Shared group and slot indices identify the portions used by both computation and transfer. Typed megablocks accommodate attention, convolutional and recurrent state at different allocation granularities. Repeated layer references select distinct positions within one request allocation. Arrows show address references and transfer directions; capacities are schematic.}
\label{fig:bookshelf}
\end{figure}

After a restore, graphs and transfer workers must agree on the location of the same logical history. \emph{Bookshelf Addressing} provides that mapping for device and pinned-host memory (Fig.~\ref{fig:bookshelf}). Typed allocation blocks, or \emph{megablocks}, group compatible layers. Attention history grows in token blocks, and convolutional and recurrent state use request-local units. Block and slot indices generate both the addresses for model computation and the ranges for direct memory access (DMA). The actor can then restore missing portions while leaving useful portions resident.

\subsection*{Checking state continuity}\addcontentsline{toc}{subsection}{Checking state continuity}
We checked the effect of queued execution by replaying the same recorded batch instructions with one or two outstanding compute invocations. The two settings used the same graphs, storage and input/output banks. Every output and state receipt matched on both ranks.

A matched-history test checked state after a move. Resident and restored execution agreed, including bitwise agreement at sampled checkpoints. Both first differed from cold execution at output token 15. A layer-0 replay reproduced the difference. Prefill rounded the recurrent state to BF16 while fused decode retained the incoming FP32 state. Supplementary Notes~22 and~31 report the copy timeline, state comparisons and later restoration checks.

\subsection*{Effect of independent scheduling}\addcontentsline{toc}{subsection}{Effect of independent scheduling}
We measured throughput and latency in the repaired Qwen runtime with CS enabled and disabled (Table~\ref{tab:mechanisms}). Both modes used the same model, numerical path and memory budgets. At each population, 64 or 96 sessions, we ran five pairs of fresh services sequentially on the same two Ascend 910B2 devices. The order of the two modes alternated. All 33,770 requests completed, yielding 6,514,220 output tokens. The geometric-mean throughput ratio (CS-on/off) was 1.327 at 64 sessions (95\% paired-log Student-$t$ interval [1.231, 1.431]) and 1.180 at 96 sessions ([1.130, 1.232]).

\begin{table}[!htb]
\centering\small
\begin{tabular}{@{}lrl@{}}
\toprule
Control & Ratio & Interval / range\\
\midrule
\multicolumn{3}{@{}l}{\emph{Live CS on/off (910B2 TP2, $n=5$ pairs)}}\\
64 sessions & 1.327 & [1.231, 1.431]\\
96 sessions & 1.180 & [1.130, 1.232]\\
\midrule
\multicolumn{3}{@{}l}{\emph{Fixed trajectory: one vs. two waves (910B2 TP2)}}\\
Short inputs & 1.230 & 1.225--1.309\\
Longer inputs & 1.137 & 1.134--1.141\\
\midrule
\multicolumn{3}{@{}l}{\emph{Native lanes: serial vs. concurrent (one A3)}}\\
Pinned restore, 4 replays & 1.637 & 1.636--1.638\\
Pinned restore, 16 replays & 1.432 & 1.431--1.435\\
Mmap restore, 4 replays & 2.331 & 2.331--2.343\\
Mmap restore, 16 replays & 1.703 & 1.700--1.707\\
\bottomrule
\end{tabular}

\caption{\textbf{Controlled effects of independent scheduling.} Live CS rows show geometric-mean CS-on/off throughput ratios and 95\% paired-log Student-$t$ intervals across five process pairs per population. Fixed-trajectory rows show median throughput ratios and ranges for two versus one outstanding invocation across three within-process pairs. Native rows show serial/concurrent completion-time ratios. Each condition uses three fresh processes, each with eleven timed pairs. The ranges are across process medians.}
\label{tab:mechanisms}
\end{table}

At 64 sessions, enabling CS reduced median request-average time per output token (TPOT) and increased p95 time to first token (TTFT) in every pair. All 20 arms missed the joint target of p95 TTFT at most 10~s and median TPOT at most 0.2~s. The pairs shared the recorded external-input suffixes and output lengths, and each service generated its own history for later turns. Methods gives the resource settings, and Supplementary Note~25 reports the individual pairs and earlier incomplete runs.

The fixed-trajectory replay measured the benefit of allowing a second invocation under identical work. Throughput increased by median factors of 1.230 for short inputs and 1.137 for longer inputs.

We tested overlap with state movement in a native-executor microbenchmark on one Ascend A3. Across four conditions, running computation and transfers concurrently reduced whole-trial time by factors of 1.432--2.331 (paired medians). With the restore source in pinned memory, traces showed simultaneous computation, host-to-device restoration and device-to-host backup. A warm memory-mapped source introduced a host read before the restore, removing the observed three-way overlap. Data, matrix-output, retirement-order and failure-path checks passed in all twelve processes.

\subsection*{Serving concurrent sessions}
\begin{figure}[!htb]
\centering\includegraphics[width=\textwidth]{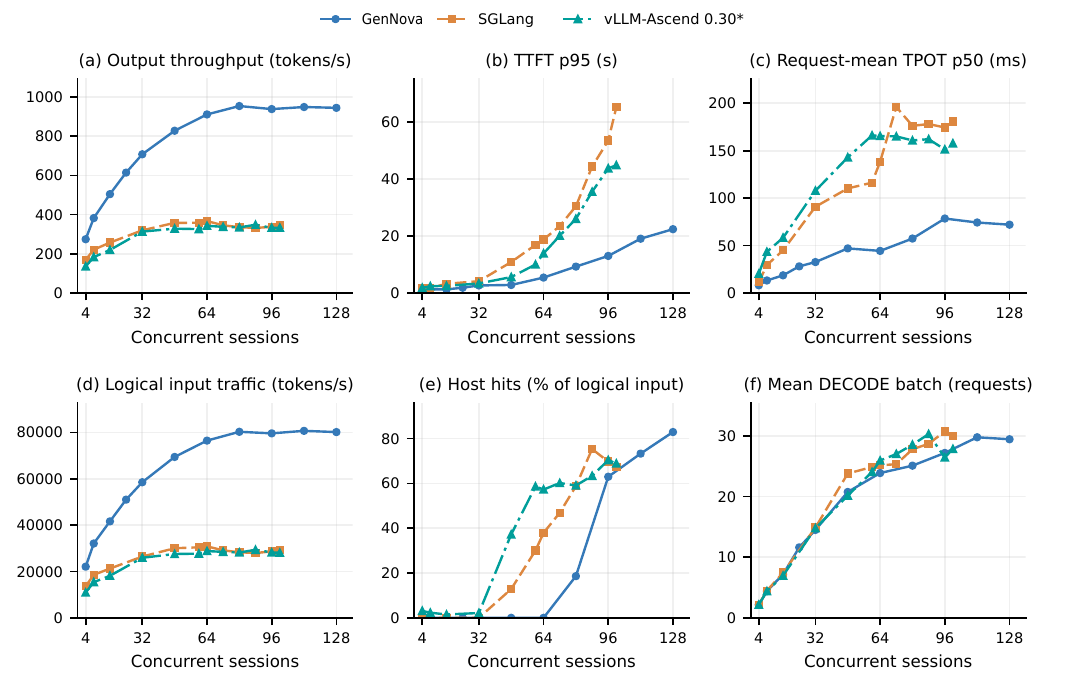}
\caption{\textbf{AgentPerf retained-session replay.} Each point is one seed-42 replay on Qwen3.5-35B-A3B with host-state caching and two Ascend 910B2 devices. \textbf{a--c}, Output throughput, p95 TTFT and median request-average TPOT. \textbf{d--f}, Logical input traffic (including reused prefixes), the fraction of logical input tokens covered by host-cache hits, and mean scheduled decode batch size excluding padding. Completed sessions are not replaced. Timing includes recorded tool waits and drain. *vLLM uses a packed-KV host-offload adapter.}
\label{fig:retained-deployment}
\end{figure}

\addcontentsline{toc}{subsection}{Serving concurrent sessions}
In a multi-turn workload, opportunities for overlap depend on when sessions resume and which parts of their histories are resident. We compared three engines on interleaved sessions derived from eight AgentPerf tasks~\cite{agentperf-local}, comprising five PinchBench/OpenClaw tasks and three SWE-bench tasks. Each session alternated fresh generation with recorded tool results and waits, carrying its generated history into later turns. Each point in Fig.~\ref{fig:retained-deployment} follows a fixed initial session population through final drain. All three deployments used Qwen3.5-35B-A3B, two Ascend 910B2 devices, a 40-CPU quota and host-state caching. Methods gives their memory and numerical settings.

At 64 sessions, GenNova delivered 910.9 output tokens/s, compared with 343.1 for vLLM and 367.3 for SGLang with HiCache~\cite{vllm,sglang} (2.65$\times$ and 2.48$\times$). The corresponding p95 TTFTs were 5.44, 13.90 and 18.80~s. At 96 sessions, GenNova delivered 938.2 tokens/s, 2.82$\times$ vLLM and 2.78$\times$ SGLang, and p95 TTFTs were 13.04, 43.78 and 53.51~s, respectively.

GenNova completed all 12,811 turns across eleven populations without host-cache eviction. Host-cache hits accounted for 63.0\% of logical input tokens at 96 sessions and 83.0\% at 128, including reuse of earlier prefixes. Across the replays from 80 to 128 sessions, GenNova delivered 938--954 tokens/s while p95 TTFT reached 22.42~s at 128. Thus comparable run-average throughput can accompany a longer wait for the first token. The hit fractions in Fig.~\ref{fig:retained-deployment}e describe logical reuse. The engines generated their own histories, so the traffic includes the effects of both cache policy and the token sequences they produced.

In the r8 restart study, vLLM ran three independent starts at each of 64 and 96 sessions. Median throughput was 307.1 and 315.6 tokens/s, respectively, and median per-start p95 TTFT was 17.70 and 42.51~s. All six starts missed the 10~s TTFT target. Supplementary Note~28 reports the individual starts.

The number of active sessions falls as a fixed-population replay drains. To observe how queues evolve while sessions continue to arrive, we replayed tasks at externally clocked nominal rates of 0.5, 1.5 and 4.5 sessions/min. Across 27 services, 25,465 of 27,153 turns completed. GenNova and vLLM each met the joint completion and latency target in all nine starts, and SGLang met it in six. At 4.5 sessions/min, vLLM met the target in all three starts while active client sessions accumulated. Supplementary Note~30 defines the eligibility cohort and reports the queue trajectory for each start.

\subsection*{Host scheduling and recovery under state pressure}\addcontentsline{toc}{subsection}{Host scheduling and recovery under state pressure}
Serving a returning session requires space for its history and a timely host decision once the state is ready. We varied host scheduling and the restoration policy in separate controls. At 96 sessions, native scheduling with grouped access tracking increased throughput from 599.0 to 871.5 tokens/s on the same host. Moving HTTP ingress out of the scheduler process in a 16-CPU deployment increased throughput from 529.9 to 708.0 tokens/s at 64 sessions. At 32 sessions, p95 TTFT rose from 2.07 to 3.13~s.

In a recovery experiment at 96 sessions, we bounded the volume of state admitted for restoration and reclaimed backed state from paused requests. Together these changes increased throughput from 342.3 to 428.0 tokens/s and reduced p95 TTFT from 52.33 to 25.37~s. Each condition in these controls was measured once. Supplementary Notes~12--15 give the resource and transfer measurements.

\subsection*{Serving performance across model architectures}
\begin{figure}[!htb]
\centering\includegraphics[width=\textwidth]{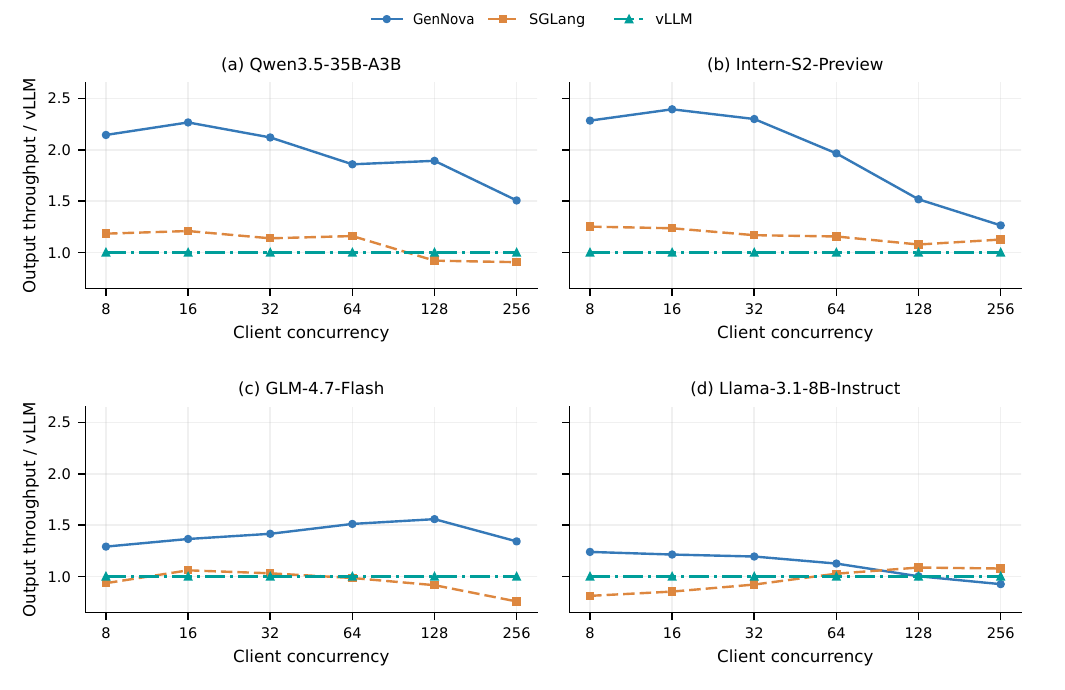}
\caption{\textbf{Four-model MMLU-Pro service comparison.} \textbf{a--d}, Median engine throughput divided by median vLLM throughput at the same client concurrency. Each of three independent starts per engine serves 600 requests at each setting: three passes over 200 prompts with fixed 256-token outputs and reuse disabled. Lines join measured settings.}
\label{fig:throughput}
\end{figure}

\addcontentsline{toc}{subsection}{Serving performance across model architectures}
To compare serving performance across models independently of retained-history reuse, we disabled reuse and ran the three engines with four model architectures (Fig.~\ref{fig:throughput}). Within each model, the engines received the same 200 tokenized MMLU-Pro prompts and generated 256 output tokens per request~\cite{mmlupro}. Each engine ran three fresh services, each tested at six client concurrencies from 8 to 256.

Across the six concurrency settings, GenNova's median throughput was 1.51--2.27 times vLLM's for Qwen3.5-35B-A3B, 1.26--2.39 times for Intern-S2-Preview and 1.29--1.56 times for GLM-4.7-Flash. GenNova also led SGLang at each setting for these three models. Qwen reached its highest median throughput at concurrency 128, while GLM throughput continued to rise through 256. At concurrency 256, Intern's throughput varied from 1,346 to 1,762 tokens/s across GenNova restarts. Supplementary Note~20 reports each restart and the earlier single-start Qwen scan.

For Llama-3.1-8B-Instruct, GenNova led both baselines through concurrency 64. At 128 it was close to vLLM and below SGLang. At 256 it delivered a median of 1,636 tokens/s, compared with 1,767 for vLLM and 1,905 for SGLang. In a profiled run, an 8.2~s gap in recorded device activity fell between the completion of one request wave and admission of the next. Request identifiers showed that some earlier responses were still pending at the client. The delay could arise in HTTP handling, delivery or ingress. In a separate pair of runs, halving the prefill budget gave a throughput ratio of 0.9972. Supplementary Note~26 gives the request timeline and intervention protocol.

\subsection*{Answer quality}\addcontentsline{toc}{subsection}{Answer quality}
The service scans prescribe an output length. To measure answer quality, we used natural end-of-sequence termination with a 2,048-token cap in the full Qwen MMLU-Pro test. The repaired runtime answered 9,576 of 12,032 questions correctly (79.59\%), with 1,536 answers reaching the cap and 44 without a parsed option. On the same questions, vLLM and SGLang answered 9,567 (79.51\%) and 9,578 (79.60\%) correctly. The paired differences were +0.075 percentage points against vLLM (95\% paired-question interval [$-0.391$, $+0.532$]) and $-0.017$ points against SGLang ([$-0.490$, $+0.449$]). Every assigned question contributed to the denominator. Methods and Supplementary Note~24 report the decoding protocol, transport-failure sensitivity and the earlier 9,567-correct GenNova pass.

Earlier Intern answer-quality results are reported in Supplementary Notes~4 and~17.

\FloatBarrier
\section*{Discussion}\addcontentsline{toc}{section}{Discussion}
The paired experiment shows that advancing ready work can raise throughput while extending first-token waits. The timing of restoration and reclamation matters to both metrics. A late restore leaves its batch waiting, and an early one occupies memory that other sessions could use. In the recovery control, limiting admitted restoration and reclaiming paused state improved both throughput and latency. Backlog adds a separate constraint under continued arrivals. An engine can meet the target for the measured cohort while active sessions accumulate.

The serving comparisons reflect the behavior of complete deployments. Engine-specific numerical operators and effective capacities contribute to their performance, alongside scheduling. Each fixed-population replay is one observation; the three-start model scans describe variation across restarts. The recorded tool delays, prescribed output lengths and finite arrival windows define the tested workloads. Natural-termination tests measure task accuracy separately.

Prefill--decode and attention--feed-forward disaggregation determine where phases and operators execute~\cite{distserve,megascale-infer}. Mooncake combines phase placement with a global KV cache, and Splitwise places prompt processing and generation on different machines~\cite{mooncake,splitwise}. GenNova addresses when mutable state can be read or reclaimed as those operations progress. Extending its runtime across machines would require the same readiness and lifetime rules for remote accesses and failures.

NanoFlow overlaps host scheduling with device execution and KV offload~\cite{nanoflow}. MRV2 and DeepInfer advance graph execution through device-side metadata processing and asynchronous completion~\cite{vllm-mrv2,vllm-mrv2-code,deepinfer,deepinfer-code}. GenNova applies access dependencies to both graph continuation and the lifetime of retained attention and recurrent state. The use of state dependencies to schedule work also appears in TStream and MorphStream~\cite{tstream,morphstream}.

Prefix caches in vLLM and SGLang select reusable history~\cite{vllm-apc,sglang}. HiCache retains state across memory tiers, LMCache pipelines data movement, CacheGen compresses transfers and CacheBlend enables reuse of non-prefix chunks~\cite{sglang-hicache,lmcache,cachegen,cacheblend}. HiState gives recurrent checkpoints and KV entries distinct retention policies~\cite{histate}. These policies determine what to retain or move. Bookshelf Addressing locates the selected state for both computation and transfer, and leases protect its copies while they are in use. Like database buffer management, this discipline ties memory reuse to outstanding accesses. ARIES additionally specifies recovery after failures~\cite{aries}; GenNova's receipts track completion in a running service.
\FloatBarrier
\section*{Methods}\addcontentsline{toc}{section}{Methods}
\subsection*{Study design and measurements}\addcontentsline{toc}{subsection}{Study design and measurements}
The Qwen MMLU-Pro service scan and the r8 restart study use vLLM and vLLM-Ascend 0.23.0. The paired CS experiment varies the scheduling mode within one runtime, with five service pairs per population (Table~\ref{tab:mechanisms}). Fixed-trajectory replay varies the number of outstanding graph invocations and compares outputs and receipts under identical instructions. A native microbenchmark varies whether computation and transfer run concurrently. Retained-session replays vary the initial population (Fig.~\ref{fig:retained-deployment}), and externally clocked runs vary the session arrival rate. Fixed-output MMLU-Pro scans compare four model architectures with reuse disabled (Fig.~\ref{fig:throughput}). The full Qwen task test uses natural termination with an output cap. Supplementary Information gives the individual deployments and protocols.

Throughput is delivered output tokens per unit of service time. HTTP measurements include queueing, delivery and final drain. Session replay also includes recorded tool waits. Initialization, graph capture and any prescribed warmup precede measurement. The externally clocked experiment uses the fixed windows specified below. Time to first token (TTFT) ends at the first nonempty delivery. Request-average time per output token (TPOT) is $(t_{\mathrm{last}}-t_{\mathrm{first}})/(L-1)$ for $L>1$. Tokens delivered together share a timestamp. The reported p50 and p95 are percentiles across requests within a run. Fixed-trajectory timing spans submission through receipt collection on both ranks. Each protocol identifies its comparison unit, such as a process start or a timed trial within a process.

\subsection*{State access and completion protocol}\addcontentsline{toc}{subsection}{State access and completion protocol}
A state lease records which memory region an operation is allowed to access and keeps that region allocated until the access finishes. The host actor maintains these leases. Producer completion makes a destination ready; retirement of every relevant consumer permits allocation reuse. Each allocation generation and operation has an identity. A delayed completion notification is therefore applied to the allocation it protected, rather than to a later occupant of the same memory. Cancellation preserves protection for accepted I/O, and uncertain completion leaves the affected allocation intact. For tensor-parallel restoration, publication waits for successful completion on all participating ranks.

Native C++ workers submit DMA transfers, query device events and perform memory-mapped storage I/O without Python callbacks. They report bounded batches of completions to the host actor, which retains scheduling and ownership decisions. Device-source retirement and store acknowledgement are separate events. Store acknowledgement makes the stored object available to readers; it does not guarantee crash durability. The retained-session deployment evaluated here uses pinned-host state without backing-store I/O.

\subsection*{Graph continuation and buffer reuse}\addcontentsline{toc}{subsection}{Graph continuation and buffer reuse}
The host selects batch membership, resource grants, work budgets and graph capacity. Each captured task computes the model output, verifies draft tokens and commits the accepted prefix to persistent state. Its ordered successor derives positions and history selectors from that committed progress. The hybrid-model application reuses state bindings across prefill, seed and verification programs.

Two preallocated input/output banks alternate between tasks. These banks hold temporary inputs and results; persistent model state has a separate lifetime. An input copy completes before graph replay reads its bank. After execution, result transfer and construction of an immutable host receipt complete before that bank can be reused. The host can interpret the receipt while another task uses the released bank. In the A/B pipeline of Fig.~\ref{fig:task-mechanisms}, consuming task $t$'s receipt and preparing task $t+2$ occur in one actor turn, with task $t+1$ already submitted. Ordered execution preserves persistent-state dependencies while these bank dependencies protect temporary storage.

\subsection*{State layout}\addcontentsline{toc}{subsection}{State layout}
Bookshelf Addressing uses typed allocation blocks (megablocks) drawn from a shared memory budget. Within each compatible layer group, attention history is allocated in token blocks, whereas convolutional or recurrent state is allocated in request-local units. Small objects can share a block across requests; a large recurrent group may occupy one per request. Layer-major placement groups compatible objects for batched computation. Adjacent selected slots form contiguous transfer ranges, whereas arbitrary selections may require several. Forward tables and DMA ranges are generated from the same block, slot and physical-base mapping.

\subsection*{Retained-session workload and deployments}\addcontentsline{toc}{subsection}{Retained-session workload and deployments}
\paragraph{Replay protocol.}
We use the eight \texttt{agentperf-default-v1} tasks distributed with Artificial Analysis's \texttt{aa-agentperf-local}~\cite{agentperf-local}. Its eight source tasks contain 168 recorded model calls: five PinchBench/OpenClaw tasks and three SWE-bench tasks from Django and Sphinx. Whole tasks are sampled with replacement using seed 42 to form $N$ sessions, each with an isolated cache namespace. Initial requests arrive within one second; sessions advance sequentially through their sampled tasks and are not replaced when they finish. The 64-, 80- and 96-session replays contain 1,318, 1,697 and 2,059 calls, respectively. Each next input combines the session's actual generated prefix with the recorded external-input suffix. End-of-sequence (EOS) termination is ignored to preserve recorded output lengths. Recorded tool results and delays are retained; tools are not executed, and their results need not be semantically consistent with fresh generated responses. Makespan includes tool waiting, queueing and final drain, with startup excluded. TTFT includes cold first calls. The evaluation measures serving behavior rather than task success. Ignoring EOS fixes the output-length distribution, and repeated histories favor reuse relative to cold, short-output requests. Neither general agent workloads nor natural-termination quality are represented by this protocol.

\paragraph{GenNova deployment.}
The GenNova curve uses source \texttt{9fd1330d9} and Qwen3.5-35B-A3B BF16 on two Ascend 910B2 devices, two draft tokens, 128 GiB pinned state per rank, a 40-CPU quota and 384 GiB DRAM, graph capacity 128, an 8,192-token mixed budget and context limit 65,536, without backing-store I/O. The deployment uses indexed memory-pool queries and reserves capacity for admitted work to finish. HTTP ingress runs separately from the engine. Native scheduling is enabled, with grouped records that protect the physical state accessed by each operation.

Each GenNova population starts a fresh service with seed 42 and reusable compilation artifacts. All 12,811 turns across eleven populations from N4 to N128 complete and reconcile with input/cache counters. HTTP queue capacity is 128 for the 96-session point and 512 for other points; neither bounds the population. The 64- and 80-session points were measured after the initial sweep on the same physical device pair with unchanged source, packages and native payload. Logical input traffic includes reused prefixes; DECODE batch means count scheduled request rows, excluding padding. The scan ends at 128, not at a proven hardware limit. Two unresolved client-output gaps exceed 1 s near the N128 drain (maximum 1.852 s).

Supplementary Note~15 describes the earlier native/Python control and its numerical check. The supplement also reports the 16-CPU deployment, including its 7,675 turns and its startup-allocation failure.

\paragraph{SGLang deployment.}
SGLang 0.5.22 uses the Ascend backend, TP2, BF16 weights and recurrent state, NEXTN with two speculative steps, context 65,536, prefill chunks of 8,192, static memory fraction 0.88 and running/decode capacity 512. HiCache uses 128 decimal GB/rank, write-through, direct I/O and page-first layout, without backing-store offload.

The plotted cohort uses one device pair and a 40-CPU/384-GiB container for N4--100. After a full preparation sweep, one restarted service measures all twelve populations, flushing request caches before each point. Both full sweeps complete 13,890 turns each; initial and earlier eight-/40-CPU cohorts remain archived, not pooled or selected by performance. Across prepared points, mean CPU use is 2.67--2.92 cores with no quota throttling. Numerical paths and effective capacities differ across engines; all selected main deployments have a 40-CPU quota.

\paragraph{vLLM deployment.}
The host-offload deployment uses TorchNPU 2.10.0.post7 and CANN 9.2.1. It uses tensor parallelism of two (TP2), multi-token prediction with two draft tokens (MTP2), BF16 weights, native automatic state dtype, hybrid alignment, an 8,192-token scheduling budget, 128-request limit, full decode graphs up to 384 speculative tokens and memory fraction 0.88.

A 29-line adapter repair coalesces complete interleaved K/V blocks without changing the copy kernel or cache policy. Calibrating the connector budget yields 127.99 GiB host tensors/rank; the nominal budget otherwise overallocates this hybrid layout. Fifteen boundary cases include eleven genuine natural restorations matching cold outputs; this is bounded correctness evidence, not full model-quality equivalence.

The selected prepared sweep completes all 13,890 turns, matching SGLang's per-population request and input/output-token totals. Both full cohorts remain archived; an externally interrupted prepared attempt is not spliced into the selected rerun. Each point resets local and external caches. Peak host-slot occupancy is 72.3\%, with no host eviction or quota throttling. N4/N64 uninstrumented controls give 145.8/345.6 tokens/s versus 135.6/343.1 observed; elapsed differences are 7.55\%/0.72\%. Token lengths match but contents and speculative execution differ, so these pairs do not isolate observer cost. Native automatic state precision is not equated with SGLang's explicit BF16 recurrent state. The archived records document the environment, adapter patch and measurement scope.

\paragraph{Separate recovery control.}
The recovery-admission contrast uses a separate common frozen base, not the main plotted deployment. The total state admitted for recovery is bounded at twice the payload of a maximum-context request. Each request counts against this byte budget until all of its required state is ready. The intervention also reclaims backed state from paused requests. Each arm is one complete seed-42 run. Supplementary Notes~12--15 retain budgets, overlay identities, counter coverage, incomplete attempts and recovery-correctness limitations. Each recovery setting and each main-curve population is measured once. Neither study has independent repetitions at the same setting or a full model-quality comparison.

\subsection*{MMLU-Pro service workload and model configurations}\addcontentsline{toc}{subsection}{MMLU-Pro service workload and model configurations}
\paragraph{Common protocol.}
Figure~\ref{fig:throughput} uses a 200-prompt MMLU-Pro service subset. Within each model, all three engines receive the same frozen tokenized inputs; model-specific tokenizers define each cohort. The closed-loop HTTP client maintains concurrency 8, 16, 32, 64, 128 or 256 without an arrival-rate limit. Each point repeats the prompts three times, using greedy decoding, disabled EOS termination and 256 output tokens. Two 600-request warmups precede each scan. Prefix/session reuse, pinned-host caches and backing-store I/O are disabled. All deployments use two Ascend 910B2 devices, 40 CPU equivalents, 384 GiB host memory, BF16 weights and tensor parallelism of two. The scans measure complete-engine configurations, including their numerical operators and memory policies.

\paragraph{Qwen3.5-35B-A3B.}
Qwen3.5-35B-A3B uses GenNova \texttt{d0d6b39f}, vLLM and SGLang 0.5.22 (\texttt{baa9befa}), with two draft tokens. The plotted cohort uses three fresh service starts per engine on 40-CPU, 384-GiB workers with the same image digest and two Ascend 910B2 devices per start. The first vLLM and SGLang starts used one node; the first GenNova start and later two rounds used another. The starts use the recovered identical 200 prompts, two excluded 600-request warmups and 600 measured requests per concurrency, totaling 32,400 measured calls. Engine order rotates from vLLM--SGLang--GenNova to SGLang--GenNova--vLLM, then GenNova--vLLM--SGLang. The first round and the third use ascending concurrency; the second uses descending concurrency. The historical single-start scan used an eight-CPU-equivalent deployment and is reported separately. GenNova uses graph capacity 200, an 8,192-token mixed budget and 21.36 GiB device state per rank. vLLM uses a 256-sequence limit, an 8,192-token budget and memory fraction 0.9. SGLang uses memory fraction 0.85 and 256 running/mamba slots. All use context limit 65,536. GenNova recurrent state is FP32 and SGLang's is BF16. Separate probes measured vLLM's BF16 convolution and FP32 recurrent buffers for this serving configuration. Ratios compare engine medians at matched concurrency; the three starts and six concurrency points are not 18 replicates.

\paragraph{Intern-S2-Preview.}
Intern-S2-Preview uses the same concurrency settings with its own frozen inputs and historical resource limits. SGLang uses 128 mamba slots and 256 running-request slots; the baseline includes Intern MTP configuration compatibility fixes. The selected GenNova version, \texttt{c49739c7e}, fixes HTTP special-token filtering by preparing the tokenizer vocabulary at service construction while preserving the numerical source. Three fresh starts of this version follow the three-start baseline campaign. At each concurrency, the main figure divides the median GenNova or SGLang throughput by the median vLLM throughput. The original restart-index ratios remain in Source Data as historical summaries; these indices are not temporal pairs. Figure~\ref{fig:throughput} includes the selected version; the original GenNova runs and tokenizer comparison remain in Supplementary Information. All 43,200 requests across the original and fixed cohorts complete.

\paragraph{GLM-4.7-Flash.}
GLM-4.7-Flash uses GenNova \texttt{ff4f38cfe}, without MTP, an 8,192-token context limit, 4,096-token prefill budget and 256-request ceiling. The three rounds run in the following orders: GenNova, vLLM, SGLang in the first round, vLLM, SGLang, GenNova in the second, and SGLang, GenNova, vLLM in the third, with a fresh service start per engine in each round; the second scan descends in concurrency. Each main-figure point is a ratio of engine medians at matched concurrency. The original within-round ratios remain in Source Data for comparison. All 32,400 measured requests complete. SGLang uses Torch-NPU 2.10.0.post6 and Transformers 5.19, versus post4 and 5.5.4 for the other engines. vLLM and SGLang report capacities of 512,512 and 513,024 KV tokens. GenNova's fitted capacity was not logged. A pre-service vLLM environment failure is retained separately, and no measured point was retried.

\paragraph{Llama-3.1-8B-Instruct.}
This model uses GenNova \texttt{3d4123bd5}, with wide-offset FIA and separate prefill/decode scheduling. All engines use no MTP, 32 GiB KV per rank, an 8,192-token context and prefill budget, and at most 256 running requests. Each engine has three independent service starts, completing 32,400 measured requests in total. GenNova and vLLM use Torch-NPU 2.13; SGLang uses its supported 2.10 stack. Previously completed baseline arms are reused after identity checks. We therefore divide independent-engine median throughputs at matched concurrency rather than pairing restart labels. Earlier failed baseline starts remain archived; fresh compilation-cache directories are used for missing arms, with compilation excluded from measurement.

\paragraph{Aggregation and scope.}
The cross-concurrency ranges in Results span the six plotted ratios. All four main-figure cohorts use the same descriptive estimator: median engine throughput divided by median vLLM throughput at matched concurrency. These are ratios of independent-engine medians. Supplementary curves report each restart's throughput. Numerical operators and effective state capacities are those of the individual deployments.

\subsection*{Mechanism controls}\addcontentsline{toc}{subsection}{Mechanism controls}
\paragraph{Fixed-trajectory replay.}
Fixed-trajectory replay uses 64 short prompts with 256 outputs each, or eight longer prompts with 64 outputs each. The one- and two-invocation settings retain identical recorded instructions, graphs, registered storage and two banks. Here an outstanding invocation is a submitted task whose result receipt has not yet been collected. All output and state receipts must match the reference on both ranks. Two warmups per setting precede three alternating within-process pairs. Timing includes submission, input copies, execution and receipt collection, excluding reference capture and equality checks. The live host planner is absent from both settings; these are not independent whole-engine process pairs.

\paragraph{Native transfer control.}
The native experiment loads no model. It uses one Ascend A3 (910\_9382), CANN 9.1, Torch 2.10.0+cpu and torch-npu 2.10.0.post4. Each trial restores 256 MiB, backs up another 256 MiB to a readable memory-mapped (mmap) file and executes a disjoint FP16 graph of eight $4096\times4096$ matrix multiplications per replay. Four or sixteen replays are crossed with pinned-ready or warm-mmap restore sources. Serial execution completes transfers before computation; concurrent lanes start when ready. Timers end after compute and final readable-store acknowledgement, not crash durability. Three fresh processes per condition each perform three warmup pairs and eleven randomized timed pairs. We report the median and range of three process-median paired ratios. Separate calibrated profiles measure overlap. Supplementary Note~16 retains all 132 timed pairs and checks of data, outputs, retirement ordering, missing-object rejection and drain.

\subsection*{Answer quality and supplementary workloads}\addcontentsline{toc}{subsection}{Answer quality and supplementary workloads}
The full Qwen MMLU-Pro evaluation uses natural termination. The additional DeepSeek subset checks in Supplementary Note~20 have a separate, smaller scope.

\paragraph{Frozen-source full paired quality.}
The frozen CS-on implementation separately completes a full Qwen3.5-35B-A3B pass: 9,567 of 12,032 questions correct (79.51\%), with 1,523 cap stops, 46 unparsed answers and no missing questions. The latter categories remain in the denominator and can overlap. The source is \texttt{88b2c8a}, with product Python identical to the bounded qualification in Supplementary Note~22. The run uses that qualification's model, numerical path, runtime and capacity settings, client concurrency four, five demonstrations per subject, thinking disabled, greedy decoding, natural EOS and a 2,048-token cap. All model and runtime payloads are reverified before serving. Matched vLLM and SGLang cohorts also contain all 12,032 questions, with 9,567 and 9,578 correct answers. Their original successful responses are retained byte for byte and the outstanding questions are explicitly resumed with fresh HTTP connections and no automatic retries. Original failures remain archived and are also counted incorrect in a separate full-denominator sensitivity analysis. Question IDs, labels, categories and input-token hashes agree across the three score vectors. Paired-question percentile intervals use 10,000 bootstrap samples with seed 220226; discordant counts determine the two-sided exact McNemar tests. These intervals do not measure process-restart variation, and no equivalence margin is specified. Supplementary Note~24 reports the full counts, segmented host/driver metadata and legacy transport-record limitations. These results are not pooled with earlier Qwen implementations and do not qualify subsequent cache-progress repairs or the newer runtime.

\paragraph{Full quality after the progress repair.}
A separate full pass qualifies the frozen composite \texttt{a8ba40a} source, \texttt{88b2c8a} Python and \texttt{483ac1b4} scheduler payload after the progress repair, without a numerical-kernel intervention. It reuses the exact five-shot tokenized inputs and answer extractor, greedy decoding, natural EOS, 2,048-token cap and four-request concurrency. All 12,032 assigned questions complete, with 9,576 correct, 1,536 cap stops and 44 unparsed responses. The earlier vLLM and SGLang full-task score vectors are fixed comparators, not new repetitions. Question-paired bootstrap intervals use 10,000 resamples and seed 220226, retaining the same denominator and the original baseline failure sensitivity. This result is separate from the original 9,567-correct GenNova pass. It qualifies neither host-restored full-task quality nor the numerical paths of another model or later runtime (Supplementary Note~24).

\paragraph{Earlier Qwen quality passes.}
Earlier Qwen3.5-35B-A3B and Qwen3.8-27B implementations each answer all 12,032 MMLU-Pro questions with five subject-specific demonstrations, greedy decoding, thinking disabled and a 2,048-token cap. They yield 9,581 and 9,491 correct answers, respectively. The 35B/27B runs have 1,528/1,447 capped answers and 42/41 invalid extractions; these overlapping categories remain in the denominator. Both have zero transport failures. Each model has one full pass, without matched vLLM or SGLang scores. The models run on separate nodes and provide no paired throughput comparison. Supplementary Note~19 gives the service settings.

\paragraph{Paired CS control.}
The five-block campaign fixes source \texttt{a8ba40a}, Python \texttt{88b2c8a} and scheduler payload \texttt{483ac1b4}. Twenty fresh services run sequentially on one physical Ascend 910B2 pair in a 16-CPU, 512-GiB container. The plan balances CS-on/off order within the five blocks at each population. Both modes retain the same model/numerical payload, 4,096 device pages, 2,048 host pages and configured 8-GiB pinned budget per rank. The shared device State backing is 18,874,368,000 bytes per rank; configured host budget is not a measured host high-water mark. Startup and graph capture precede timing, there is no separate workload warmup, and the compilation cache persists. Recorded tool waits and drain remain in makespan. The seed-42 schedule fixes external-input suffixes and output lengths, while later inputs use each arm's actual generated history. Ratios are paired by process block and summarized geometrically, with Student-$t$ intervals on log ratios ($n=5$, four degrees of freedom). Software hit/transfer counters do not supply request-attributed physical copy savings. The earlier 128-GiB, four-device campaign and its failed N96 block remain separate (Supplementary Note~25).

\paragraph{Repaired vLLM independent starts.}
Cohort r8 fixes vLLM \texttt{0fc695f} and vLLM-Ascend \texttt{5cb98ca}, adding a pending-transfer guard to the external offload adapter after earlier failures. A separate pressure qualification precedes six fresh service starts in the order N64, N96, N96, N64, N64, N96. Each request uses a fresh TCP connection without retries. BF16 weights, TP2, MTP2, a 65,536-token configured context, an 8,192-token scheduling budget, a 128-request ceiling, memory fraction 0.88 and full decode graphs up to 384 speculative tokens remain frozen. The nominal host-offload budget is 256 GiB across ranks; each rank actually backs 137,183,543,296 bytes. Forty-CPU affinity lies within an 80-CPU/768-GiB cgroup, rather than an exclusive 40-core allocation. Two Ascend 910B2 devices execute TP2 and two remain reserved idle. Timing follows startup profiling and graph capture, without workload-request warmup or a synchronizing diagnostic observer; tool waits, drain and client transport overhead remain included. Per-population uncertainty uses the independent service start, not individual requests. These finite-session observations do not qualify the complete open-loop trace, task accuracy or recovery efficiency. Supplementary Note~28 gives all starts and process-level intervals.

\paragraph{Historical performance study.}
The historical study has five workloads per checkpoint: 100 Olympiad and 60 Research prompts from FrontierScience, 575 Gold and 1,025 Revision prompts from HLE-Verified, and 200 MMLU-Pro prompts. Three engine pairs start independently, each with two complete warmups. Their engine order alternates (AB, BA, AB). Engines receive identical tokenized inputs within a checkpoint and emit 256 tokens. Direct engine-call timing covers submission through host receipt and uses the maximum rank duration; it excludes the HTTP path. Within-pair throughput ratios are summarized by their median and observed range. The historical implementation and the later integration candidate have separate source identities and result tables (Supplementary Notes~21 and~19, respectively). Supplementary Note~5 gives the historical arrival-trace and latency-target protocol.

\paragraph{Data and allocation records.}
Supplementary Note~27 maps each comparison to its Source Data, software revision and memory configuration. Rank inventories report allocated bytes where available. The request-window analysis reports time intersections with device tasks. Physical state payload is measured in the restoration tests that instrument transfers.

\paragraph{Restoration and runtime checks.}
Supplementary Note~31 describes restoration diagnostics for vLLM and SGLang and a CS control on a later GenNova implementation. It gives the pressure inputs, transfer measurements and software versions for each check.

\paragraph{Externally clocked complete-trace arrivals.}
The separate open-arrival cohort fixes the three qualified engines to the same TP2 device pair within a 16-CPU, 128-GiB container. Each completes the eight unchanged tasks under a 65,536-position ceiling; qualification reaches 58,406 input-plus-output positions. Later session-prefix variations remain below the same ceiling, with actual maxima retained by service. After one planning pilot per engine, the prespecified rule yields common nominal Poisson rates of 0.5, 1.5 and 4.5 sessions/min. The full schedules, three starts per engine--rate cell, balanced order, targets and stop rules are frozen before the first formal service. Each start has 300 seconds of warmup, 900 seconds of measurement and a 1,200-second drain allowance. The same arrival realization is reused at each rate. Eligibility-based TTFT includes dispatch delay; dependent turns retain actual generated histories and recorded tool waits. The joint target requires completion of the entire measurement-eligibility cohort, TTFT p95 at most 10 seconds and observable median request-mean TPOT at most 0.2 seconds. Token throughput uses successful validated chunks by observed time; goodput credits individually qualifying output at completion. Failed and unattempted turns, minute backlog, actual scheduler admission, engine-specific server metrics and shutdown remain explicit. Supplementary Note~30 reports actual capacities, numerical paths, all preliminary failures and all formal starts. These finite fixed-profile observations are separate from the paired CS control, r8 and historical retained-session curves.

\section*{Data availability}\addcontentsline{toc}{section}{Data availability}
The authors retain the numerical summaries underlying the figures and tables as Source Data. References to Source Data in the text and supplement refer to those archived records. The preprint does not include the data archive. Request-level traces, input manifests, exclusions and checksums are held separately. The inventory distinguishes available originals from missing historical files. Model weights and benchmark inputs remain subject to their providers' terms. Questions about access may be directed to the corresponding author.

\section*{Code availability}\addcontentsline{toc}{section}{Code availability}
The authors retain software snapshots, baseline revisions, analysis scripts and third-party notices separately from this preprint. Running the models requires the specified accelerator stack and separately obtained weights and benchmark inputs. The corresponding author can provide information on access.

\section*{Acknowledgments}\addcontentsline{toc}{section}{Acknowledgments}
The Ascend inference engine work was supported by the New Generation Artificial Intelligence-National Science and Technology Major Project (No.~2025ZD0123804). The National Natural Science Foundation of China also supported the inference engine project (W2632078).

\paragraph{Use of AI tools.}
The authors used OpenAI Codex to assist with manuscript preparation, analysis code and preparation of this preprint.

\FloatBarrier
\begingroup
\small\linespread{1.0}\selectfont

\endgroup

\end{document}

\title{\vspace{-30pt}{\large Supplementary Information}\\[7pt]GenNova: Compute--State Disaggregation\\for Efficient LLM Serving}
\author{Jingyuan Tian \qquad Shuhao Zhang \qquad Xiaofei Liao\\[4pt]
\small National Engineering Research Center for Big Data Technology and System\\[-3pt]
\small Services Computing Technology and System Lab\\[-3pt]
\small Cluster and Grid Computing Lab\\[-3pt]
\small School of Computer Science and Technology\\[-3pt]
\small Huazhong University of Science and Technology, Wuhan, 430074, China\\[2pt]
\small Corresponding author: Shuhao Zhang (\texttt{shuhao\_zhang@hust.edu.cn})}
\date{}
\maketitle\vspace{-18pt}
\renewcommand{\thefigure}{\arabic{figure}}\renewcommand{\figurename}{Supplementary Figure}\renewcommand{\tablename}{Supplementary Table}
\paragraph{Guide to the supplementary experiments.}
Notes~1--3 describe execution and mechanism controls. Notes~4--10 cover answer quality, arrival traces and service cost. Notes~11--16 describe capacity, retained-session deployments, host scheduling and native transfer. Notes~17--24 cover common judging, model-serving protocols, numerical diagnostics and paired task quality. Notes~25--29 report paired CS starts, Llama tracing, software identities, vLLM restarts and memory inventories. Notes~30--31 give the externally clocked experiment and restoration diagnostics.

\FloatBarrier
\section*{Supplementary Note 1: Execution-substrate state and publication}
\begin{figure}[!htbp]\centering
\includegraphics[width=\textwidth]{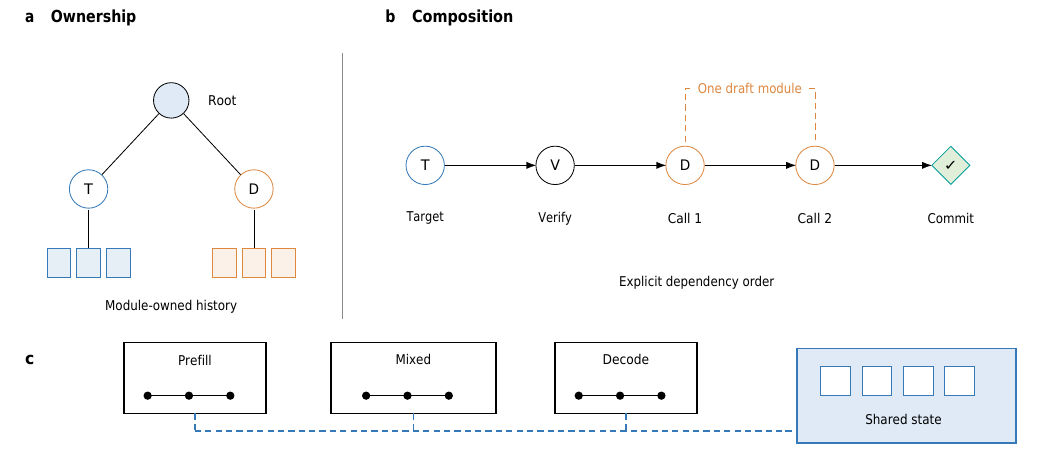}
\caption{\textbf{Module ownership and execution order are separate.} (a) The root owns numerical children and their declared state. (b) The application explicitly orders target, verification, two calls to one draft module and commit. (c) Different capture families bind shared resident history. Tree edges denote ownership, solid arrows execution dependencies, and dashed lines state bindings or repeated use of one module.}
\label{fig:s-composition}
\end{figure}

\addcontentsline{toc}{section}{Supplementary Note 1: Execution-substrate state and publication}
These protocols describe the frozen request-scoped execution experiments. The main article describes CS disaggregation and reports the separate retained-session campaign, including its native maintenance executor. A request can participate in several graph invocations without changing the owner of its history. To support this, each request generation holds a resident slot, called a seat. Invocation metadata maps active batch rows to these seats. Model weights and persistent request state are shared across graphs, while temporary inputs and results use alternating buffers (banks). An immutable host receipt records each completed result and can outlive its bank. Selecting a different graph thus changes the execution envelope while retaining the same history. Generation identities distinguish successive occupants when a seat is reused (Supplementary Fig.~\ref{fig:s-composition}).

\paragraph{One state owner, several execution entries.}
The hybrid application creates one root containing the target, draft, vocabulary, continuation and request-state modules. It then registers shape-specific programs against that root. A prefill program invokes target computation and draft-history initialization; a generation program verifies existing proposals, invokes the same draft module twice, commits progress and fills its result mailbox. Separate seed entries prepare proposals without advancing the target cursor. Changing entries changes the program and ingress schema, while the numerical modules and their persistent bindings remain owned by the same root. Results are bank-specific.

\paragraph{Selecting the accepted history.}
For a request with two proposals, suppose only the first is accepted and neither termination nor the output budget shortens the step. The output is $(d_1,y_2)$, where $y_2$ is the target correction. History selection and the next draft must use the accepted boundary; rejected candidate history cannot become the successor's input. The application encodes this order. The runtime supplies stable state bindings, schema checks and invocation leases; the backend supplies ordered replay and transfer events. A successor may access committed state before the host consumes the earlier receipt, but a bank cannot be reused before its transfer and immutable receipt construction finish. The application determines the acceptance logic; the runtime checks storage bindings and reuse. More generally, if $\ell$ proposals form the accepted prefix, the transition commits those tokens and a target correction or bonus token within the remaining output budget. The accepted boundary selects recurrent history and continuation inputs. Selecting a candidate avoids a state copy, at the cost of retaining several candidate histories.

\begin{figure}[!htbp]\centering
\includegraphics[width=\textwidth]{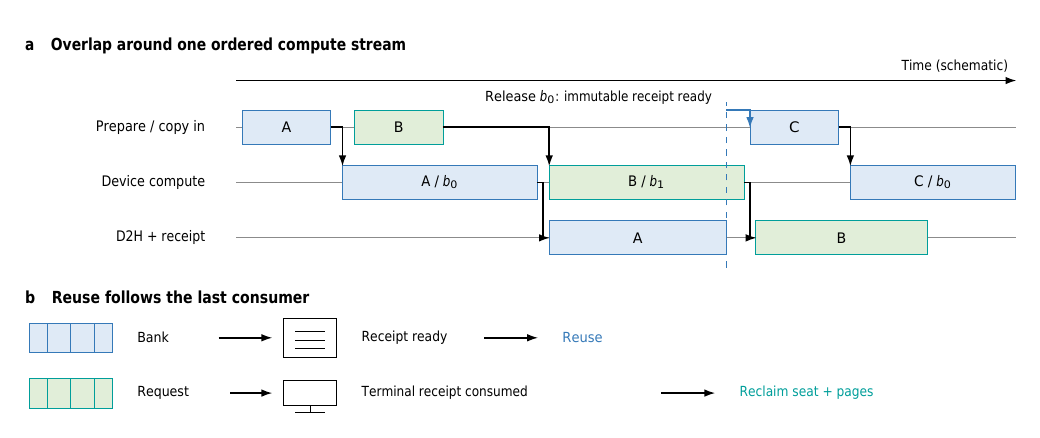}
\caption{\textbf{Publication and reclamation have different lifetimes.} \textbf{a}, Schematic waves A, B and C use banks $b_0$, $b_1$ and $b_0$, respectively. Compute remains ordered; preparation and result transfer can overlap it. The dashed line marks completion of A's result transfer and immutable receipt construction, after which C can reuse $b_0$. Waves may name the same resident request. \textbf{b}, Bank release does not require the scheduler to have consumed the immutable receipt. Reclaiming a request's seat and pages requires host consumption of its terminal receipt. D2H, device-to-host transfer. Horizontal lengths are illustrative, not measured times.}
\label{fig:s-lifetimes}
\end{figure}

The resulting handoff has two different lifetimes. A bank remains protected through result transfer and construction of an immutable host receipt, after which the scheduler can retain the receipt without retaining the bank. A request's seat and pages remain allocated until the host consumes its terminal receipt. Generation-keyed retirement records absorb delayed old receipts without releasing a new occupant's resources. As Supplementary Fig.~\ref{fig:s-lifetimes} illustrates, this distinction lets an ordered successor read committed state while the host continues handling an earlier receipt.

We test these lifetime rules with four groups of 96 requests, each producing 64 outputs. Per rank, 336 checks confirm that banks that are still reserved cannot be reacquired and 10,384 checks confirm that retained receipts remain unchanged after subsequent work. Every group returns its seats and pages, and registered storage addresses and extents remain unchanged. An in-flight close produces two terminal error events for two accepted submissions. The inserted delays and checks are excluded from performance timings. The probes exercise delayed consumption and close behavior; device faults and recovery are outside their scope.

\FloatBarrier
\section*{Supplementary Note 2: Repetitions, exclusions and interpretation}
\begin{figure}[!htbp]\centering
\includegraphics[width=\textwidth]{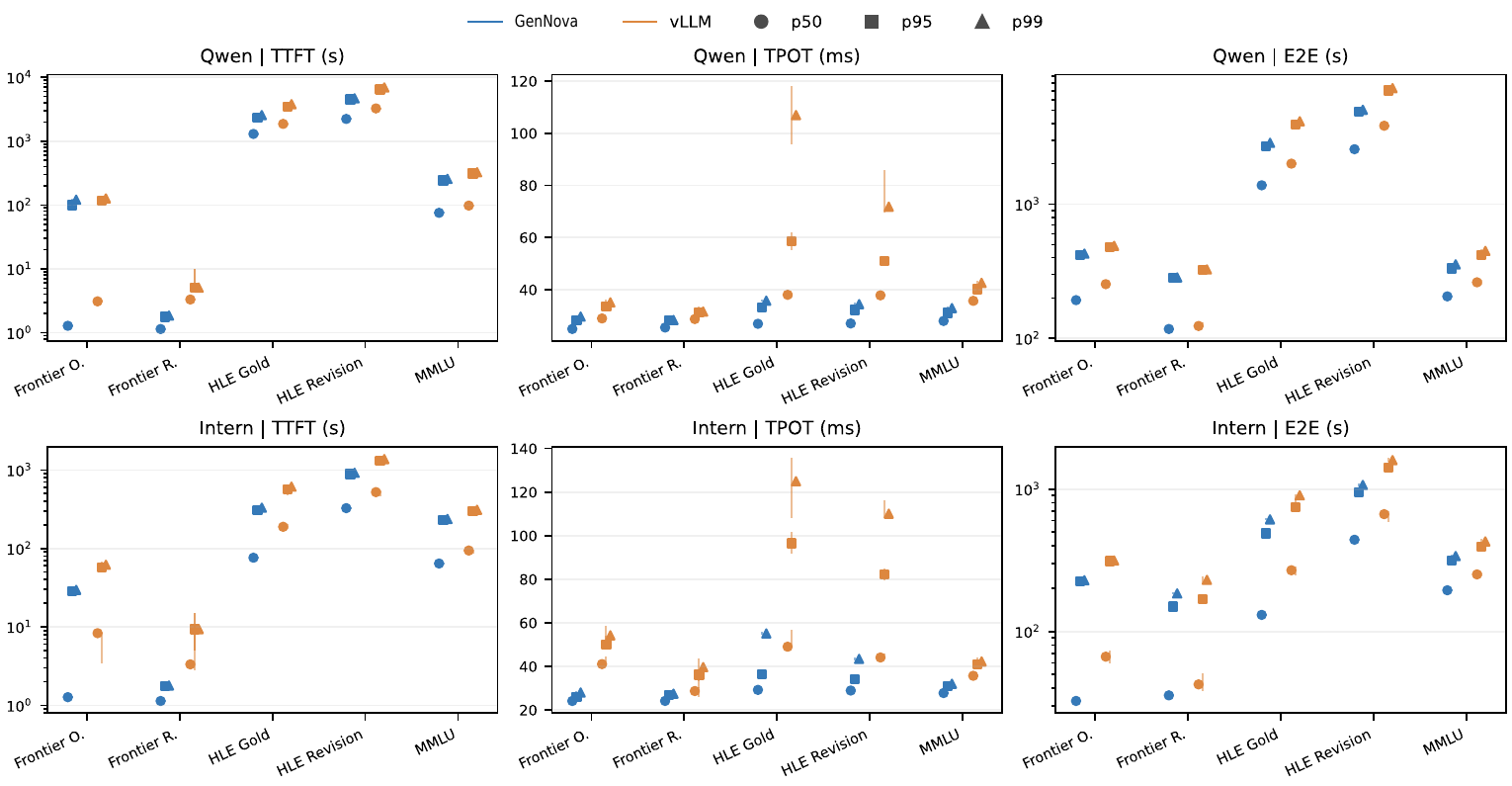}
\caption{\textbf{Natural-termination latency in the primary process pairs.} Rows are checkpoints; columns are first-token latency, request-average time per output token and completion latency. Markers give the median across sessions of each session's p50, p95 or p99; bars span the full observed session range. Three pairs are shown, except that the first Qwen natural Gold pair is excluded for transfer overlap. Output lengths and cap stops can differ. }
\label{fig:s-natural}
\end{figure}

\addcontentsline{toc}{section}{Supplementary Note 2: Repetitions, exclusions and interpretation}
Supplementary Table~\ref{tab:s-primary} lists the historical fixed-output pairs, retained separately from the integration candidate in Supplementary Note~19. A pair consists of independently started GenNova and vLLM sessions on the same model and device pair. Engine order alternates AB/BA/AB. Output volumes are fixed for these measurements, while token identities can differ. Supplementary Fig.~\ref{fig:s-natural} shows natural-termination latency, for which output lengths and cap stops can differ.

The first Qwen natural Gold measurement overlapped a checkpoint transfer. It is retained in the research record and excluded from the uncontended natural-latency summary. The independent confirmation is identified separately and is not spliced into the three original pairs. The first 8 GiB vLLM pressure repetition also overlaps collection of earlier records, approximately 483 MB; receiver timestamps span about 3.3 seconds. Those timestamps do not identify the entire I/O interval or quantify its performance impact.

Baseline variability remains partly unexplained. Ten unprofiled Olympiad repetitions span 22.12--50.28 seconds after warmup; identical continuations can still have different durations. In an additional six-repeat host-scheduler diagnostic, a slow and a fast repetition have identical outputs and 208 ordered batches with identical membership, token allocations and speculative widths, but take 41.77 and 23.36 seconds. No preemptions occur in that diagnostic. Progress counters differ at three steps and rejected draft identities were not recorded. The available observations do not isolate the remaining timing cause, and the diagnostics are reported separately.

\FloatBarrier
\section*{Supplementary Note 3: Mechanism and resource controls}
\begin{figure}[!htbp]\centering
\includegraphics[width=\textwidth]{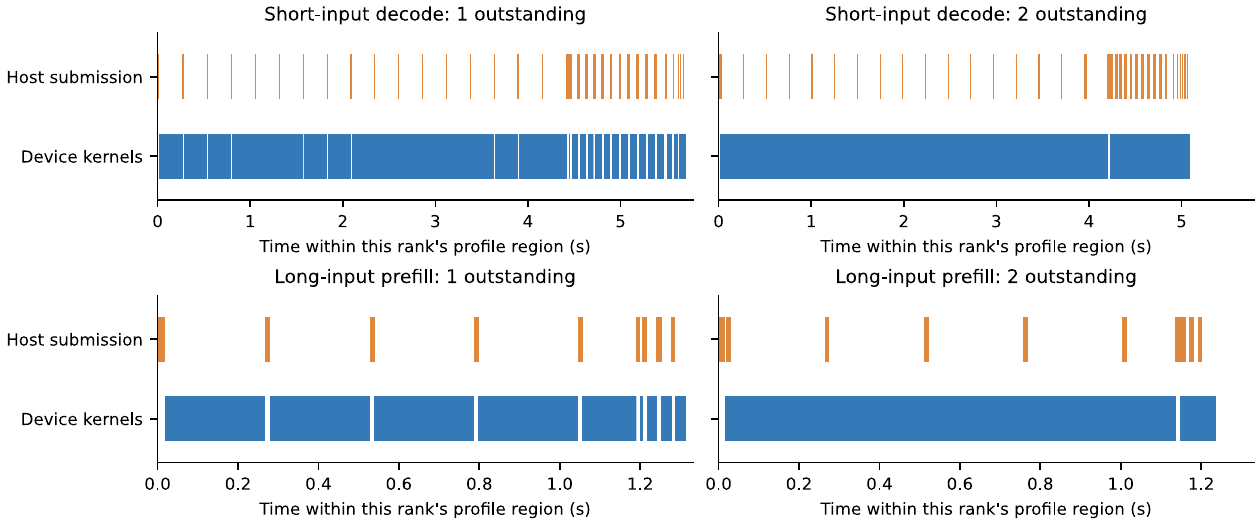}
\caption{\textbf{Host submissions and recorded accelerator tasks.} Rank-zero profiles of short-input decode and longer-input prefill compare one and two outstanding waves. Panels use independent temporal origins; columns share a scale. Orange events are host submissions and blue intervals are recorded CANN tasks. Profiles use 32 and eight output tokens per request and are separate from formal throughput samples. Gaps in the task record do not measure hardware idleness.}
\label{fig:s-timeline}
\end{figure}

\addcontentsline{toc}{section}{Supplementary Note 3: Mechanism and resource controls}
The main article measures overlap by replaying fixed instructions and checking identical receipts. Here, independent live-policy profiles show the timing of host submissions relative to device tasks (Supplementary Fig.~\ref{fig:s-timeline}). These profiles use shorter output budgets than the unprofiled throughput controls. Each panel has its own temporal origin, and the original evidence retains both ranks. Gaps between the recorded tasks do not measure idle accelerator capacity.

A further control preserves asynchronous ordering but splits composed transitions into four prefill or five generation segments. There is no intermediate host synchronization. Logical state receipts and outputs agree; physical dispatches increase from 37 to 164 and from 10 to 41 in the corresponding profiles. Median throughput changes by less than 0.2\%. Graph coalescing contributes little under these asynchronous conditions.

\begin{figure}[!htbp]\centering
\includegraphics[width=\textwidth]{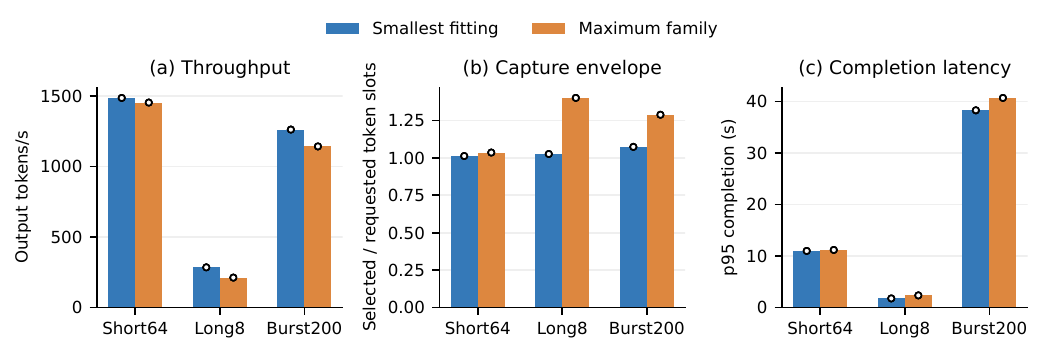}
\caption{\textbf{Graph selection over shared history.} Panels show (a) output throughput, (b) selected graph token slots divided by requested token slots and (c) p95 completion latency. Bars are medians and dots the three within-process repeats for smallest-fitting versus maximum-family selection from one fixed graph portfolio. The slot ratio describes captured shapes, not executed operations. Short64, Long8 and Burst200 contain 64 short prompts with 256 outputs, eight relatively longer prompts with 64 outputs, and 200 service prompts with 256 outputs. Registered storage is unchanged. Supplementary Note 3 reports the cross-policy output differences.}
\label{fig:s-shapes}
\end{figure}

Supplementary Fig.~\ref{fig:s-shapes} compares smallest-fitting and maximum-family graph selection at fixed graph portfolio, storage and two banks. Each setting has two warmups and three alternating within-process repetitions. The short, longer-input and service-burst traces respectively contain 64 times 256, eight times 64 and 200 times 256 outputs. Median throughput ratios of smallest-fitting to maximum-family selection are 1.023, 1.343 and 1.105, respectively. Across settings, token sequences differ for 1/\allowbreak{}64, 1/\allowbreak{}8 and 118/\allowbreak{}200 requests, although all repeats within a setting agree. These results include numerical-trajectory and scheduling changes.

\begin{figure}[!htbp]\centering
\includegraphics[width=\textwidth]{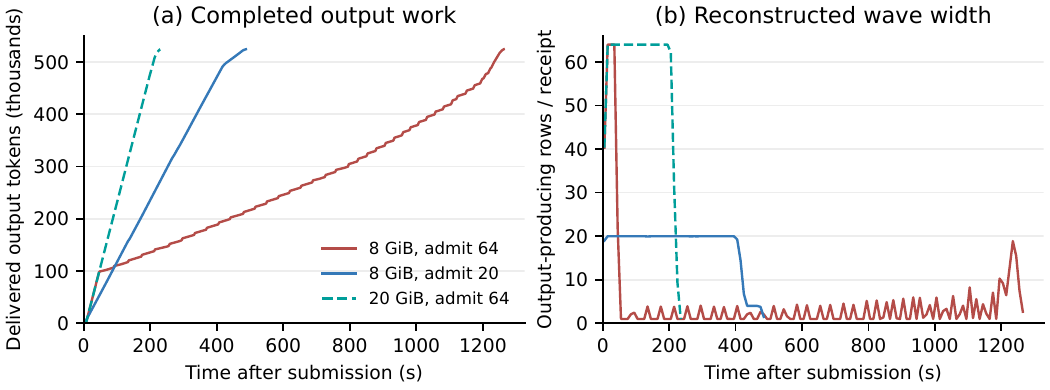}
\caption{\textbf{Admission relocates waiting under page pressure.} Left, completed output work over time; right, mean output-producing rows per receipt in ten-second bins. Curves show the first formal repetition of each setting on the same two-card host. The 20-request admission control keeps physical state, page budget, graphs and two banks unchanged from the 8 GiB default. Host-visible output deliveries are checked against the frozen planner's receipts. These are host-visible output observations, rather than device-utilization measurements.}
\label{fig:s-pressure}
\end{figure}

Supplementary Fig.~\ref{fig:s-pressure} reconstructs host-visible progress under page pressure. The 8 GiB default retains 64 resident seats, of which numerical candidate history consumes about 5.70 GiB per rank. A protected-progress policy prevents page-growth deadlock but can produce narrow batches. The admission intervention retains physical $C=R=64$, the same 1,712 pages, two banks and graph portfolio, while admitting at most 20 requests. The bound derives from the known capped trace, for which $20\times84\leq1,712$ pages.  Three within-process repeats per setting show the completion benefit and first-token penalty in Supplementary Fig.~\ref{fig:s-pressure}. Host replay verifies page grants and returns against actual receipts; it does not reconstruct internal numerical state or device utilization.

The storage accounting reconciles declared domains with activation receipts on both ranks. At 64 resident slots, recurrent candidates occupy 5.625 GiB per rank, convolution history 0.07324 GiB and other request data, continuation vectors and page maps the remainder of 5.69862 GiB. The 8 and 20 GiB controlled budgets leave page domains of 2.29883 and 14.28711 GiB, respectively. These are state-provider charges rather than complete device-memory peaks. Page capacity counts physical attention-history positions in this implementation; a hybrid-cache token count reported by another engine is not automatically the same resource. Source Data report the state and page totals for both budgets.

\FloatBarrier
\section*{Supplementary Note 4: Service cost, task scope and generality}\addcontentsline{toc}{section}{Supplementary Note 4: Service cost, task scope and generality}
Supplementary Table~\ref{tab:s-online} lists every online pair at the illustrated latency thresholds. Cost comparisons use common rates at which both engines meet the target in every session. The retrospective comparison uses each engine's highest tested qualifying rate. Rental price is a parameter, and the measured service window includes arrival gaps and drain.

The separate full Intern MMLU-Pro evaluation uses one pass per engine over 12,032 questions, five demonstrations per subject, thinking disabled and greedy decoding capped at 2,048 tokens. Correct counts are 9,856 and 9,832 for GenNova and vLLM; invalid-answer counts are 20 and 19, and cap-stop counts are 225 and 216. All assigned questions remain in the denominator. These categories can overlap and are reported separately in Source Data. This evaluation uses a separate protocol from the 200-question service subset.

The scientific workloads are text-only traces. The real-agent study has three pairs on an eight-task SWE-bench-Pro NodeBB subset and an additional ninth task measured separately; independent CPU/Docker grading is used. Repeated attempts do not expand the set of distinct tasks. TerminalBench execution and HLE image coverage remain outside the measured evidence. Performance checks compare short outputs, output budgets and tensor-parallel rank agreement.

\FloatBarrier
\section*{Supplementary Note 5: Arrival protocols and longer service traces}\addcontentsline{toc}{section}{Supplementary Note 5: Arrival protocols and longer service traces}
These earlier online experiments use fixed Poisson arrival traces with 200 requests, shared by both engines in each of three independent process pairs. Offered rates are 1, 2, 4 and 8 requests/s for fixed outputs, and 0.25, 0.5, 1 and 2 for natural outputs. Two full 200-request warmups with 256 outputs per request precede each sweep. The illustrative service-level objective (SLO) requires TTFT at most 5 seconds, request-average TPOT at most 50 ms and end-to-end latency at most 300 seconds. A rate qualifies only when at least 190 of 200 requests meet all three bounds in every run. Later long-context and mixed-service extensions retain their separately stated traces and cohorts.

Latency starts at intended arrival and includes injection delay and queueing. Service duration includes arrival gaps and final drain, but excludes initialization and warmup. For a full two-device hourly rental price $p$, throughput $Q$ output tokens/s and duration $T$ seconds, cost per million output tokens is $10^6p/(3600Q)$. Cost per 1,000 timely requests is $1000pT/(3600N_{\mathrm{timely}})$, undefined when no request meets all bounds. Price is a parameter, not an observed charge. Equal-price ratios use the same offered trace and SLO; selecting each engine's highest qualifying rate instead compares different offered demand. Finite traces measure service-window cost, not saturation capacity.

\paragraph{Longer service traces.}

Three additional process pairs extend the Intern trace to 600 requests at 0.25 and 0.5 requests/s. At 0.25 requests/s, both engines meet the target in every pair; the median GenNova/vLLM cost ratio per 1,000 timely requests at equal hourly price is 0.980 (range 0.976--0.985). At 0.5 requests/s, GenNova meets the target in all three pairs (600, 600, 595 timely requests), whereas vLLM misses it in all three (561, 401, 164); this rate therefore does not support a common-SLO cost comparison. The trace repeats 200 source questions in three shuffled blocks; it extends service duration rather than task diversity. The tables below give per-session and per-block results.

Three independently restarted process pairs use AB/BA/AB engine order and common Poisson arrivals within each pair. The middle pair reverses rate order. Each session passes qualification and two 200-request fixed-output warmups. Natural termination has an 8,192-token cap. A qualifying rate requires 570 of 600 requests to meet all three original bounds in every session. Offered-arrival waits, injection lag, queuing and drain remain inside the billed window; loading and warmup remain outside. All six original capsules and matching per-request offered arrivals are independently checked before this table is generated.
\begin{longtable}{@{}rrlrrrr@{}}
\caption{Longer online traces. Costs per 1,000 timely requests multiply the complete two-card hourly price.}\label{tab:s-sustained}\\
\toprule Pair & Rate & Engine & Timely & TTFT p95 & E2E p95 & Cost\\\midrule\endfirsthead
\toprule Pair & Rate & Engine & Timely & TTFT p95 & E2E p95 & Cost\\\midrule\endhead
1 & 0.25 & GenNova & 600/600 & 0.31 & 110.96 & 1.242\\
1 & 0.25 & vLLM & 598/600 & 1.17 & 194.32 & 1.267\\
1 & 0.5 & GenNova & 600/600 & 0.39 & 167.04 & 0.645\\
1 & 0.5 & vLLM & 561/600 & 1.76 & 291.26 & 0.724\\
2 & 0.25 & GenNova & 600/600 & 0.33 & 114.83 & 1.200\\
2 & 0.25 & vLLM & 600/600 & 1.23 & 191.04 & 1.219\\
2 & 0.5 & GenNova & 600/600 & 0.42 & 176.20 & 0.625\\
2 & 0.5 & vLLM & 401/600 & 15.20 & 306.19 & 0.984\\
3 & 0.25 & GenNova & 600/600 & 0.33 & 126.78 & 1.042\\
3 & 0.25 & vLLM & 593/600 & 1.30 & 218.30 & 1.068\\
3 & 0.5 & GenNova & 595/600 & 0.47 & 205.45 & 0.554\\
3 & 0.5 & vLLM & 164/600 & 140.30 & 387.44 & 2.335\\
\bottomrule\end{longtable}
\begingroup\footnotesize\begin{longtable}{@{}rrlrrrrr@{}}
\caption{Delivered throughput and additional tail metrics. TPOT is request-average and reported in milliseconds; TTFT and completion are seconds.}\\
\toprule Pair & Rate & Engine & Tokens/s & TTFT p99 & TPOT p95 & TPOT p99 & E2E p99\\\midrule\endfirsthead
\toprule Pair & Rate & Engine & Tokens/s & TTFT p99 & TPOT p95 & TPOT p99 & E2E p99\\\midrule\endhead
1 & 0.25 & GenNova & 728.7 & 0.36 & 17.68 & 18.71 & 125.21\\
1 & 0.25 & vLLM & 733.9 & 1.36 & 28.25 & 29.85 & 207.97\\
1 & 0.5 & GenNova & 1409.3 & 0.44 & 23.87 & 24.92 & 182.46\\
1 & 0.5 & vLLM & 1326.5 & 7.04 & 41.90 & 44.24 & 323.06\\
2 & 0.25 & GenNova & 752.2 & 0.37 & 16.66 & 17.69 & 125.18\\
2 & 0.25 & vLLM & 752.9 & 1.38 & 28.14 & 29.74 & 211.88\\
2 & 0.5 & GenNova & 1449.0 & 0.50 & 24.79 & 25.78 & 187.70\\
2 & 0.5 & vLLM & 1400.7 & 19.16 & 42.02 & 43.21 & 336.23\\
3 & 0.25 & GenNova & 888.4 & 0.37 & 18.57 & 19.34 & 138.56\\
3 & 0.25 & vLLM & 882.9 & 5.13 & 32.25 & 35.60 & 242.48\\
3 & 0.5 & GenNova & 1678.8 & 3.50 & 29.24 & 29.97 & 225.25\\
3 & 0.5 & vLLM & 1432.4 & 146.01 & 43.67 & 45.64 & 418.36\\
\bottomrule\end{longtable}\endgroup
Rates label the exponential-arrival parameter; each finite realization can have a different arrival span. Paired engines receive exactly the same offered times. Source Data report that span, realized interarrival rate and drain time, so round-to-round load variation remains visible.
Threshold exceedances can overlap: a request may miss both its first-token and completion bounds. We distinguish injection lateness from time spent inside the engine before first output. The latter still combines engine queueing and execution; it is not a direct scheduler trace. Pair-specific Poisson arrivals and output trajectories differ, and the middle pair reverses rate order, so cross-round variation alone cannot establish a causal explanation.
\begingroup\footnotesize\begin{longtable}{@{}rrlrrrrr@{}}
\caption{Threshold failures, injection lateness and peak unfinished requests. Categories overlap; peak includes requests offered but not completed.}\\
\toprule Pair & Rate & Engine & TTFT & TPOT & E2E & Lag $>1$ s & Peak unfinished\\\midrule\endfirsthead
\toprule Pair & Rate & Engine & TTFT & TPOT & E2E & Lag $>1$ s & Peak unfinished\\\midrule\endhead
1 & 0.25 & GenNova & 0 & 0 & 0 & 0 & 27\\
1 & 0.25 & vLLM & 2 & 0 & 0 & 0 & 33\\
1 & 0.5 & GenNova & 0 & 0 & 0 & 0 & 44\\
1 & 0.5 & vLLM & 20 & 0 & 19 & 1 & 70\\
2 & 0.25 & GenNova & 0 & 0 & 0 & 0 & 24\\
2 & 0.25 & vLLM & 0 & 0 & 0 & 0 & 32\\
2 & 0.5 & GenNova & 0 & 0 & 0 & 0 & 48\\
2 & 0.5 & vLLM & 176 & 0 & 39 & 1 & 75\\
3 & 0.25 & GenNova & 0 & 0 & 0 & 0 & 27\\
3 & 0.25 & vLLM & 7 & 0 & 0 & 0 & 45\\
3 & 0.5 & GenNova & 5 & 0 & 0 & 0 & 69\\
3 & 0.5 & vLLM & 420 & 2 & 99 & 0 & 138\\
\bottomrule\end{longtable}\endgroup

\clearpage
\begin{longtable}{@{}llrrr@{}}
\caption{Individual fixed-output pairs. Throughput is output tokens/s; every request emits 256 tokens. Each row is one independent process pair.}\label{tab:s-primary}\\
\toprule Model / workload & Pair & GenNova & vLLM & Ratio\\\midrule\endfirsthead
\toprule Model / workload & Pair & GenNova & vLLM & Ratio\\\midrule\endhead
Qwen / Frontier Olympiad & 1 & 1828.45 & 1162.70 & 1.573\\
Qwen / Frontier Research & 1 & 1715.70 & 1201.18 & 1.428\\
Qwen / HLE Gold & 1 & 1752.76 & 612.79 & 2.860\\
Qwen / HLE Revision & 1 & 1741.30 & 606.76 & 2.870\\
Qwen / MMLU & 1 & 1259.97 & 676.26 & 1.863\\
Qwen / Frontier Olympiad & 2 & 1829.71 & 1217.28 & 1.503\\
Qwen / Frontier Research & 2 & 1719.52 & 1194.01 & 1.440\\
Qwen / HLE Gold & 2 & 1756.92 & 585.07 & 3.003\\
Qwen / HLE Revision & 2 & 1745.62 & 591.08 & 2.953\\
Qwen / MMLU & 2 & 1261.49 & 709.45 & 1.778\\
Qwen / Frontier Olympiad & 3 & 1831.23 & 431.36 & 4.245\\
Qwen / Frontier Research & 3 & 1721.63 & 1197.29 & 1.438\\
Qwen / HLE Gold & 3 & 1756.59 & 605.41 & 2.901\\
Qwen / HLE Revision & 3 & 1745.09 & 598.65 & 2.915\\
Qwen / MMLU & 3 & 1262.58 & 683.17 & 1.848\\
Intern / Frontier Olympiad & 1 & 1908.66 & 1357.72 & 1.406\\
Intern / Frontier Research & 1 & 1797.00 & 902.07 & 1.992\\
Intern / HLE Gold & 1 & 1834.02 & 582.49 & 3.149\\
Intern / HLE Revision & 1 & 1814.34 & 623.85 & 2.908\\
Intern / MMLU & 1 & 1264.32 & 665.01 & 1.901\\
Intern / Frontier Olympiad & 2 & 1902.86 & 1368.99 & 1.390\\
Intern / Frontier Research & 2 & 1791.28 & 946.36 & 1.893\\
Intern / HLE Gold & 2 & 1828.11 & 625.42 & 2.923\\
Intern / HLE Revision & 2 & 1805.06 & 626.29 & 2.882\\
Intern / MMLU & 2 & 1262.05 & 696.37 & 1.812\\
Intern / Frontier Olympiad & 3 & 1904.83 & 858.51 & 2.219\\
Intern / Frontier Research & 3 & 1795.89 & 956.81 & 1.877\\
Intern / HLE Gold & 3 & 1831.96 & 661.93 & 2.768\\
Intern / HLE Revision & 3 & 1808.76 & 636.30 & 2.843\\
Intern / MMLU & 3 & 1264.17 & 696.86 & 1.814\\
\bottomrule\end{longtable}

\clearpage
\begin{longtable}{@{}llrrrrr@{}}
\caption{Individual online pairs at the stated latency bounds. Timely counts are out of 200; 190 are required. Costs multiply the full two-card hourly price and are per 1,000 timely requests. Failed attainment remains visible.}\label{tab:s-online}\\
\toprule Model / trace & Rate & Pair & S timely & V timely & S cost & V cost\\\midrule\endfirsthead
\toprule Model / trace & Rate & Pair & S timely & V timely & S cost & V cost\\\midrule\endhead
Intern / Fixed & 1 & 1 & 200 & 124 & 0.299 & 0.490\\
Intern / Fixed & 1 & 2 & 200 & 166 & 0.299 & 0.366\\
Intern / Fixed & 1 & 3 & 200 & 183 & 0.299 & 0.333\\
Intern / Fixed & 2 & 1 & 200 & 1 & 0.152 & 34.141\\
Intern / Fixed & 2 & 2 & 200 & 0 & 0.152 & --\\
Intern / Fixed & 2 & 3 & 200 & 3 & 0.152 & 11.452\\
Intern / Fixed & 4 & 1 & 200 & 0 & 0.080 & --\\
Intern / Fixed & 4 & 2 & 200 & 0 & 0.080 & --\\
Intern / Fixed & 4 & 3 & 200 & 0 & 0.080 & --\\
Intern / Fixed & 8 & 1 & 62 & 0 & 0.197 & --\\
Intern / Fixed & 8 & 2 & 39 & 0 & 0.320 & --\\
Intern / Fixed & 8 & 3 & 54 & 0 & 0.227 & --\\
Intern / EOS & 0.25 & 1 & 200 & 200 & 1.235 & 1.281\\
Intern / EOS & 0.25 & 2 & 200 & 200 & 1.252 & 1.283\\
Intern / EOS & 0.25 & 3 & 200 & 200 & 1.272 & 1.281\\
Intern / EOS & 0.5 & 1 & 200 & 160 & 0.706 & 0.966\\
Intern / EOS & 0.5 & 2 & 200 & 157 & 0.684 & 1.000\\
Intern / EOS & 0.5 & 3 & 200 & 151 & 0.711 & 1.041\\
Intern / EOS & 1 & 1 & 110 & 79 & 0.991 & 1.735\\
Intern / EOS & 1 & 2 & 106 & 79 & 1.012 & 1.684\\
Intern / EOS & 1 & 3 & 112 & 73 & 0.941 & 1.790\\
Intern / EOS & 2 & 1 & 79 & 57 & 1.244 & 2.201\\
Intern / EOS & 2 & 2 & 80 & 53 & 1.220 & 2.538\\
Intern / EOS & 2 & 3 & 78 & 58 & 1.263 & 2.205\\
Qwen / Fixed & 1 & 1 & 200 & 163 & 0.299 & 0.373\\
Qwen / Fixed & 1 & 2 & 200 & 87 & 0.299 & 0.698\\
Qwen / Fixed & 1 & 3 & 200 & 164 & 0.299 & 0.372\\
Qwen / Fixed & 2 & 1 & 200 & 17 & 0.152 & 1.922\\
Qwen / Fixed & 2 & 2 & 200 & 27 & 0.152 & 1.170\\
Qwen / Fixed & 2 & 3 & 200 & 3 & 0.152 & 11.155\\
Qwen / Fixed & 4 & 1 & 200 & 0 & 0.080 & --\\
Qwen / Fixed & 4 & 2 & 200 & 0 & 0.080 & --\\
Qwen / Fixed & 4 & 3 & 200 & 0 & 0.080 & --\\
Qwen / Fixed & 8 & 1 & 41 & 0 & 0.301 & --\\
Qwen / Fixed & 8 & 2 & 41 & 0 & 0.302 & --\\
Qwen / Fixed & 8 & 3 & 57 & 0 & 0.215 & --\\
Qwen / EOS & 0.25 & 1 & 200 & 200 & 1.232 & 1.305\\
Qwen / EOS & 0.25 & 2 & 200 & 200 & 1.255 & 1.261\\
Qwen / EOS & 0.25 & 3 & 200 & 200 & 1.241 & 1.275\\
Qwen / EOS & 0.5 & 1 & 200 & 151 & 0.706 & 1.034\\
Qwen / EOS & 0.5 & 2 & 200 & 147 & 0.726 & 1.030\\
Qwen / EOS & 0.5 & 3 & 200 & 128 & 0.709 & 1.258\\
Qwen / EOS & 1 & 1 & 107 & 75 & 1.020 & 1.852\\
Qwen / EOS & 1 & 2 & 104 & 76 & 1.047 & 1.825\\
Qwen / EOS & 1 & 3 & 108 & 78 & 1.018 & 1.744\\
Qwen / EOS & 2 & 1 & 79 & 62 & 1.270 & 2.148\\
Qwen / EOS & 2 & 2 & 75 & 60 & 1.410 & 2.144\\
Qwen / EOS & 2 & 3 & 73 & 58 & 1.460 & 2.296\\
\bottomrule\end{longtable}

\FloatBarrier
\section*{Supplementary Note 6: Service workload definitions}\addcontentsline{toc}{section}{Supplementary Note 6: Service workload definitions}
Mixed serving contains 200 prompts with 100 fixed 128-token and 100 fixed 2,048-token outputs. The same request order and output budgets receive either one arrival per second or four simultaneous cohorts of 50, over the same 199-second arrival horizon. All latency metrics include offered-arrival waiting, injection delay and queueing. Supplementary Note~8 reports the three independent pairs, class-specific tails and cost coefficients.

Qasper uses the complete 200-question LongBench subset and its document-question prompt, wrapped once in non-thinking mode, with no input truncation. Inputs contain 1,040,992 tokens in total and a maximum of 21,843 tokens per request. Fixed-output requests emit 256 tokens; natural requests stop at EOS or a 128-token cap. Natural output volumes can differ between engines.

\FloatBarrier
\section*{Supplementary Note 7: Scheduling policy and continuation latency}\addcontentsline{toc}{section}{Supplementary Note 7: Scheduling policy and continuation latency}
\paragraph{Why prefill priority can stall continuation.}
A separate diagnostic with prefill priority replays the complete natural-output Qasper trace and records every host batch instruction, immutable device receipt, and CANN kernel timeline on both ranks. Profiling is excluded from performance estimates. We match all ordered graph invocations to device kernel groups and check submission-before-execution and execution-before-receipt bounds. The two-token example finishes prefill and publishes its first token while other resident prompts remain unfinished. The application withholds its draft-seeding step while those prompts can advance; only after seeding can verification deliver the next token. This is a host selection policy applied to device-owned state.
On rank 0, 84 intervening prefill invocations process 340,293 prompt tokens before the second delivery. The profiled delivery gap is 21.18 s; prefill kernel spans occupy 21.06 s of that interval. The free-page count never falls below 7,261 during those invocations. The trace therefore identifies a continuation withheld behind prompt processing, rather than a token already computed and left waiting for host publication. Kernel spans include intra-graph gaps and are not a utilization measurement.

\begin{figure}[!htbp]\centering
\includegraphics[width=.98\textwidth]{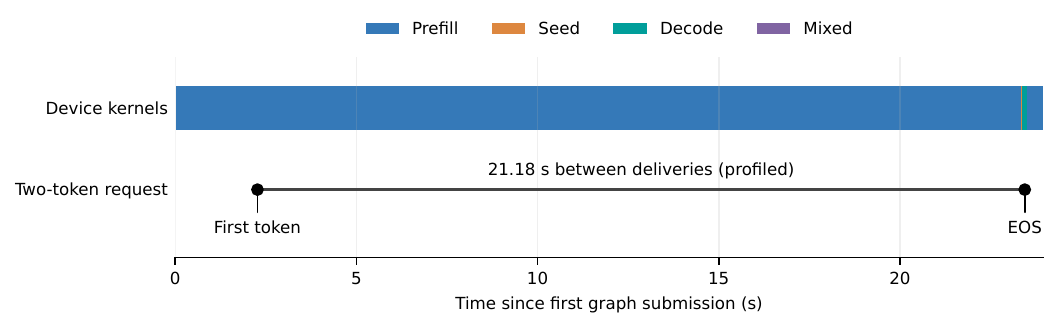}
\caption{Measured rank-0 device kernel spans and host deliveries for the matched two-token request in a separate full-trace profile. Each span runs from the first to the last measured kernel of an ordered graph invocation. Colours identify the actual instruction type; both-rank sequence and receipt checks are retained. The interval illustrates seed deferral while other prompts execute, not device inactivity. These profiled times do not enter the performance table.}\label{fig:qasper-scheduler-timeline}\end{figure}

\paragraph{Changing scheduling policy within the same execution contract.}
We retain the same physical capacities, numerical operators, captured programs, device metadata and asynchronous runtime, and change only host selection. Early seeding submits available seed work without waiting for the remaining prompts. Continuation-first additionally places ready verification rows before prompt rows. A fresh process runs the same qualifications and two full-trace warmups, then three counterbalanced policy rotations; the second rotation reverses natural/fixed case order. These are repeated within-process controls, not additional independent-process engine pairs. Compiler-cache reuse affects setup only. The live controls can select different graphs and output trajectories, so they are distinct from the fixed-instruction-stream overlap experiment.

\begin{table}[!htbp]\centering\small
\begin{tabular}{@{}llrrrrr@{}}\toprule
Mode & Policy & Tokens/s & \shortstack{TTFT p95\\(s)} & \shortstack{TPOT p95\\(ms)} & \shortstack{E2E p95\\(s)} & Timely\\\midrule
EOS128 & Prefill-first & 62.2 & 63.63 & 3657.10 & 66.86 & 0/\allowbreak{}200\\
EOS128 & Early seed & 61.5 & 65.44 & 3710.30 & 67.74 & 0/\allowbreak{}200\\
EOS128 & Continuation-first & 62.0 & 65.76 & 263.13 & 67.02 & 0/\allowbreak{}200\\
Fixed256 & Prefill-first & 559.0 & 80.02 & 141.14 & 90.25 & 0/\allowbreak{}200\\
Fixed256 & Early seed & 554.4 & 81.29 & 146.81 & 91.25 & 0/\allowbreak{}200\\
Fixed256 & Continuation-first & 584.2 & 78.53 & 118.31 & 86.39 & 0/\allowbreak{}200\\
\bottomrule\end{tabular}
\caption{Medians of three within-process policy repetitions; timely counts are identical across repetitions. The existing joint bounds are unchanged. Natural output has a 128-token cap; Fixed256 emits exactly 51,200 tokens. Warm-service windows exclude setup and warmup. The authors retain individual repetitions and output agreement in the archived source data.}\label{tab:qasper-policy-controls}\end{table}

\begin{figure}[!htbp]\centering
\includegraphics[width=.98\textwidth]{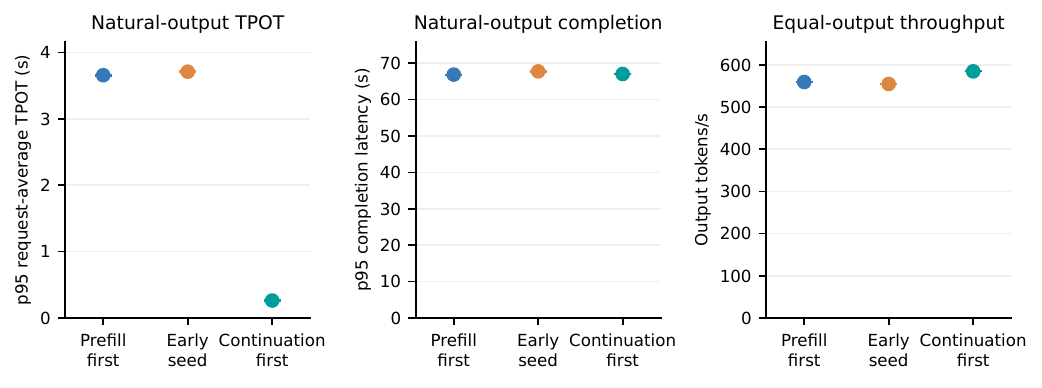}
\caption{The same execution contract under three host policies. Markers show the median and bars the range of three counterbalanced within-process repetitions. Natural-output latency and fixed-output throughput remain separate. No profiled observation enters these plots.}\label{fig:qasper-policy-controls}\end{figure}

Early seeding yields a natural-output p95 TPOT median of 3.710 s, compared with 3.657 s under prefill priority. For equal 256-token outputs, its median paired throughput ratio to prefill priority is 0.992, and its equal-hourly-price token-cost ratio is 1.008. Natural-output token sequences exactly match the paired prefill-first result for 177 of 200 requests.

Continuation-first yields a natural-output p95 TPOT median of 0.263 s, compared with 3.657 s under prefill priority. For equal 256-token outputs, its median paired throughput ratio to prefill priority is 1.045, and its equal-hourly-price token-cost ratio is 0.957. Natural-output token sequences exactly match the paired prefill-first result for 165 of 200 requests.

Relative to prefill priority, continuation priority reduces the p95 of request-average TPOT while retaining the same numerical programs and state allocation. The following results quantify its prompt-latency and output changes.

Comparing prefill priority with continuation priority, natural-output TTFT p95 rises from 63.63 to 65.76 s and completion p95 rises from 66.86 to 67.02 s. No repeat of any policy attains the joint latency target. For Fixed256, complete token sequences match the paired prefill-first policy on 13 of 200 requests; the policy changes numerical trajectories as well as scheduling.

A separate process executing the continuation-first application, without the experimental method override, repeats qualification and two full-trace warmups. Its natural-output TPOT p95 is 0.263 s, and Fixed256 completes in 87.83 s (582.9 output tokens/s). On both ranks, all 200 complete token sequences in each mode exactly match each of the three continuation-first controls. Numerical library hashes are unchanged. This confirmation is reported separately from the performance pairs.
\FloatBarrier
\section*{Supplementary Note 8: Independent long-context and mixed-service pairs}\addcontentsline{toc}{section}{Supplementary Note 8: Independent long-context and mixed-service pairs}
\paragraph{Independent complete-engine measurements.}
Qasper and mixed-length serving each use three independent process pairs in alternating engine order. GenNova uses continuation priority. Each pair retains the same input trace, physical capacities and fixed vLLM configuration, with both engines running sequentially on the same two-device host. Every session repeats qualification and two warmups over all 200 prompts with 256 fixed outputs; warmups submit requests together. Private compilation caches are initially empty. Service timings include remaining compilation but exclude initialization and warmup.

The workload definitions in Supplementary Note~6 apply to these independent pairs. Inputs are untruncated; the fixed-output and natural-output cases retain their separate output budgets.

Within-pair throughput ratios are 2.135, 2.125 and 2.041 for Qasper fixed256; 1.163, 1.125 and 1.162 for mixed smooth; and 1.110, 1.059 and 1.067 for mixed burst. The median equal-price fixed-token cost ratios are 0.471, 0.861 and 0.937. Medians of paired ratios need not equal ratios of engine medians. Natural-output costs are descriptive, not equal-quality comparisons.

No mode at these offered loads establishes a three-pair common-SLO cost comparison. The separate rate/cohort confirmations identify lower offered loads where every session of both engines meets the target. Two baseline launch attempts failed before engine readiness because of the external multiprocessing launcher; both failures remain in the inventory and contribute no service measurement.

\begin{figure}[!htbp]\centering\includegraphics[width=.98\textwidth]{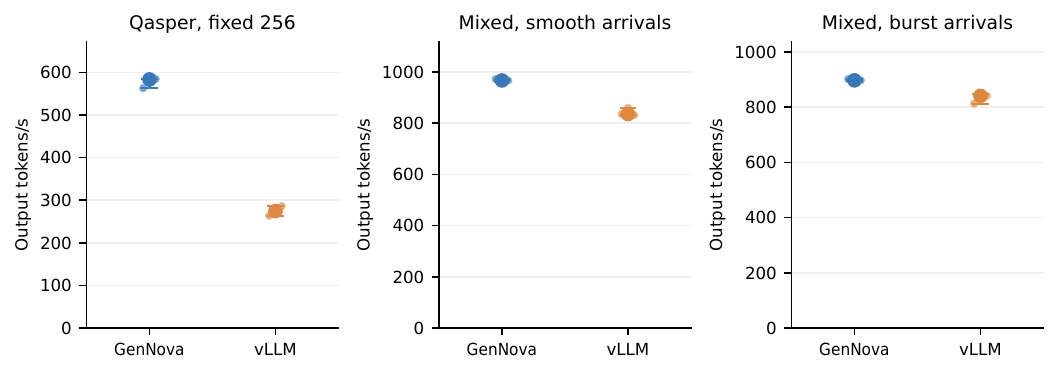}
\caption{Complete-engine fixed-output throughput. Markers show medians across three independent sessions, bars span those sessions, and faint points show individual observations.}\label{fig:service-throughput}\end{figure}
\begin{figure}[!htbp]\centering\includegraphics[width=.98\textwidth]{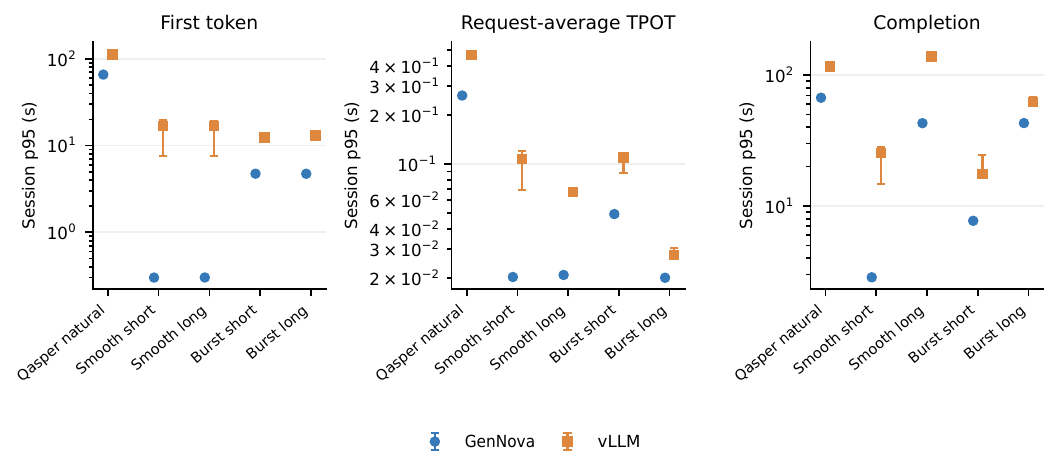}
\caption{Complete-engine tail latency. Markers summarize three session p95 values and bars show their range; the scale is logarithmic. Mixed-serving tails use offered arrival times and separate short/long classes. Qasper uses natural termination and can change output trajectories.}\label{fig:service-latency}\end{figure}

\begin{table}[!htbp]\centering\small\resizebox{.98\textwidth}{!}{\begin{tabular}{@{}llrrrrrr@{}}\toprule
Workload & Engine & Tokens/s & TTFT p95 (s) & TPOT p95 (ms) & E2E p95 (s) & Timely by round & Token cost coeff.\\\midrule
Qasper fixed256 & GenNova & 583.4 & 78.64 & 118.48 & 86.51 & 0/\allowbreak{}0/\allowbreak{}0 & 0.476\\
Qasper fixed256 & vLLM & 274.5 & 162.72 & 283.35 & 185.24 & 0/\allowbreak{}0/\allowbreak{}0 & 1.012\\
Qasper EOS128 & GenNova & 61.9 & 65.85 & 263.32 & 67.12 & 0/\allowbreak{}0/\allowbreak{}0 & 4.489\\
Qasper EOS128 & vLLM & 34.8 & 112.88 & 466.34 & 116.24 & 0/\allowbreak{}0/\allowbreak{}0 & 7.982\\
Mixed smooth & GenNova & 966.9 & 0.30 & 20.51 & 41.89 & 200/\allowbreak{}200/\allowbreak{}200 & 0.287\\
Mixed smooth & vLLM & 835.8 & 16.93 & 90.14 & 136.43 & 16/\allowbreak{}34/\allowbreak{}29 & 0.332\\
Mixed burst & GenNova & 897.3 & 4.74 & 47.10 & 42.69 & 197/\allowbreak{}196/\allowbreak{}197 & 0.310\\
Mixed burst & vLLM & 841.2 & 13.08 & 82.99 & 60.93 & 36/\allowbreak{}34/\allowbreak{}34 & 0.330\\
\bottomrule\end{tabular}}\caption{Medians across three independent sessions; timely counts are out of 200 requests per session. Cost coefficients multiply the complete two-device hourly rental price to give cost per million output tokens. Natural-output coefficients use each engine's delivered token count. Joint-SLO cost eligibility is evaluated separately.}\label{tab:service-summary}\end{table}

\begin{table}[!htbp]\centering\small\resizebox{.98\textwidth}{!}{\begin{tabular}{@{}lllrrrrrr@{}}\toprule
Workload & Class & Engine & TTFT p95 & TTFT p99 & TPOT p95 & TPOT p99 & E2E p95 & E2E p99\\\midrule
Qasper EOS128 & all & GenNova & 65.850 & 66.919 & 0.263 & 0.268 & 67.115 & 67.505\\
Qasper EOS128 & all & vLLM & 112.882 & 118.584 & 0.466 & 0.472 & 116.243 & 119.836\\
Mixed smooth & short & GenNova & 0.300 & 0.368 & 0.020 & 0.021 & 2.852 & 2.891\\
Mixed smooth & short & vLLM & 16.934 & 17.820 & 0.108 & 0.125 & 25.262 & 27.550\\
Mixed smooth & long & GenNova & 0.301 & 0.381 & 0.021 & 0.021 & 42.906 & 43.688\\
Mixed smooth & long & vLLM & 16.924 & 17.665 & 0.067 & 0.070 & 138.620 & 144.266\\
Mixed burst & short & GenNova & 4.743 & 4.763 & 0.049 & 0.051 & 7.704 & 7.901\\
Mixed burst & short & vLLM & 12.423 & 14.040 & 0.110 & 0.123 & 17.629 & 17.970\\
Mixed burst & long & GenNova & 4.731 & 4.750 & 0.020 & 0.020 & 42.960 & 43.453\\
Mixed burst & long & vLLM & 13.104 & 14.039 & 0.028 & 0.029 & 62.220 & 63.109\\
\bottomrule\end{tabular}}\caption{Latency tails in seconds. Each cell is the median of three separately computed session percentiles; requests are not pooled across sessions. Full session values, ranges and failures are retained in source data.}\label{tab:service-class-tails}\end{table}

\FloatBarrier
\section*{Supplementary Note 9: Initial SLO confirmations and compilation-cache effects}\addcontentsline{toc}{section}{Supplementary Note 9: Initial SLO confirmations and compilation-cache effects}
\paragraph{Independent checks of initially eligible points.} The rate/cohort scan selects a smooth trace at 0.5 requests/s and ten-request cohorts at 1 request/s. Both use the same 200 prompts: 100 fixed 128-token outputs and 100 fixed 2,048-token outputs. Each candidate receives three fresh process pairs in alternating engine order. Every request must jointly meet TTFT at most 5 s, request-average TPOT at most 50 ms and completion within 300 s; a session must have at least 190 timely requests. Neither candidate passes in both engines in every round.

\begin{table}[!htbp]\centering\small\begin{tabular}{rrlrrr}\toprule Cohort & Rate & Engine & \shortstack{Timely requests\\rounds 1--3} & \shortstack{Output\\tokens/s} & \shortstack{TPOT p95/p99\\(ms)}\\\midrule

1 & 0.5 & GenNova & 200, 200, 200 & 523.6 & 12.57/\allowbreak{}12.90 \\

1 & 0.5 & vLLM & 189, 199, 193 & 506.4 & 34.34/\allowbreak{}38.90 \\

10 & 1 & GenNova & 200, 200, 200 & 953.9 & 21.89/\allowbreak{}23.01 \\

10 & 1 & vLLM & 194, 187, 189 & 898.3 & 38.27/\allowbreak{}70.06 \\

\bottomrule\end{tabular}\caption{Initial candidate confirmations with an initially empty kernel cache in each process. Throughput and latency entries are medians of the three session values. }\label{tab:initial-slo-confirmations}\end{table}

\paragraph{Compilation during the measured service window.} The two standard warmups each issue all 200 requests with 256 output tokens; they do not exhaust the kernel specializations used by mixed lengths. Across the six baseline measurements above, all 15 global delivery gaps longer than one second while submitted requests remain unfinished coincide with new Triton intermediate representation and compiled binary files for the GDN chunk-dot-product kernel. The first independently restarted five-request-cohort measurement at 0.25 requests/s exhibits the same association in six gaps of 5.17--5.28 s and has only 176 timely requests, despite 200 in discovery. Its maximum injection delay is 10.4 ms, and sampled CPU-quota throttling does not increase across these gaps. This coincidence is consistent with first-use compilation contributing to the stalls, but does not measure its contribution to each gap. Compilation is included in the measured durations. Prepared-cache experiments use a separate initial condition.

\FloatBarrier
\section*{Supplementary Note 10: Common-SLO cost across arrival rates and cohort sizes}\addcontentsline{toc}{section}{Supplementary Note 10: Common-SLO cost across arrival rates and cohort sizes}
\paragraph{A common service objective.} We use continuation priority and the full baseline configuration. Each trace contains the same 200 prompts and 217,600 output tokens: 100 requests produce 128 tokens and 100 produce 2,048 tokens. We vary only the arrival rate and simultaneous cohort size. For a rate $r$, the last arrival occurs at $199/r$ seconds; equal-size cohorts are evenly spaced across this horizon. Cohort sizes 1 and 10 use device group A, while sizes 25 and 50 use group B. Every engine comparison and its subsequent confirmations stay on the same group. A timely request must jointly meet arrival-relative TTFT $\leq5$~s, request-average TPOT $\leq50$~ms, and completion time $\leq300$~s. A session passes when at least 190 of 200 requests are timely.

\paragraph{Discovery and independent confirmation.} One discovery process per engine measures all six points assigned to its device group after qualification and two full 200-request, fixed-256-token warmups. We select the highest jointly passing tested rate for each cohort size. Each candidate then receives three fresh process pairs in alternating engine order. A point is accepted only if both engines pass in every pair. Failed confirmations are retained; the next lower jointly passing discovery rate, if any, is tested in three new pairs. Discovery samples never enter confirmation summaries. Per-session quantiles are summarized across sessions rather than pooling requests.

\paragraph{Compilation-cache initial condition.} The initial scan and confirmations use fresh per-session Triton caches and two full 200-request, fixed-256-token warmups. New kernel specializations still appear during service. A subsequent, separately frozen experiment prepares a separate kernel cache for each engine from the union of all completed same-version experiments on device group B, without selecting donors by performance. Each fresh process receives a private identical copy; graph objects, model state and outputs are not reused. It directly tests cohorts of one at 0.5 requests/s and five at 0.25 requests/s in three new pairs. These are prespecified points, not maxima of a new grid. E and P denote initially empty and prepared kernel caches in the confirmation tables and figure. Both retain the original qualification and two warmups. Any remaining service-time compilation is included, not subtracted; preparation and startup are reported separately. Results from the two cache conditions are not pooled.

\paragraph{Measurement exclusions.} 3 discovery measurements overlapped document compilation on the host. Every affected cell was replayed in a fresh process with the same qualification, warmups, input trace, engine version, and configuration; none was selected for replay by its performance. The effective grid uses these uncontended replays. The original cells remain in the source data with explicit exclusion flags. Replays preserve discovery pass/fail status, and the three confirmation pairs remain separate measurements.

\paragraph{Five-request cohorts.} Before confirmation of the ten-request-cohort result, a supplemental scan was specified for cohorts of five at 0.25, 0.5 and 1 requests/s on device group B. The ten-request-cohort confirmation failed, triggering three fresh confirmation pairs for the smaller-cohort candidate. Engine settings and the SLO were unchanged.

\begin{figure}[!htbp]\centering\includegraphics[width=\textwidth]{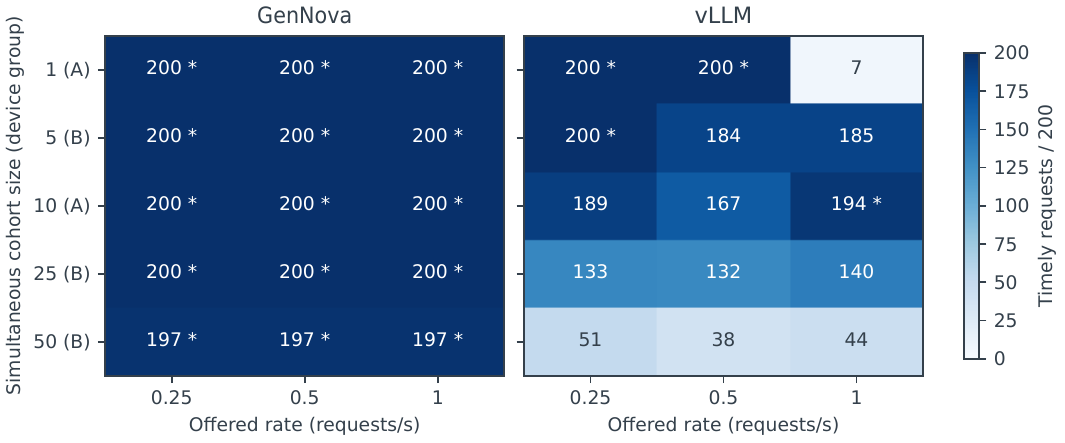}\caption{Rate/cohort discovery. Cells show timely requests out of 200; an asterisk marks at least 190. Each discovery point uses one session per engine. Device groups A and B are analyzed separately.}\label{fig:slo-discovery}\end{figure}

\begin{table}[!htbp]\centering\small\begin{tabular}{rrlrrc}\toprule Cohort & Rate (req/s) & Group & GenNova timely & vLLM timely & Joint pass\\\midrule

1 & 0.25 & A & 200 & 200 & yes \\

1 & 0.5 & A & 200 & 200 & yes \\

1 & 1 & A & 200 & 7 & no \\

5 & 0.25 & B & 200 & 200 & yes \\

5 & 0.5 & B & 200 & 184 & no \\

5 & 1 & B & 200 & 185 & no \\

10 & 0.25 & A & 200 & 189 & no \\

10 & 0.5 & A & 200 & 167 & no \\

10 & 1 & A & 200 & 194 & yes \\

25 & 0.25 & B & 200 & 133 & no \\

25 & 0.5 & B & 200 & 132 & no \\

25 & 1 & B & 200 & 140 & no \\

50 & 0.25 & B & 197 & 51 & no \\

50 & 0.5 & B & 197 & 38 & no \\

50 & 1 & B & 197 & 44 & no \\

\bottomrule\end{tabular}\caption{All discovery points at the fixed pass threshold.}\end{table}

\paragraph{Confirmed operating points.} Table~\ref{tab:slo-confirmed} gives all accepted points. Each row represents six independently initialized sessions. The plotted intervals span the three session values for each engine; they are not confidence intervals. The output work and offered trace are identical within each pair. Rate maxima are maxima of the tested grid, not estimates of saturation capacity.

\begin{table}[!htbp]\centering\small\begin{tabular}{rrlll}\toprule Cohort & Rate & \shortstack{Timely requests\\GenNova; vLLM} & \shortstack{Throughput\\ratio} & \shortstack{Cost ratio\\median [range]}\\\midrule

1 (E) & 0.25 & 200,200,200; 197,196,196 & 1.010 & 0.970 [0.970, 0.976] \\

1 (P) & 0.5 & 200,200,200; 199,199,198 & 1.031 & 0.963 [0.960, 0.965] \\

5 (P) & 0.25 & 200,200,200; 200,200,200 & 1.007 & 0.993 [0.991, 0.994] \\

\bottomrule\end{tabular}\caption{Fresh three-pair confirmations. Throughput ratios are GenNova/vLLM; lower cost ratios favor GenNova. Cost entries are the median and range of within-pair ratios for 1,000 timely requests at equal hourly price.}\label{tab:slo-confirmed}\end{table}

\begin{figure}[!htbp]\centering\includegraphics[width=\textwidth]{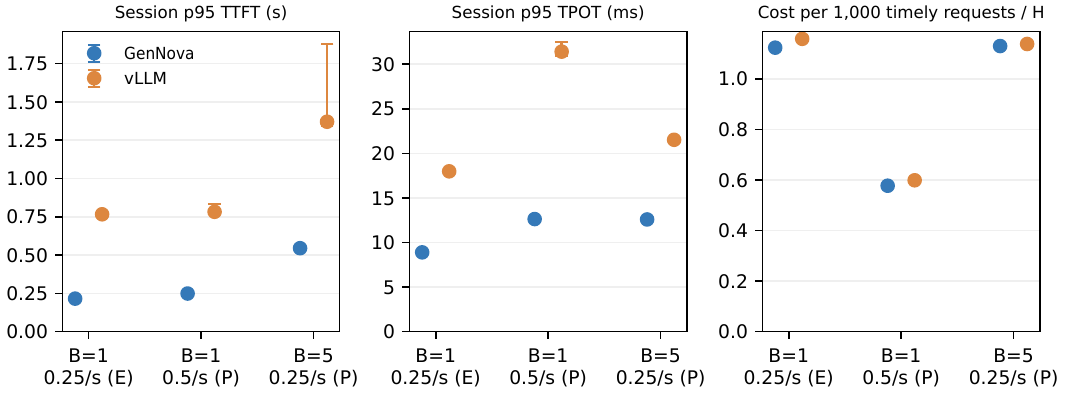}\caption{Accepted operating points: median and range across three independent sessions per engine. TPOT is request-average delivery time per output token after the first; the plotted value is its session p95. $H$ is the hourly rental price of the entire two-device allocation.}\label{fig:slo-confirmation}\end{figure}

\paragraph{Service-window cost.} For session duration $T$ and timely-request count $N_{\mathrm{SLO}}$, the rental cost per 1,000 timely requests is $H\,1000T/(3600N_{\mathrm{SLO}})$. The window includes offered-arrival gaps, injection delay, queueing, and final drain. Startup, capture, and warmup are reported separately. No absolute rental price is assumed. Ratios use equal $H$ for the engines on the same device group; differing prices multiply the reported ratio by $H_{\mathrm{GenNova}}/H_{\mathrm{vLLM}}$. At low arrival rates, the common offered horizon can dominate the service window, so a throughput advantage under heavier load need not translate into comparable savings here.

\begin{table}[!htbp]\centering\small\begin{tabular}{rrlrrr}\toprule Cohort & Rate & Engine & \shortstack{Output\\tokens/s} & \shortstack{Cost / $H$\\1,000 timely} & \shortstack{Cost / $H$\\million tokens}\\\midrule

1 (E) & 0.25 & GenNova & 269.0 & 1.1235 & 1.0326 \\

1 (E) & 0.25 & vLLM & 266.2 & 1.1584 & 1.0434 \\

1 (P) & 0.5 & GenNova & 523.5 & 0.5773 & 0.5306 \\

1 (P) & 0.5 & vLLM & 507.2 & 0.5988 & 0.5476 \\

5 (P) & 0.25 & GenNova & 267.5 & 1.1299 & 1.0385 \\

5 (P) & 0.25 & vLLM & 265.6 & 1.1380 & 1.0460 \\

\bottomrule\end{tabular}\caption{Median session output throughput and rental coefficients at confirmed points. An entry $x$ in a cost column means $xH$, where $H$ is the hourly price of the full two-device allocation. These medians need not reproduce the median of within-pair ratios.}\end{table}

\begin{table}[!htbp]\centering\small\begin{tabular}{rrllrrr}\toprule Cohort & Rate & Engine & Requests & \shortstack{TTFT (s)\\p95/p99} & \shortstack{TPOT (ms)\\p95/p99} & \shortstack{E2E (s)\\p95/p99}\\\midrule

1 (E) & 0.25 & GenNova & all & 0.22/\allowbreak{}0.30 & 8.90/\allowbreak{}9.25 & 16.25/\allowbreak{}16.55\\

1 (E) & 0.25 & GenNova & short & 0.22/\allowbreak{}0.30 & 9.08/\allowbreak{}9.31 & 1.37/\allowbreak{}1.42\\

1 (E) & 0.25 & GenNova & long & 0.21/\allowbreak{}0.29 & 7.88/\allowbreak{}8.09 & 16.31/\allowbreak{}16.82\\

1 (E) & 0.25 & vLLM & all & 0.77/\allowbreak{}5.41 & 17.99/\allowbreak{}20.37 & 37.48/\allowbreak{}40.77\\

1 (E) & 0.25 & vLLM & short & 0.77/\allowbreak{}5.42 & 15.91/\allowbreak{}18.24 & 2.73/\allowbreak{}7.62\\

1 (E) & 0.25 & vLLM & long & 0.77/\allowbreak{}2.55 & 18.30/\allowbreak{}19.78 & 38.98/\allowbreak{}42.43\\

1 (P) & 0.5 & GenNova & all & 0.25/\allowbreak{}0.33 & 12.63/\allowbreak{}13.01 & 26.01/\allowbreak{}26.79\\

1 (P) & 0.5 & GenNova & short & 0.25/\allowbreak{}0.32 & 12.09/\allowbreak{}12.47 & 1.77/\allowbreak{}1.84\\

1 (P) & 0.5 & GenNova & long & 0.25/\allowbreak{}0.33 & 12.80/\allowbreak{}13.01 & 26.44/\allowbreak{}26.84\\

1 (P) & 0.5 & vLLM & all & 0.78/\allowbreak{}2.07 & 31.42/\allowbreak{}32.85 & 63.36/\allowbreak{}67.66\\

1 (P) & 0.5 & vLLM & short & 0.79/\allowbreak{}2.08 & 31.42/\allowbreak{}32.80 & 4.75/\allowbreak{}6.07\\

1 (P) & 0.5 & vLLM & long & 0.78/\allowbreak{}0.89 & 31.46/\allowbreak{}32.69 & 65.33/\allowbreak{}68.75\\

5 (P) & 0.25 & GenNova & all & 0.54/\allowbreak{}0.61 & 12.59/\allowbreak{}13.14 & 18.73/\allowbreak{}19.12\\

5 (P) & 0.25 & GenNova & short & 0.54/\allowbreak{}0.61 & 12.88/\allowbreak{}13.32 & 1.95/\allowbreak{}2.03\\

5 (P) & 0.25 & GenNova & long & 0.54/\allowbreak{}0.59 & 9.08/\allowbreak{}9.27 & 18.91/\allowbreak{}19.24\\

5 (P) & 0.25 & vLLM & all & 1.37/\allowbreak{}1.98 & 21.53/\allowbreak{}23.44 & 27.31/\allowbreak{}28.32\\

5 (P) & 0.25 & vLLM & short & 1.37/\allowbreak{}1.98 & 22.84/\allowbreak{}23.87 & 3.84/\allowbreak{}3.97\\

5 (P) & 0.25 & vLLM & long & 1.71/\allowbreak{}1.89 & 13.09/\allowbreak{}13.51 & 27.79/\allowbreak{}28.56\\

\bottomrule\end{tabular}\caption{Length-stratified tails at confirmed operating points. Each entry is the median of the three per-session quantiles; requests are not pooled. Short and long requests produce 128 and 2,048 tokens, respectively.}\end{table}

\paragraph{Residual compilation check.} Across the six baseline service measurements in the prepared-cache pairs, 3 new kernel binaries are recorded during service, and 3 busy delivery gaps longer than one second coincide with both new intermediate representation and binary creation. These stalls are included in the reported latency and cost.

\paragraph{Scope and reproducibility.} The archived source-data table includes every discovery and confirmation session, including failed confirmation attempts, all-request and length-class p50/p95/p99, arrival horizon, drain, output throughput, timely counts, and rental coefficients. Only within-host engine pairs support the cost comparison; the two groups are not pooled.

\FloatBarrier
\section*{Supplementary Note 11: Execution and residency capacity controls}\addcontentsline{toc}{section}{Supplementary Note 11: Execution and residency capacity controls}
This historical control uses the request-scoped allocator in Note~1. Execution width $C$ limits the rows in one task, resident capacity $R$ limits retained request slots, and page capacity $P$ limits attention history. The four $(C,R,P)$ settings are $(64,64,4096)$, $(32,64,4096)$, $(32,32,4096)$ and $(64,64,10240)$. Each contrast changes one capacity. The mixed-token limit remains 4,096, the position limit 65,536 and the number of banks two. Each setting starts a fresh process, performs qualification and two full warmups per workload, then runs three within-process repetitions. Workloads contain 200 requests with 256 outputs or 64 requests with 2,048 outputs. These fixed slot/page settings do not describe the current retained-session allocator.

\begin{figure}[p]
\centering\includegraphics[width=\textwidth]{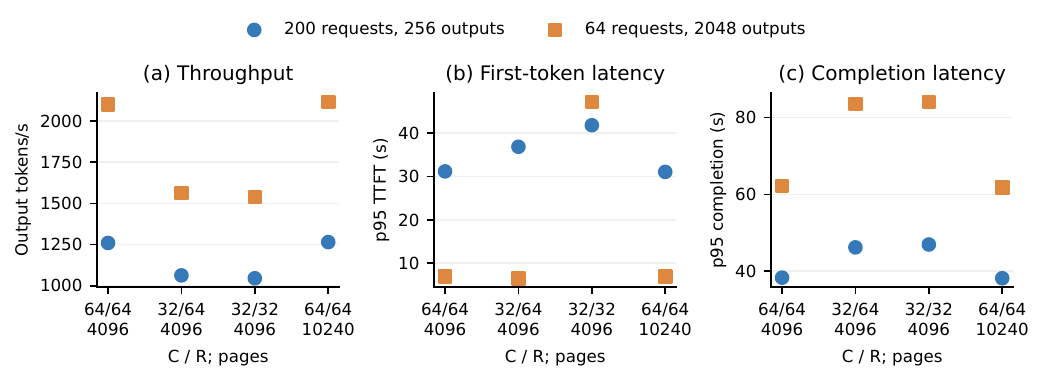}
\caption{\textbf{Execution, resident and page capacities affect different costs.} Four settings change execution width $C$, resident seats $R$ or attention-history pages $P$ independently. Panels show output throughput, p95 first-token latency and p95 completion latency. Points are medians and vertical bars span three repeats within one process per setting; ranges may be narrower than the markers. Blue circles denote 200 requests with 256 outputs, orange squares 64 requests with 2,048 outputs. Lower resident capacity introduces a first-token waiting penalty despite similar throughput. Outputs can differ across the $C$ and $R$ contrasts.}
\label{fig:s-capacity}
\end{figure}

\FloatBarrier
\section*{Supplementary Note 12: Retained-session methods}\addcontentsline{toc}{section}{Supplementary Note 12: Retained-session methods}
This historical study compares GenNova with backing-store state against vLLM using automatic prefix caching (APC) on the device. The current main Figure~4 instead uses a vLLM 0.30 host-offload deployment with 127.99 GiB/rank. The two comparisons have different memory configurations and are reported separately.

The additional campaign uses Qwen3.5-35B-A3B BF16, two Ascend 910B2 devices, two draft tokens, a 65,536-token context limit and an 8,192-token mixed-step budget. Both engines run sequentially on the same device pair, using Torch 2.10.0+cpu, torch-npu 2.10.0.post4 and CANN 9.1.0. GenNova uses its native DMA/mmap executor, 8 GiB of pinned state memory per rank and the store capacities in Table~\ref{tab:retained-agentperf}. vLLM-Ascend uses its unmodified installed V1 implementation, asynchronous scheduling, expert parallelism, device prefix caching, a 0.92 device-memory fraction and full decode graphs. Its request limit covers the session population; the graph token bound is three times that limit for two-token speculation. Its default hybrid-state alignment produces 2,048-token attention blocks. This comparator does not enable CPU or SSD offload. Source Data preserve the observations; exact implementation and native identities remain in the experiment evidence inventory.

The workload uses Artificial Analysis's \emph{AgentPerf default replay v1}: eight recorded tasks comprising 168 model calls, with five PinchBench/OpenClaw tasks and three SWE-bench tasks from Django and Sphinx. Whole tasks are sampled with replacement using seed 42, retaining recorded tool delays and original per-call output lengths. Each session's next input appends actual generated token IDs and the recorded external-input suffix to its previous input. EOS is ignored, outputs have exact prescribed lengths, and sessions have isolated prefixes and cache namespaces. Tool results are replayed, not executed; they need not be semantically consistent with generated responses. Engines therefore share task selections and output lengths, not identical generated token trajectories or task-quality scores.

The finite initial population $N$ is introduced over one second, and completed sessions are not replaced. Makespan includes tool waiting, request queueing and final completion, with service startup excluded. TTFT p95 includes cold first calls, and request-average TPOT is $(t_{\rm last}-t_{\rm first})/(L-1)$. Prepared compilation caches are reused. Each performance-table row is one complete process run.

The initial vLLM-Ascend N96 attempt completed 2,042 of 2,059 calls before two sessions disconnected, leaving their remaining calls unexecuted. We retain this incomplete run separately. For the reported N96 run, server HTTP keep-alive was increased from 5 to 60 seconds, beyond the client pool's 15-second idle lifetime. All 2,059 calls then completed without automatic retries. This single repeat does not establish the cause of the earlier disconnects.

The 64-GiB store fills at N96, whereas the 128-GiB repeat retains only 67.5 GB per rank without improving throughput. To examine the supply of ready work, a separate diagnostic uses bounded monotonic host timers and a native device trace, discarding the first four trace invocations. Its observations are reported below, separately from the performance rows. The campaign compares against device prefix caching and measures serving behavior; task quality and transfer-bandwidth saturation are outside the protocol.

\paragraph{Pressure diagnostic.}
The diagnostic is separate from the timed backing-store runs in Table~\ref{tab:retained-agentperf}. A later snapshot has 19 of 63 active requests paused for state recovery. An earlier device window carries 72--79 requests per graph; six steady decode invocations span a median 78 ms, with median preceding graph gaps of 1.38 seconds. Other device work may occur between those graphs. These observations show requests waiting for recovery and gaps between recorded decode graphs. Because the host snapshot and device window are not aligned, they do not establish what caused each gap or measure whole-device utilization.

\paragraph{Workload and restoration counts.}
The 48-session trace contains 1,009 calls and 200,400 output tokens; the 96-session trace contains 2,059 calls and 393,784 output tokens. Every row in Table~\ref{tab:retained-agentperf} completes all calls. The 96-session GenNova run with the smaller store restores 258.7 GB of complete-session state per rank. These transfer totals and the store occupancy observations come from their respective runs; the separate pressure trace supplies the scheduling diagnostic.

\clearpage
\FloatBarrier
\section*{Supplementary Note 13: Service cost and latency attainment}\addcontentsline{toc}{section}{Supplementary Note 13: Service cost and latency attainment}
The Intern arrival-rate sweep reports equal-price cost coefficients and joint latency attainment for the 200-request traces defined in Supplementary Note~5.

\begin{figure}[!htbp]
\centering\includegraphics[width=\textwidth]{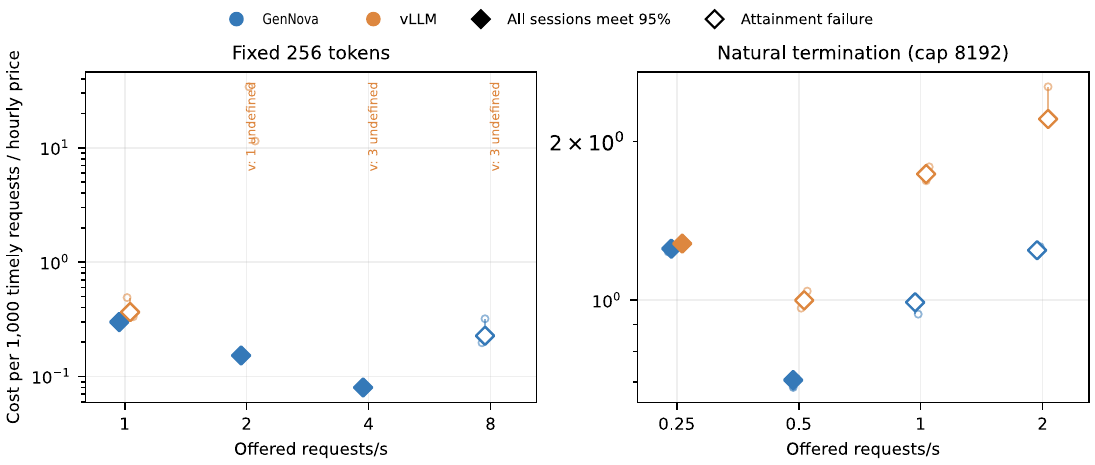}
\caption{\textbf{Intern service cost and latency attainment.} Fixed-output and natural-termination arrival traces each contain 200 requests. Cost coefficients multiply the full two-device hourly rental price and are per 1,000 timely requests. Circles show the individual sessions; diamonds show median coefficients across three independent pairs, and vertical bars span the observed range. Filled diamonds indicate that every session satisfies the 95\% attainment target; open diamonds indicate failure in at least one session. The target combines first-token latency, per-token time and completion bounds given in Supplementary Note~5. Undefined coefficients occur when no requests meet all bounds.  Startup and warmup are excluded.}
\label{fig:s-cost}
\end{figure}

\FloatBarrier
\section*{Supplementary Note 14: Host-maintenance ablations}\addcontentsline{toc}{section}{Supplementary Note 14: Host-maintenance ablations}
These earlier controls use 16 CPUs and 128 GiB pinned state per rank, without backing-store I/O. They are separate from the current 40-CPU main comparison. The first control changes memory-pool bookkeeping; the second moves HTTP ingress to a separate process. Each retains the corresponding baseline and its original measurement scope. The eight-CPU SGLang result below is an earlier deployment reference, not a matched-resource intervention.

A subsequent variant protects the remaining generation capacity of admitted requests. On this variant, replacing whole-pool scans and copies with indexed capacity queries and touched-region updates raises N96 throughput from 369.5 to 418.6 tokens/s (13.3\%) and reduces elapsed time from 1,065.7 to 940.7 s. Both runs complete all 2,059 turns and 393,784 output tokens. Request-mean TPOT p50 falls from 142.3 to 129.7 ms, but TTFT p95 rises from 26.58 to 29.17 s. Neither run performs partial recovery. Cumulative H2D transfer volume falls from 218.2 to 156.8 GiB/rank, so this comparison includes changed scheduling and residency, not only saved CPU work. The last 10\% of outputs takes 128.0 versus 131.1 s: the gain is not a shorter drain. Each is one seed-42 run with identical service arguments and native artifacts; only the pool implementation changes. This no-counter point is retained separately from the counter-enabled multi-population curve. The earlier eight-CPU SGLang deployment with HiCache records 398.9 tokens/s and TTFT p95 of 46.99 s at N96; its resource settings are given in the table caption. No graph-level latency reduction is inferred from client TPOT.

\begin{table}[!htbp]
\centering\small
\caption{\textbf{Host-maintenance ablations and deployment references.} Complete seed-42 runs without failed calls. Startup is excluded; tool waiting and drain are included. GenNova uses 128 GiB host state/rank, no Store and 16 CPUs. SGLang enables HiCache with 128 decimal GB/rank and eight CPUs; it is not a matched-resource policy control. TPOT is the median of request-average token times.}
\label{tab:s-host-refactor}
\begin{tabular}{@{}rlrrrr@{}}
\toprule
$N$ & Configuration & Tokens/s & TTFT p95 & TPOT p50 & H2D \\
 & & & (s) & (ms) & (GiB/rank) \\
\midrule
32 & Base & 361.9 & 2.20 & 60.3 & 0.0 \\
32 & Full recovery policy & 456.9 & 2.64 & 44.4 & 0.0 \\
\midrule
64 & Base & 409.9 & 3.22 & 95.9 & 0.0 \\
64 & Address reuse & 522.5 & 3.34 & 85.8 & 0.0 \\
64 & Full recovery policy & 514.4 & 3.22 & 81.2 & 0.0 \\
64 & SGLang & 414.6 & 15.40 & 114.1 & --- \\
\midrule
96 & Base & 282.2 & 23.82 & 165.3 & 245.2 \\
96 & Address + coalescing & 342.3 & 52.33 & 127.5 & 278.4 \\
96 & Full recovery policy & 428.0 & 25.37 & 130.8 & 162.2 \\
96 & Completion capacity & 369.5 & 26.58 & 142.3 & 218.2 \\
96 & + Indexed pool & 418.6 & 29.17 & 129.7 & 156.8 \\
96 & SGLang & 398.9 & 46.99 & 140.1 & --- \\
\bottomrule
\end{tabular}

\end{table}

\paragraph{Host progress and state traffic.}
HTTP serving, tokenization and response-history handling originally shared the engine interpreter. Moving this work to a separate process retains the same runtime, native artifacts, counters and service settings. Table~\ref{tab:http-ingress} compares the five common populations. Throughput increases at all five, by 5--41\%; N32 TTFT p95 increases from 2.07 to 3.13 seconds. At N96, host hits fall from 47.2\% to 34.9\% and cumulative restoration volume falls from 194.6 to 144.9 GiB per rank. The scheduling and residency counters also change under this intervention. The comparison measures its total effect; it does not isolate reduced CPU work from those changes.

\begin{table}[!htbp]
\centering\small
\caption{\textbf{HTTP ingress placement on the same frozen runtime.} Shared: ingress and engine use the same interpreter. Isolated: ingress uses a separate process. Each cell is one complete seed-42 run with 16 CPUs, 128 GiB pinned state per rank and no backing store. Startup is excluded; tool waiting and drain are included.}
\label{tab:http-ingress}
\begin{tabular}{@{}rrrrrr@{}}
\toprule
& \multicolumn{2}{c}{Output tokens/s} & Gain & \multicolumn{2}{c}{TTFT p95 (s)} \\
Sessions & Shared & Isolated & ($\times$) & Shared & Isolated \\
\midrule
8 & 288.4 & 303.0 & 1.05 & 1.48 & 1.38 \\
16 & 356.8 & 404.0 & 1.13 & 1.59 & 1.55 \\
32 & 440.9 & 572.5 & 1.30 & 2.07 & 3.13 \\
64 & 529.9 & 708.0 & 1.34 & 5.39 & 3.64 \\
96 & 388.8 & 548.0 & 1.41 & 23.92 & 23.03 \\
\bottomrule
\end{tabular}

\end{table}

The isolated deployment adds populations 4, 24, 48 and 80 to the five common populations, giving 7,675 completed turns across nine runs. Table~\ref{tab:state-traffic} follows the state traffic along this curve. No restoration occurs through 64 sessions. At 80, mean scheduled DECODE width increases from 26.47 to 30.83 requests, but throughput falls from 708.0 to 644.7 tokens/s as restoration appears. At 96, restoration reaches 144.9 GiB per rank and throughput falls further to 548.0 tokens/s. Thus, a larger mean scheduled batch can coexist with lower output throughput. These batch counts do not measure time spent computing or waiting for restoration.

\begin{table}[!htbp]
\centering\small
\caption{\textbf{State traffic in the nine-population GenNova deployment.} Traffic is cumulative physical transfer per rank over each complete run. Host hits are logical input tokens, including reused prefixes. Scheduled rows exclude graph padding; active rows also exclude queued DONE no-ops. Both are means over DECODE invocations, not hardware utilization. All turns succeed, with no host eviction or backing-store traffic.}
\label{tab:state-traffic}
\begin{tabular}{@{}rrrrrr@{}}
\toprule
& \multicolumn{2}{c}{Traffic (GiB/rank)} & Host hits & \multicolumn{2}{c}{DECODE rows} \\
Sessions & Restore & Backup & (\%) & Scheduled & Active \\
\midrule
4 & 0.0 & 1.4 & 0.0 & 2.15 & 2.10 \\
8 & 0.0 & 2.8 & 0.0 & 4.44 & 4.30 \\
16 & 0.0 & 4.4 & 0.0 & 7.31 & 7.03 \\
24 & 0.0 & 7.4 & 0.0 & 11.59 & 11.20 \\
32 & 0.0 & 9.6 & 0.0 & 14.88 & 14.41 \\
48 & 0.0 & 14.0 & 0.0 & 21.23 & 20.55 \\
64 & 0.0 & 18.5 & 0.0 & 26.47 & 25.70 \\
80 & 63.1 & 33.9 & 18.6 & 30.83 & 29.90 \\
96 & 144.9 & 51.8 & 34.9 & 28.24 & 27.46 \\
\bottomrule
\end{tabular}

\end{table}

Each population is measured once; the additional populations are not independent repetitions. The initial N64 startup failed during pinned-memory allocation before accepting requests; an unchanged retry supplies the completed point. Source Data retain this attempt, the earlier counter-enabled baseline and the separate no-counter runs.

\FloatBarrier
\section*{Supplementary Note 15: Retained-session deployment diagnostics}\addcontentsline{toc}{section}{Supplementary Note 15: Retained-session deployment diagnostics}
\begin{table}[!htb]
\centering\small
\caption{\textbf{Retained-session measurements.} Each row is one complete process run without failed calls; $N$ is the initial session population. GenNova uses host and backing-store state, while vLLM-Ascend uses device prefix caching without CPU/SSD offload. TTFT and TPOT are request-level latency statistics. Supplementary Note~12 gives this historical protocol.}
\label{tab:retained-agentperf}
\begin{tabular}{@{}lrrrrr@{}}
\toprule
Engine & $N$ & Store (GiB/rank) & tokens/s & TTFT p95 (s) & TPOT p50 (ms)\\
\midrule
GenNova & 48 & 64 & 321.2 & 2.20 & 98.9\\
vLLM-Ascend APC & 48 & 0 & 127.8 & 56.44 & 205.8\\
GenNova & 96 & 64 & 178.9 & 47.18 & 260.3\\
GenNova & 96 & 128 & 166.7 & 40.89 & 252.1\\
vLLM-Ascend APC & 96 & 0 & 128.9 & 139.39 & 203.3\\
\bottomrule
\end{tabular}

\end{table}

The earlier backing-store campaign above is distinct from the RAM-only comparison in the main text; its capacities and results are not pooled with the later runs.

\paragraph{Host-offload vLLM reference.} The twelve vLLM points in Fig.~4 use the patched native CPU connector in vLLM/vLLM-Ascend 0.30.0. Each population has all six counters reconciled against complete requests; logical host hits come from one consistent first-prefill snapshot, and DECODE rows are counted once at the scheduler, excluding padding and mixed batches. The selected full rerun and initial full sweep each contain 13,890 turns. A workspace autostop interrupted an intermediate attempt after N64; those partial points remain separate. The rerun uses a reallocated pair on the same node, followed by same-pair uninstrumented controls. No best-point selection or confidence intervals are used.

At N4/N64, observed elapsed time is 7.55\%/0.72\% higher than the control; only 6/52 and 114/1,318 output hashes match despite identical request lengths. These are instrumented deployment observations, not a zero-overhead guarantee or matched-numerical-path treatment. Host slots peak at 4,160/5,757, without eviction; the original nominal-budget allocation failure and adapter qualification are retained in the evidence. CPU sampling includes client launch and final drain and averages 3.55--4.16 cores under the 40-core quota.

The SGLang panels are presented in main Figure~4. Orange points form one same-host, prepared 40-CPU sweep over twelve populations from N4 to N100. Each population has one selected run; the preceding full sweep and earlier cohorts remain archived. Logical input traffic includes reused prefixes and is not fresh prefill compute throughput. Host hits are a fraction of logical input tokens. DECODE batch size counts actual requests, not graph padding; EXTEND size counts newly scheduled tokens.

Additional transfer observations in Source Data report active bandwidth as completed bytes divided by cumulative device-event time separately per rank. Event spans include submission gaps but exclude preceding queue, dependency and index-preparation time; they are not pure DMA busy time or request-level restoration latency. N48 restore timing covers 54.4\% of its client interval; other observed transfer windows exceed 99\%. No restore timing is observed at N4--32. Missing GenNova counterparts are not zero.

In the prepared 40-CPU deployment, across N60--100, output throughput remains 332--367 tokens/s while TTFT p95 rises from 16.91 to 65.25 s. Host KV occupancy remains below 45.4\%, and no KV or Mamba host eviction is observed. CPU quota throttling is zero, but the limiting path is not isolated. The earlier eight-CPU cohort and its N128 host-eviction case remain archived; N128 is outside the host-capacity-unconstrained scope. The new host differs from the earlier deployments, so this is not a CPU-only intervention.

Completed-operation means at N64 are 10.11/37.85 ms for backup and 77.75/214.60 ms for restore (TP ranks 0/1); at N96 they are 11.60/36.81 ms and 70.38/197.29 ms. The rank asymmetry is observed, but its cause is not isolated. These merged-transfer event durations cannot be substituted for request-level cache waiting. At both populations, p95 histogram brackets are 10--50/50--100 ms for backup and 100--200/200--500 ms for restore (ranks 0/1); they do not resolve changes within a bucket. GenNova transfer-event timing and per-stage request waiting require aligned instrumentation before a cross-engine comparison.

\paragraph{Native release sweep.}
The main retained-session curve now uses the separately frozen native-scheduler release (source \texttt{9fd1330d9}), not the historical HTTP-isolated or opt-in-native candidates. Its 40-CPU, 384-GiB deployment has 128 GiB pinned state per rank, no Store, real MTP2, graph width 128 and a 65,536-token context limit. Each population has one complete seed-42 run with a fresh service/cache and reusable compilation artifacts. N64/N80 were filled after the initial sweep on the same host and physical device pair, after a workspace restart with unchanged packages, source and native payload.

\begin{table}[!htb]\centering\small\setlength{\tabcolsep}{4pt}
\caption{\textbf{Native-scheduler release observations.} One independently started service per population, not repeated estimates. Tool waiting and drain are included; startup is excluded.}
\begin{tabular}{@{}rrrrr@{}}\toprule
Sessions & Calls & Output tok/s & TTFT p95 (s) & TPOT p50 (ms)\\\midrule
4 & 52 & 274.6 & 0.97 & 8.2\\
8 & 141 & 382.4 & 1.30 & 13.3\\
16 & 304 & 504.4 & 1.30 & 18.7\\
24 & 469 & 614.3 & 1.87 & 28.2\\
32 & 626 & 707.7 & 2.68 & 32.7\\
48 & 1009 & 827.8 & 2.85 & 47.1\\
64 & 1318 & 910.9 & 5.44 & 44.5\\
80 & 1697 & 953.7 & 9.29 & 57.5\\
96 & 2059 & 938.2 & 13.04 & 78.6\\
112 & 2400 & 948.7 & 19.09 & 74.4\\
128 & 2736 & 944.5 & 22.42 & 72.1\\
\bottomrule\end{tabular}\end{table}

All 12,811 calls complete successfully and all services drain normally; no host pinned-cache eviction is observed. The HTTP queue budget is 128 for the N96 bridge and 512 for the remaining points, independently of graph/device admission. The scan ends at 128 sessions with TTFT p95 of 22.42 s; higher populations were not measured and a maximum admissible population is not established.

N80/96/112/128 show approximately flat output throughput while TTFT p95 rises. Request-average TPOT p50 does not rise monotonically. N128 restores 464.7 GiB and backs up 111.1 GiB per rank. Its actor.plan histogram median is at most 2 ms (including empty polls), with maximum 13.86 ms. Two positive-output gaps exceed 1 s near drain, with maximum 1.852 s; the largest State-task submit span is 681 ms. These residuals are retained, not attributed to a particular bottleneck without aligned device timing. CPU call spans and average batch width cannot prove a hardware-only plateau.

All six panels reconcile completed client calls, logical input/cache counts and drained actor counters. The source-data JSON identifies the benchmark commit, frozen engine and trace protocol. Historical source data and failure records remain unchanged; no old candidate point is spliced into the release curve. These single-run serving measurements do not provide full model-quality qualification or a matched-resource cross-engine causal comparison.

\paragraph{Earlier native host-scheduling control.}
The earlier opt-in native candidate (not the release curve) runs the 64-, 80- and 96-session workloads with a 40-CPU quota and 128 GiB pinned state per rank. Each population starts a fresh service; all 5,074 turns complete. Throughputs are 812.9, 838.5 and 871.5 tokens/s, with TTFT p95 of 4.37, 12.53 and 12.05 seconds. At 96 sessions, the same-host Python control completes the same 2,059 turns and 393,784 output tokens at 599.0 tokens/s. Both use the same source snapshot and service configuration, with native scheduling and grouped physical-state borrows enabled in the native setting. The native setting improves throughput by 45.5\%; each setting has one run. Its host-hit share is 65.8\%, compared with 64.1\% for Python. The native run has one 1.424-second client-output gap with requests pending; client timing alone does not locate its cause. A bounded restoration check matches 192 output IDs across 24 turns against Python. Full model-quality evaluation of this revision remains outstanding. A failed port preflight accepts no requests. The separate 16-CPU measurements use another host and implementation and are reported as deployment observations.

\FloatBarrier
\section*{Supplementary Note 16: Native executor concurrency}\addcontentsline{toc}{section}{Supplementary Note 16: Native executor concurrency}
This component experiment separates the progress of the three native execution lanes. Each trial restores 256 MiB, backs up another 256 MiB to readable mmap storage and executes a disjoint FP16 matrix graph on one Ascend 910\_9382 (A3). A graph replay contains eight $4096\times4096$ matrix multiplications. The four conditions cross four or sixteen replays with a restore source already in pinned memory or first read from a warm mmap mapping. The serial arm completes restoration and backup before computing; the concurrent arm starts each operation when its inputs are ready. Both timers end after compute completion and the final readable-store acknowledgement. Preparation and correctness checks are outside timing.

Three fresh processes per condition each execute three warmup pairs and eleven randomized serial/concurrent pairs. We compute a median paired time ratio within each process, then summarize the three process medians. Table~\ref{tab:native-state} reports those ratios and the median wall times. The 132 timed pairs remain in Source Data, including slow trials. CANN 9.1, Torch 2.10.0+cpu and torch-npu 2.10.0.post4 are used.

\begin{table*}[!htbp]
\centering\small
\begin{tabular}{@{}lrrrr@{}}
\toprule
Restore source & Replays & Serial (ms) & Concurrent (ms) & Paired ratio [range]\\
\midrule
Pinned & 4 & 37.88 & 23.13 & 1.637 [1.636--1.638]\\
Pinned & 16 & 78.70 & 54.86 & 1.432 [1.431--1.435]\\
Warm mmap & 4 & 52.91 & 22.68 & 2.331 [2.331--2.343]\\
Warm mmap & 16 & 93.58 & 54.94 & 1.703 [1.700--1.707]\\
\bottomrule
\end{tabular}
\caption{Native computation, restore and backup. Wall times are medians of three process medians; ratios summarize within-pair speedups and need not equal ratios of the displayed times. Brackets span the three process medians.}
\label{tab:native-state}
\end{table*}

Separate profiled trials use isolated native-copy markers to identify H2D and D2H streams. Interval unions avoid counting nested tasks twice. With pinned-ready restores, median simultaneous compute/H2D/D2H intervals last 10.26 and 10.60 ms for four and sixteen graph replays. With mmap restores, short computation finishes before H2D starts; longer computation overlaps each transfer direction at different times, with no three-way intersection. In these profiles, three-way overlap occurs only when the restore source is already in pinned memory.

All twelve processes pass exact restored-byte, stored-readback and matrix-output checks, source-retirement/final-acknowledgement ordering, missing-object rejection without destination mutation, and draining before owner release. The experiment loads no model and measures warm mappings and readable-store completion. Model-serving throughput, cross-rank recovery and crash durability are separate properties.

\clearpage
\FloatBarrier
\section*{Supplementary Note 17: Science answer quality}\addcontentsline{toc}{section}{Supplementary Note 17: Science answer quality}
We apply one internal Qwen3.5-35B-A3B judge to the saved Intern-S2-Preview answers from the three original process pairs. Engine and run identifiers are hidden from the prompts. The grading adapters, references and criteria are frozen, and all 100 controls pass before answer grading: 96 exact-reference/abstention cases and four research-rubric cases. Deduplication maps 10,560 original answer links to 6,367 judge requests; 6,256 receive a valid grade and 111 remain unresolved. No solver answers are regenerated.

For $c$ correct and $u$ unresolved grades among $n$ answers, the accuracy interval is $[c/n,(c+u)/n]$. Unresolved grades remain in the denominator. These are internal judge scores, distinct from official GPT-5 or expert grading. Repeats reuse the same tasks; identical answers share their grade. Table~\ref{tab:common-judge} retains each original process pair.

\begin{table*}[!htbp]
\centering\small
\begin{tabular}{@{}lrrrrr@{}}
\toprule
Track & Pair & GenNova correct & Accuracy (\%) & vLLM correct & Accuracy (\%)\\
\midrule
Olympiad & 1 & 16/100 & 16.00--39.00 & 15/100 & 15.00--31.00\\
Olympiad & 2 & 16/100 & 16.00--39.00 & 16/100 & 16.00--30.00\\
Olympiad & 3 & 16/100 & 16.00--39.00 & 20/100 & 20.00--34.00\\
Research & 1 & 1/60 & 1.67--15.00 & 0/60 & 0.00--6.67\\
Research & 2 & 1/60 & 1.67--15.00 & 1/60 & 1.67--13.33\\
Research & 3 & 1/60 & 1.67--15.00 & 2/60 & 3.33--16.67\\
HLE Gold & 1 & 56/575 & 9.74--10.09 & 63/575 & 10.96--11.48\\
HLE Gold & 2 & 56/575 & 9.74--10.09 & 66/575 & 11.48--11.83\\
HLE Gold & 3 & 56/575 & 9.74--10.09 & 64/575 & 11.13--11.30\\
HLE Revision & 1 & 168/1025 & 16.39--17.07 & 170/1025 & 16.59--16.78\\
HLE Revision & 2 & 168/1025 & 16.39--17.07 & 172/1025 & 16.78--17.27\\
HLE Revision & 3 & 168/1025 & 16.39--17.07 & 181/1025 & 17.66--18.15\\
\bottomrule
\end{tabular}
\caption{Common judging of original natural-output science answers. Intervals assign all unresolved grades first to incorrect, then to correct. Correct counts and denominators refer to original solver answers, including truncated outputs.}
\label{tab:common-judge}
\end{table*}

HLE Gold is lower for GenNova in all three pairs, including unresolved-grade bounds: the paired differences are $[-1.74,-0.87]$, $[-2.09,-1.39]$ and $[-1.57,-1.04]$ percentage points. The third HLE Revision pair is also lower, by 0.59--1.76 points; the other paired intervals span zero. This quality difference accompanies the reported natural-output latency results, whose output lengths vary between engines.

Independent audits verify 47,064 science/service and 24,072 full-MMLU executions, including warmups, through both-rank outputs, decoding and frozen scoring rules. MMLU-Pro counts remain 9,856 versus 9,832 correct out of 12,032. Source Data retain grading counts, difference bounds, output lengths and original latency tails.

The source of the HLE Gold deficit remains unresolved.
\paragraph{GLM judge controls.}
An attempted HLE Gold rejudging with GLM-4.7-Flash passes all 16 reference-answer controls and 14 of 16 abstention controls. Both failed controls mark an explicit abstention as correct. Strict reparsing of the retained responses confirms these grades. The prespecified 32/32 qualification is not met, and answer grading does not proceed.

\paragraph{Original-response audit and paired-question uncertainty.}
A subsequent archive audit verifies 13,639 original files and reproduces the saved judge summary and per-answer records byte-for-byte. Six solver receipts identify distinct process starts, and all 575 Gold question IDs align with the frozen inputs. The saved GenNova answer texts are identical across its three rounds; the corresponding vLLM texts match the first round on 66 and 54 questions in rounds two and three. These facts do not establish answer reuse or a numerical defect. The audit checks source and parser consistency; it is not independent rejudging.

We average the three paired results for each of the 575 questions and resample questions as clusters, retaining both engines and all three rounds within each sampled question. With 10,000 bootstrap resamples (seed 220227), the observed mean unresolved-grade bounds are $[-1.80,-1.10]$ percentage points. The separate 95\% percentile intervals for the lower and upper endpoints are $[-3.77,0.17]$ and $[-3.13,0.99]$ points. These intervals quantify task-sampling uncertainty, not uncertainty across independent engine restarts; they are not a joint confidence interval or an equivalence test. The observed negative difference remains, and neither noise nor a numerical cause is established. Independent blinded rejudging and current-version replay remain outstanding. Source Data retain the endpoint estimates and the archive audit identity.

\FloatBarrier
\section*{Supplementary Note 18: Device-only history reclamation}\addcontentsline{toc}{section}{Supplementary Note 18: Device-only history reclamation}
A device-only Qwen3.5-35B-A3B check evaluates reclamation of retired history under capacity pressure. The patched implementation retains history until least-recently-used eviction is needed, without pinned-host state or a backing store. Both engines serve 200 MMLU-Pro requests with 256 forced output tokens after two full warmups, on two Ascend 910B2 accelerators with a 40-CPU quota, TP2 and two draft tokens. GenNova uses 10,240 history pages and vLLM uses 20 GiB per rank. Timing covers direct engine execution, excluding HTTP, startup and warmup.

\begin{table}[!htbp]
\centering\small
\caption{\textbf{Device-only retained-history check.} Output tokens/s for two warmup stages and one measured stage per engine. vLLM runs first, followed by GenNova; the stages within each process are not independent repetitions.}
\label{tab:device-lru}
\begin{tabular}{@{}lrrr@{}}
\toprule
Engine & Warmup 1 & Warmup 2 & Measured \\
\midrule
GenNova & 1329.1 & 1330.1 & 1329.5 \\
vLLM & 294.4 & 602.4 & 537.8 \\
\bottomrule
\end{tabular}

\end{table}

The measured rates are 1,329.5 and 537.8 tokens/s for GenNova and vLLM, respectively, a ratio of 2.47. GenNova performs 18 device-history evictions in each full stage and completes every request. The unpatched implementation had stalled after 181 of 200 requests while retaining retired histories. The patch changes two Python files and leaves the native payload unchanged. The measured ratio describes one complete-engine pair with different memory budgets; it does not isolate the cost or benefit of eviction. The baseline warmup rates vary substantially, as the table shows.

The receipt audit covers 1,208 request outputs across preflight, warmup and measurement. Output lengths meet the specified budgets, and both candidate ranks agree on shared receipt fields. Only 26 of 200 measured token sequences match across engines; answer accuracy was not evaluated in this check. Source Data identify the frozen implementation and preserve the original output hashes.

\clearpage
\FloatBarrier
\section*{Supplementary Note 19: Candidate performance and quality}\addcontentsline{toc}{section}{Supplementary Note 19: Candidate performance and quality}
The integration candidate (source \texttt{d5b1cf7}, native build source \texttt{e237dd0}) is distinct from the release used for retained-session serving and from the historical request-scoped study. It excludes the later host CPU optimization. Results qualify only this frozen source and payload, not later releases. The source inventory binds the compact records to the original archives.

\paragraph{Five-workload complete-engine comparison.}
Qwen3.5-35B-A3B uses BF16, TP2 and two draft tokens on the same two Ascend 910B2 devices for both engines, with a 40-CPU quota. Each workload has three fresh process pairs in AB/BA/AB order, two complete warmups per process, identical input token IDs and 256 forced output tokens. The baseline is vLLM/vLLM-Ascend 0.23.0. Request width is 64, mixed budget 4,096 and position limit 65,536; 10,240 candidate history pages and 20 GiB/rank baseline KV are not equal effective capacities. Direct execution timing includes host-visible completion and drain, using maximum rank duration for GenNova, but excludes startup/capture/warmup and HTTP. No SGLang arm was measured in this cohort.

\begin{table}[!htbp]\centering\small
\begin{tabular}{@{}lrrr@{}}\toprule
Workload & GenNova & vLLM & Ratio [range]\\\midrule
Frontier Olympiad & 2243.2 & 1072.2 & 2.09 [2.08, 3.29]\\
Frontier Research & 1828.9 & 1352.7 & 1.35 [1.35, 1.38]\\
HLE Gold & 2034.8 & 606.4 & 3.36 [3.32, 3.41]\\
HLE Revision & 1919.4 & 552.6 & 3.47 [3.36, 3.58]\\
MMLU-Pro service & 1397.6 & 654.7 & 2.14 [1.94, 3.25]\\
\bottomrule\end{tabular}

\caption{Integration-candidate Qwen fixed-output results. Rates are median output tokens/s across three processes per engine. Ratios are medians and full observed ranges of the three within-pair ratios, not ratios of rate medians or confidence intervals. All 30 measured processes complete.}
\end{table}
MMLU-Pro and Frontier Olympiad show substantial baseline variation; all observations remain in Source Data, without favorable reruns or an established causal explanation. Fixed output counts do not imply equal answers. The old 30-pair two-checkpoint dataset remains in its historical table and Source Data; none of its rows is spliced into the current figure.

\paragraph{Full MMLU-Pro quality.}
Each model processes all 12,032 frozen questions with five subject-specific demonstrations, a model-specific tokenizer, greedy decoding, thinking disabled, natural EOS and a 2,048-token cap. The 27B model is Qwen3.8-27B, not Qwen3.5-27B. Both use BF16/TP2, HTTP concurrency eight, service width eight, mixed budget 1,024, history pages 2,048 and position limit 8,192. Torch/TorchNPU 2.10, CANN 9.1 and two 910B2 devices are used; the two models run on separate allocated nodes. Their HTTP wall times describe separate full-quality passes on different models and nodes. They do not provide a matched cross-engine or cross-model throughput comparison.

\begin{table}[!htbp]\centering\small
\begin{tabular}{@{}lrrrr@{}}\toprule
Model & Correct/total & Accuracy & Capped & Invalid\\\midrule
Qwen3.5-35B-A3B & 9581/12032 & 79.6293\% & 1528 & 42\\
Qwen3.8-27B & 9491/12032 & 78.8813\% & 1447 & 41\\
\bottomrule\end{tabular}

\caption{One full quality pass per model. Capped and invalid-extraction flags can overlap and remain in the denominator. Both runs have zero transport failures, with no discarded or retried questions.}
\end{table}
Exact request identities, score/output coverage and subject totals were audited; both ranks drained. No same-protocol vLLM/SGLang quality scores are available in this cohort. These are standalone quality observations, not baseline equivalence or a qualification of the retained-session release. The historical Intern and saved science-answer comparisons remain separate, including their adverse outcomes.

\FloatBarrier
\section*{Supplementary Note 20: Model service comparisons}\addcontentsline{toc}{section}{Supplementary Note 20: Model service comparisons}
\paragraph{Qwen3.5-35B-A3B.}
For Qwen, we divide GenNova throughput by vLLM throughput at matched concurrency. The resulting ratios are: C8, 2.2263; C16, 2.2949; C32, 2.2285; C64, 2.1425; C128, 2.0878; C256, 2.3420. These six points are one service start per engine, not independent repetitions. The complete scan includes 3,600 successful requests per engine, fixed 256 outputs, two excluded warmups, no reuse cache, and submission through final drain.

The same-input SGLang scan completes all 3,600 requests. Its vLLM-relative ratios at C8, 16, 32, 64, 128 and 256 are 1.2374, 1.2335, 1.2042, 1.3912, 1.0522 and 1.2017, giving the range 1.05--1.39. SGLang uses BF16 recurrent state and memory fraction 0.85; precision and effective state capacities are not matched across engines. Actual engine order is vLLM, GenNova, SGLang, with one service start each. Older Qwen versions and quality-only models are not spliced into the current scan.

\begin{figure}[!htbp]
\centering\includegraphics[width=\textwidth]{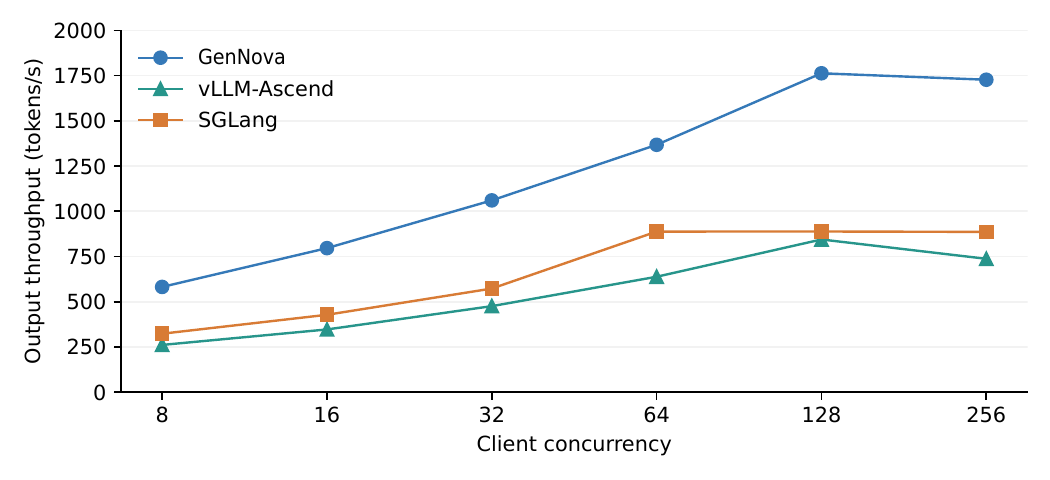}
\caption{Historical three-engine cache-disabled Qwen MMLU-Pro throughput scan, retained separately from the current three-start comparison. Each point is 600 successful requests. Ratios use corresponding concurrency points, not independently chosen peaks. Each engine has one service start; lines guide the eye. Numerical paths and effective memory budgets differ.}
\label{fig:s-mmlu-concurrency}
\end{figure}

\paragraph{Three-start Intern scan and tokenizer control.}
The Intern comparison uses the separately frozen tokenizer-fixed candidate, three independent restarts, and the same six concurrency settings. The archived restart-index analysis gives vLLM-relative ranges of 1.24--2.39 for GenNova and 1.08--1.23 for SGLang, computed at matching concurrency and restart index before taking medians. These are historical summaries, not the revised main-figure estimator. Fixed GenNova runs occur after the baseline campaign; index alignment does not imply temporal pairing. All old and fixed populations remain separately archived.

At C128, the first old/fixed comparison changes throughput from 882 to 1,777 tokens/s; the client median last-token-to-completion gap changes from 617 to 34 ms. This host-only intervention does not change numerical operators. C256 retains substantial variation; neither the best restart nor excluded warmups substitute for the complete measured range.

\begin{figure}[!htbp]
\centering\includegraphics[width=\textwidth]{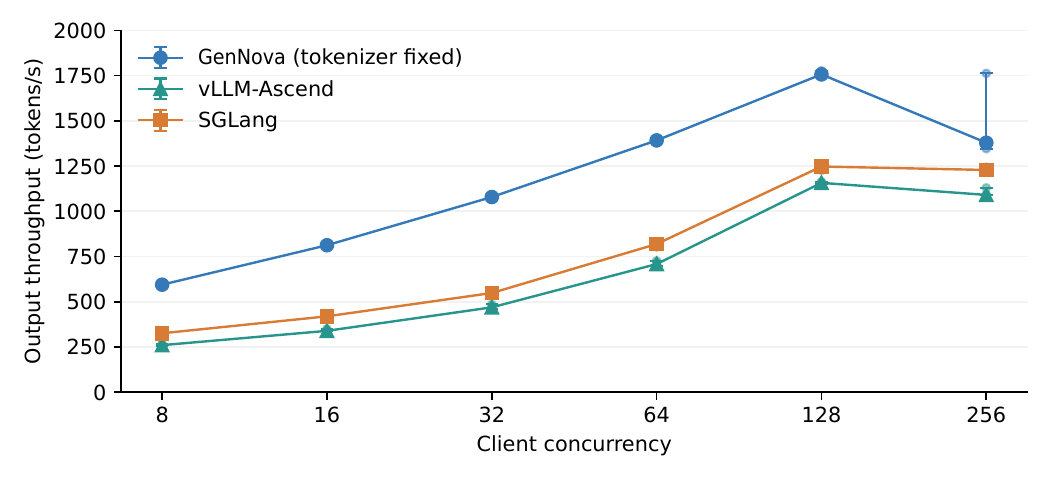}
\caption{Intern-S2-Preview MMLU-Pro service scan. Lines show medians of three independent service restarts; faint points show every restart and bars span observed minima and maxima, not confidence intervals. Each point includes 600 fixed-output requests through final drain. GenNova uses the tokenizer fix; its runs follow the original baseline campaign. All three engines have the same physical device pair and resource limits, but numerical precision and effective capacities differ.}
\label{fig:s-intern-concurrency}
\end{figure}

Main Figure~5 instead uses the common ratio-of-medians estimator, giving 1.26--2.39 for GenNova and 1.08--1.25 for SGLang. Restart-index summaries above are retained only to document the original analysis; arbitrary restart matching is not a paired experiment.

\paragraph{GLM-4.7-Flash.}
The GLM-4.7-Flash comparison uses candidate \texttt{ff4f38cfe}, BF16 TP2 without MTP, an 8,192-token context limit, 4,096-token prefill budget and 256-request ceiling on one two-device 910B2 host with 40 CPUs and 384 GiB DRAM. The same frozen 200 prompts are repeated three times at each concurrency 8--256, with 256 output tokens, greedy decoding and EOS disabled. Each of three fresh service starts has two excluded 600-request warmups. Engine order is GenNova, vLLM, SGLang; vLLM, SGLang, GenNova; then SGLang, GenNova, vLLM; the second scan is descending. All formal requests include queueing and drain. Reuse and host/disk caches are disabled.

SGLang uses Torch-NPU 2.10.0.post6 and Transformers 5.19 versus post4 and 5.5.4 in the other arms. vLLM and SGLang report 512,512 and 513,024 KV tokens; GenNova's exact fitted token capacity was not logged. Effective capacities are not equated. A pre-service vLLM environment failure is retained separately; no measured point was retried. Fixed-output completion is not answer-quality evidence.

For GLM-4.7-Flash, three independently restarted runs per engine give vLLM-relative main-figure ranges of 1.29--1.56 for GenNova and 0.76--1.06 for SGLang, using ratios of engine medians. The original within-round-ratio summaries are 1.29--1.58 and 0.77--1.07, respectively; they remain in Source Data and are not used in main Figure~5. At concurrency 256, throughput medians are 1,633, 1,217 and 921 tokens/s for GenNova, vLLM and SGLang, respectively. All 32,400 measured calls complete successfully. Throughput is still rising at the upper end; this scan does not establish a saturation plateau.

\begin{figure}[!htbp]
\centering\includegraphics[width=\textwidth]{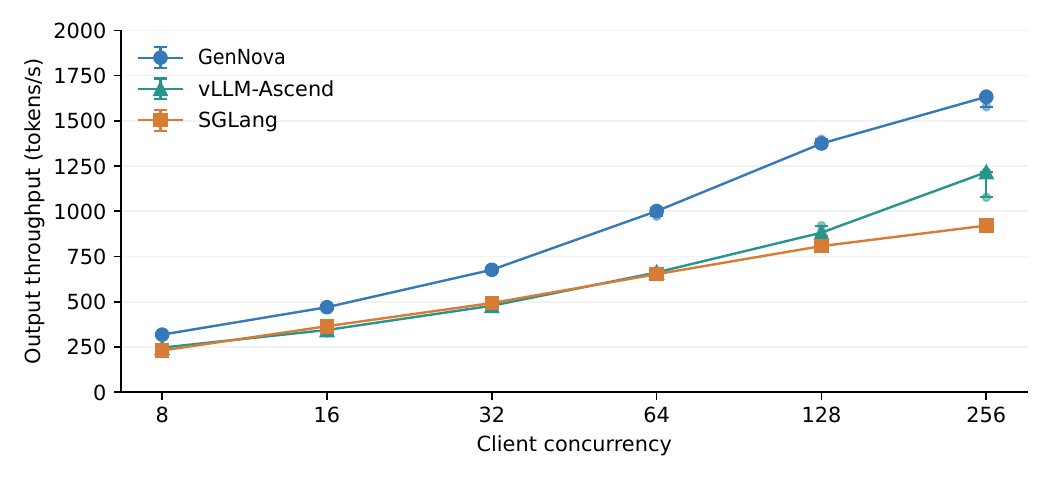}
\caption{GLM-4.7-Flash cache-disabled MMLU-Pro scan. Lines show medians of three independent service restarts; faint points retain every restart and bars span observed minima and maxima, not confidence intervals. Each point includes 600 fixed-output requests through final drain. Throughput continues to increase at the highest measured concurrency. Numerical stacks and effective state capacities differ.}
\label{fig:s-glm-concurrency}
\end{figure}

\paragraph{Three-start Llama scan.}
Three independent restarts per engine complete 32,400 formal requests with no failures. GenNova has higher median throughput than both baselines through C64, but its C128/C256 medians are 1,654/1,636 tokens/s versus vLLM's 1,650/1,767 and SGLang's 1,794/1,905. The main model comparison reports ratios of engine medians at matched concurrency, not paired restart effects. Across the six concurrency settings, the vLLM-relative throughput ratios span 0.93--1.24 for GenNova and 0.81--1.09 for SGLang. Source Data retains every point and latency quantiles. Warmup and failed earlier starts do not count as repetitions.
\begin{figure}[!htbp]
\centering\includegraphics[width=\textwidth]{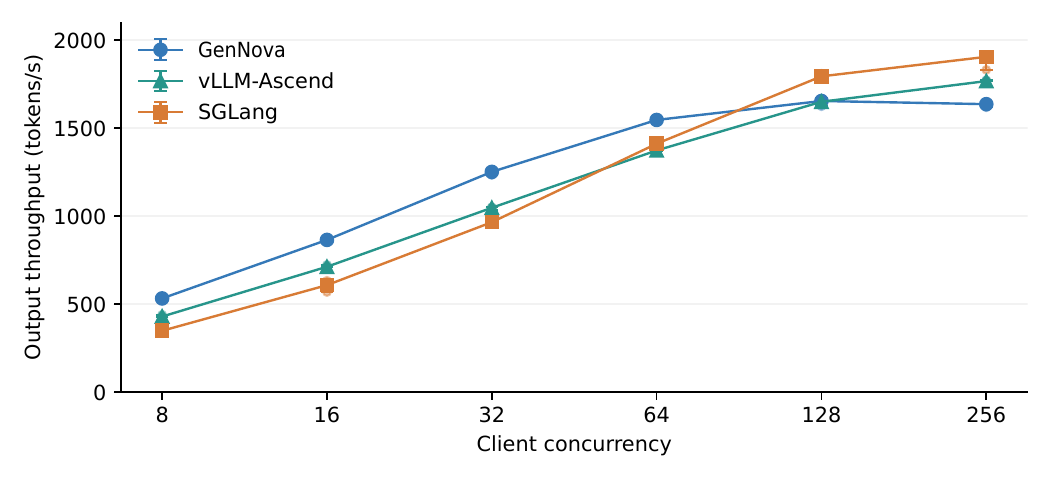}
\caption{Llama-3.1-8B-Instruct MMLU-Pro scan. Lines show medians, faint points individual independent restarts, and bars observed minimum--maximum ranges, not confidence intervals. Every point includes 600 requests and final drain. Baseline reuse is explicitly unpaired; all engines use TP2 without MTP and no reuse cache.}
\label{fig:s-llama-concurrency}
\end{figure}

\paragraph{Additional completed service cohorts.}
The following two cohorts extend model coverage without replacing any of the four main-figure cohorts. Both retain all six concurrency settings and all three independent starts per engine. Their numerical results and configurations are reported separately.

\paragraph{Qwen3.8-27B.}
This cohort uses GenNova \texttt{58c636990}, vLLM \texttt{0fc695fc6}, vLLM-Ascend \texttt{5cb98caaa} and SGLang 0.5.22 (\texttt{baa9befa}) on one two-device Ascend 910B2 allocation with 40 CPUs and 384 GiB DRAM. Each engine receives the same frozen 200 MMLU-Pro service prompts, repeated three times at each concurrency, with 256 forced output tokens and no reuse caches. Each fresh start has two excluded 600-request warmups. The three rounds use engine orders GenNova/vLLM/SGLang, vLLM/SGLang/GenNova and SGLang/GenNova/vLLM; concurrency ascends, descends and ascends, respectively. All 32,400 measured requests complete with no failures.

All engines use BF16 weights, TP2, two draft tokens, an 8,192-token context and prefill budget, and a 64-request running limit. Larger client populations queue beyond that limit. GenNova fits its device state automatically; vLLM and SGLang use memory fraction 0.85. GenNova and vLLM use FP32 recurrent state; SGLang uses BF16 and 64 Mamba slots. vLLM uses full decode graphs with its upstream eager MTP draft; SGLang uses NEXTN two-step speculation. A preceding GenNova startup with 256 resident slots failed before measurement and is retained separately. These capacities and numerical paths are not equated.

We take the median of three within-round throughput ratios at each concurrency. Relative to vLLM, the resulting ranges are 1.19--1.47 for GenNova and 1.20--1.57 for SGLang. GenNova's median throughput exceeds both baselines at C8 and C16, is close to SGLang at C32, and is below SGLang at C64--256. Its C256 rates are 401.3, 475.4 and 391.0 tokens/s across the three starts. The middle start uses descending concurrency; this association does not establish why the rates differ. The earlier full MMLU-Pro quality pass uses another implementation and is not a quality check of this service cohort.

\begin{figure}[!htbp]
\centering\includegraphics[width=\textwidth]{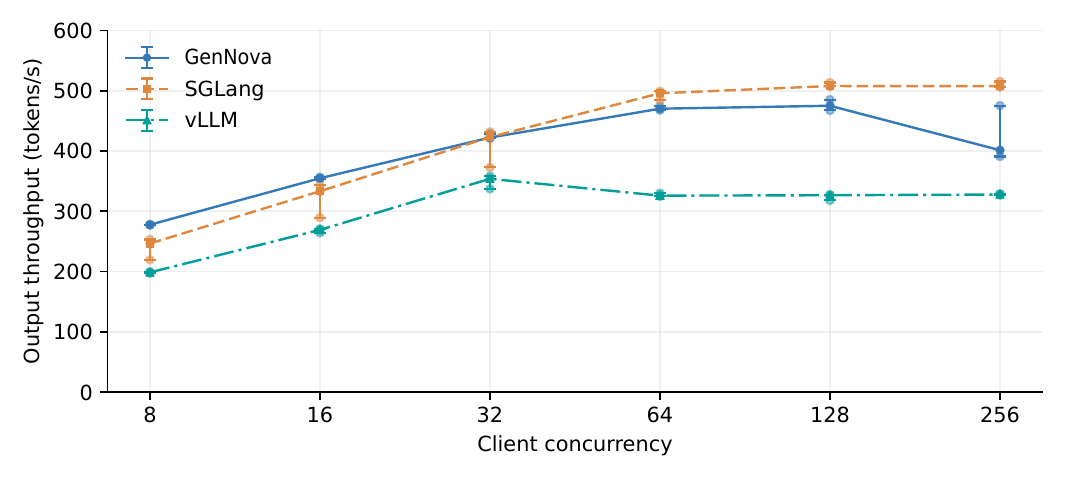}
\caption{Qwen3.8-27B service throughput. Lines show medians of three fresh starts per engine; faint points retain every start and bars span observed minima and maxima. Each point completes 600 requests with 256 outputs. All engines limit running requests to 64, so client concurrency above 64 includes queued requests. The ranges are not confidence intervals.}
\label{fig:s-qwen38-concurrency}
\end{figure}

\paragraph{DeepSeek-V2-Lite-Chat under a separate resource configuration.}
This BF16 cohort uses two Ascend 910B2 devices with 44 CPUs and 490 GiB DRAM, rather than the main comparison's 40 CPUs and 384 GiB. GenNova \texttt{501e108838} is compared with vLLM \texttt{0fc695fc6}/vLLM-Ascend \texttt{1cdb8c4db} and SGLang \texttt{baa9befa}. The checkpoint revision is \texttt{85864749c}; its native chat template is applied once to the same 200 service-question texts, and the resulting tokenized inputs are frozen across engines. All use TP2 without MTP, an 8,192-token context and prefill budget, a 256-request running limit and no prefix/host/disk reuse. GenNova allocates 6,144 pages of 128 token positions; the baselines size their caches at memory fraction 0.9. Effective capacities differ.

Three fresh starts per engine follow the same rotating engine order and ascending/descending/ascending concurrency order as the Qwen3.8 cohort. Each start has two excluded 600-request C256 warmups. All 54 measured points complete 600 requests each with 256 output tokens, totaling 32,400 successful requests. Within-round GenNova/vLLM throughput ratios have medians spanning 0.80--1.12 across the six concurrency settings. GenNova's median throughput exceeds both baselines through C64. At C128 it is 2,097 tokens/s versus 2,128 for vLLM and 1,776 for SGLang; at C256 it is 2,133 versus 2,632 and 2,191. The complete curves are retained. The measurements do not isolate whether configuration or operator differences cause the crossover.

Separate natural-termination checks answer the 200-question subset with a 2,048-token cap. At the initial C16 envelope, correct counts are 65, 77 and 66 for GenNova, vLLM and SGLang; at the larger C256 envelope they are 71, 66 and 64. Each is one pass, with all questions retained in the denominator. The C16 result is lower for GenNova than for vLLM; the two envelopes are not independent repetitions of one configuration. These subset checks are neither full MMLU-Pro results nor evidence of quality equivalence. Earlier failures on a different checkpoint with W8A8 precision remain separate from this BF16 Chat cohort.

\begin{figure}[!htbp]
\centering\includegraphics[width=\textwidth]{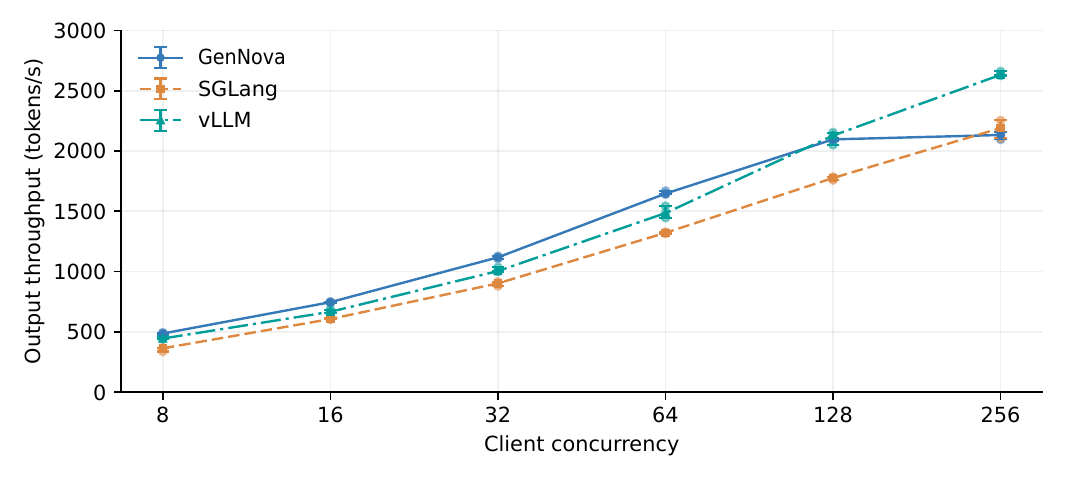}
\caption{DeepSeek-V2-Lite-Chat service throughput on the separate 44-CPU/490-GiB deployment. Lines show medians of three independent starts, faint points every start, and bars observed minima and maxima. All six concurrency settings are retained. Each point completes 600 fixed-output requests; no confidence interval or isolated CS speedup is inferred.}
\label{fig:s-deepseek-chat-concurrency}
\end{figure}

\clearpage

\paragraph{Qwen3.5-35B-A3B, three fresh service starts.}
Each of the nine services completed 3,600 measured calls, without request retries. The first GenNova process exited nonzero after all measurements and sampling had completed; later starts use the corrected owner-drain controller. It shares the same model and numerical operator payload with later starts. The figure displays all three per-engine observations and the observed minimum and maximum. The descriptive median ratio does not have a confidence interval. The last column instead estimates the ratio of geometric means, with an unpaired 95\% Welch interval on the log scale. These intervals are exploratory with three starts per engine and are not adjusted across concurrency settings.
\begin{figure}[tbp]
\centering\includegraphics[width=.91\textwidth]{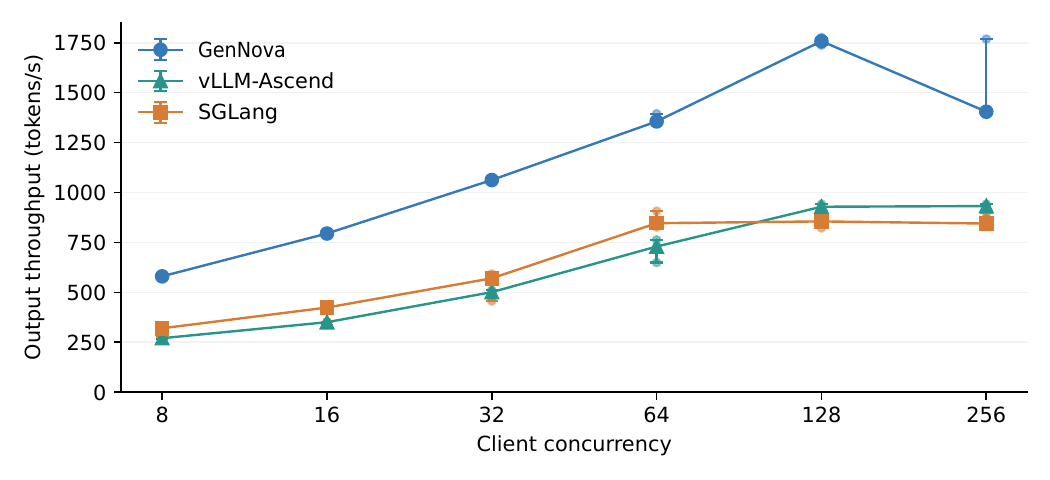}
\caption{Qwen throughput in the completed three-start cohort. Lines connect engine medians, faint points show individual starts, and bars show observed minima and maxima.}
\end{figure}
\begin{table}[tbp]
\centering\small
\caption{Qwen three-start absolute throughput (tokens/s) and process-level contrasts.}
\begin{tabular}{rrrrrl}
\toprule
$C$ & GenNova & vLLM & SGLang & Median ratio & Geom. ratio [95\% CI] \\
\midrule
8 & 580.3 & 270.6 & 320.3 & 2.144 & 2.146 [2.079, 2.215] \\
16 & 794.6 & 350.6 & 424.0 & 2.266 & 2.293 [2.168, 2.426] \\
32 & 1062.5 & 501.1 & 570.5 & 2.120 & 2.153 [1.950, 2.377] \\
64 & 1355.8 & 729.4 & 846.4 & 1.859 & 1.920 [1.579, 2.334] \\
128 & 1757.6 & 928.7 & 855.3 & 1.893 & 1.904 [1.807, 2.006] \\
256 & 1404.7 & 932.1 & 844.6 & 1.507 & 1.653 [1.220, 2.240] \\
\bottomrule
\end{tabular}
\end{table}

\FloatBarrier
\section*{Supplementary Note 21: Historical five-workload configurations}\addcontentsline{toc}{section}{Supplementary Note 21: Historical five-workload configurations}
The historical two-checkpoint complete-engine study and fixed-trajectory replay use the frozen request-scoped execution implementation, distinct from the newer MMLU-Pro service scans in the main article. Retained-session measurements use separately identified maintenance variants. The native-lane control is a component experiment without a model. The software inventory and Source Data associate each measurement with its exact source revision, numerical artifacts and exclusions. Supplementary Note~1 describes the request-scoped state and execution contract.

These historical deployments use BF16 weights and tensor parallelism of two on two Ascend 910B2 accelerators per checkpoint. Qwen has an eight-CPU-equivalent quota and 64 GiB host-memory limit. Intern has eight-CPU affinity in a shared 16-CPU/128 GiB container and a 52 GiB anonymous-memory guard. Both engines run sequentially on the same pair within each checkpoint comparison. The baseline is vLLM/vLLM-Ascend 0.23.0, using the V1 runner; both deployments use Torch 2.10.0+cpu and torch-npu 2.10.0.post4. Each engine retains its own numerical operators.

Both engines use a 4,096-token mixed budget, a 65,536-token position limit and two draft tokens, with prefix caching disabled. GenNova uses execution width and resident capacity of 64, 10,240 history pages, composed graphs and two outstanding invocations. vLLM allows 64 sequences and 20 GiB history per rank, with full decode graphs, asynchronous scheduling and chunked prefill. These budgets do not equate effective capacity. The historical study uses prefill priority; supplementary scheduling controls are separate interventions.

\begin{figure}[!htbp]
\centering\includegraphics[width=\textwidth]{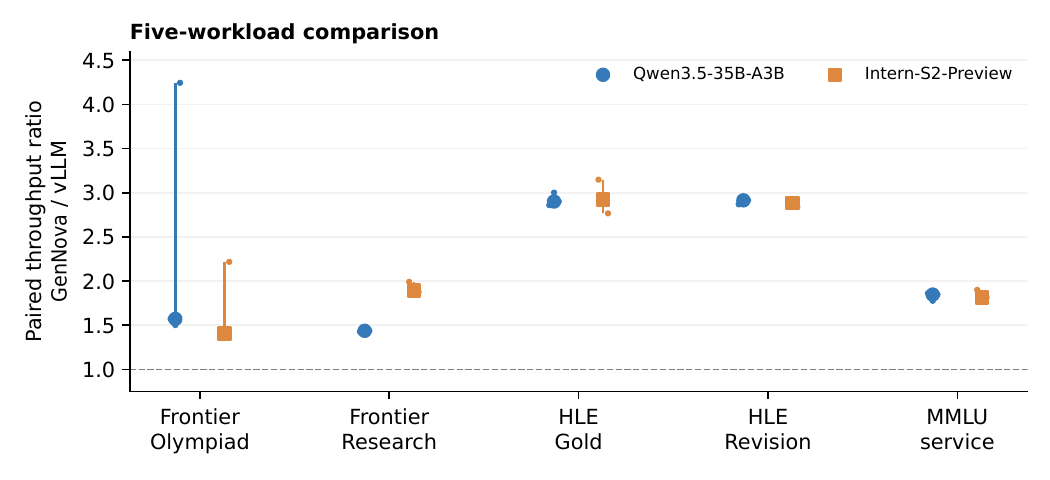}
\caption{Five-workload comparison of the frozen request-scoped implementations. Large markers show median GenNova/vLLM throughput ratios over three independently restarted process pairs. Small points show every pair; vertical lines span their observed range. Each request emits 256 tokens. These cohorts use the configurations described here, separately from the four-model MMLU-Pro service scans in main Figure~5.}
\label{fig:s-five-workload}
\end{figure}

\FloatBarrier
\section*{Supplementary Note 22: Frozen-source CS and numerical controls}\addcontentsline{toc}{section}{Supplementary Note 22: Frozen-source CS and numerical controls}

\paragraph{Configuration and scope.}
This qualification uses source \texttt{b56987e}, with a submitted-round CS-on/off control and a bounded singleton State-commit fix, on two Ascend 910B2 devices. The installed 384 product Python files match the source; 100 native payload files match the built wheel. The environment is Python 3.12.13, Torch 2.13.0, Torch-NPU 2.13.0rc1, Triton-Ascend 3.2.2, Transformers 5.14.1, CANN 9.1.0 and driver 26.0.rc1, with 16 CPUs and 512 GiB RAM. This is a separate qualification cohort, not a repetition of the earlier headline deployment.

Both modes use the same Qwen3.5-35B-A3B checkpoint, native payload, speculative path, graphs and cache settings: decode/mixed request ceilings of four, a 1,024-token mixed budget, maximum position 8,192, 512 token pages, 1,024 host token pages, 64 host residents and an 8 GiB host budget per rank. All checkpoint and tokenizer files are hashed. CS-off waits for both ranks to complete all already-submitted computation and maintenance in a batch before planning the next batch. It adds no global device barrier and leaves within-batch overlap available. This is the defined control, rather than a claim that every operation is serialized.

The inputs are the first two question IDs in each of the 14 MMLU-Pro subjects, using five demonstrations, thinking disabled, greedy generation and natural EOS with a 2,048-token cap. Client concurrency is one or four. Each mode starts a fresh service; each pair is repeated in reverse order. All eight arms complete 28 requests, drain both ranks and exit zero. All questions, including capped outputs, remain in the denominator. The small, fixed subset is a qualification sample, not a full-dataset accuracy estimate.

\begin{table}[!htbp]
\centering\small
\begin{tabular}{rllrr}
\toprule
Client concurrency & Order & Correct (on/off) & Same tokens & Same grade\\
\midrule
4 & on, off & 24/28, 23/28 & 8/28 & 27/28\\
1 & on, off & 23/28, 23/28 & 27/28 & 28/28\\
1 & off, on & 23/28, 23/28 & 27/28 & 28/28\\
4 & off, on & 23/28, 23/28 & 6/28 & 28/28\\
\bottomrule
\end{tabular}
\caption{Bounded frozen-source CS qualification. Same-token counts compare complete output token sequences for the same question across modes. Scores use the frozen answer extractor; this is not an independent judge or a performance comparison.}
\end{table}

Within each serial mode, all 28 outputs match across repetitions. Serial on/off differ on question 866 starting at output token index 1089 (zero-based); both outputs reach the cap and receive the same incorrect grade. Concurrent same-mode repetitions match 9/28 outputs for on and 17/28 for off. Both concurrent on arms have two cap stops (questions 866 and 10775); each of the other six arms has one (question 866). No answer is missing or unparsed. These observations retain both between-mode and within-mode variability; they do not attribute it to numerical variation, batching or a State-lifecycle defect.

\paragraph{Matched-history restoration diagnostic.}
A separate fixed-output check runs 19 requests in each CS mode. Two session namespaces receive identical initial and second-turn histories. One third turn remains resident; the other follows 12 unrelated pressure requests, and a fresh namespace supplies the cold reference. Each request emits 128 tokens with EOS ignored. In both modes, resident and restored third-turn outputs match all 128 tokens, while each differs from cold prefill starting at token index 14 (zero-based). Each service records 48,054,272 physical load bytes and 539,656,192 offload bytes, and drains both ranks successfully. The counters are service totals, not per-request timings. This single history narrows the observed difference to a path shared by incremental execution; it does not establish general restoration correctness, bitwise State preservation or the numerical cause. Original failed harness attempts are retained. No diagnostic timing is used as a performance result.

\paragraph{Four-block fixed-history follow-up.}
A subsequent diagnostic repeats the CS-by-reuse comparison in four balanced service-order blocks, using source \texttt{88b2c8a} with the same product Python and serving settings. All 16 fresh services complete 19 serialized, fixed-input requests each (304 requests and 38,912 output tokens), and both ranks drain. Reuse preserves the session namespace; the cold control assigns a unique namespace to every request. Each request is capped at 128 tokens with EOS ignored. Inputs follow the frozen historical continuation, rather than the newly generated output, so this is not a live AgentPerf workload or an accuracy evaluation.

Within each reuse setting, CS-on and CS-off produce identical token sequences for all 152 matched requests across the four blocks. Comparing reuse against cold execution, the resident and restored third-turn requests differ in every block and CS mode, beginning at output token index 14. Thus the earlier path difference is repeatable in this bounded history; it is not attributed to the CS toggle. Each reuse service records 5,140 cached input tokens, 48,054,272 load bytes and 539,656,192 offload bytes. Each cold service records zero cached input tokens, zero load bytes and 695,353,344 offload bytes. These aggregate counters and client timings do not identify device overlap or establish a causal bottleneck. The observed token differences preclude a claim of bitwise equivalence to cold prefill, without establishing which path has higher task quality. Raw events, the original log-framing failure and the corrected audit are retained in the controlled benchmark archive.

\paragraph{Bound tensor inventory and remaining evidence.}
An observer after capacity binding records 94 State declarations per rank. The 30 recurrent declarations are actual FP32 tensors; all declared dtypes match the bound tensors. Each rank has one shared State backing storage of 1,793,064,960 bytes. Tensor views overlap and their apparent element counts must not be summed as independent capacity. This confirms dtype for this cohort, not matched precision or capacity across engines. Subsequent sections report full paired MMLU-Pro quality, first-divergence diagnostics, repeated serving measurements and baseline State inventories under their respective source identities. The original failure records, command receipts, raw responses and hashes are retained with the benchmark archive; no smoke timing is used in the main performance figures.

\paragraph{Physical copy overlap and a frozen restore counterexample.}
Two fresh processes replayed the same 19 serialized prompts, each with 128 greedy outputs. CS-on and CS-off matched on all 2,432 output IDs. Within each process the same 1,360-token prompt produced different outputs following restoration and in an independent cold session. Both restored requests reported 1,353 cached input tokens. Their first difference from the cold reference occurred at output position 15 (token IDs 13 and 310). An additional device-resident execution of the identical prompt matched all 128 restored output IDs in both arms and differed from cold at the same position. A subsequent request-linked actor receipt confirmed device-resident reuse of 1,353 tokens with seven new input tokens. The first logit-probe attempts failed before valid logit collection; the preserved stack identified an update of a probe inference tensor outside InferenceMode. This probe operation was corrected and independently retried. We next examine reused-state versus full-prefill numerical paths. A corrected probe completed all 20 requests, including a second independently cold reference. Its original 19 requests matched the uninstrumented outputs exactly. At committed cursor 1,360, both ranks' sampled layer-0 and layer-38 recurrent checkpoints, committed convolution windows and anchor hidden vectors agreed bitwise between resident and restored execution. The cold references agreed with one another but differed from reuse already after prefill. Layer-0 recurrent-state mean absolute differences were $4.77\times10^{-5}$ and $5.23\times10^{-5}$ on ranks 0 and 1; maxima were 0.1049 and 0.1548. The layer-0 committed convolution windows remained identical.

Before emitted token 15, reuse assigned BF16 logits 24.75 to both token IDs 13 and 310, choosing 13. Both cold references assigned 24.75 to ID 13 and 24.875 to ID 310, choosing 310. These observations identify the immediate greedy-selection mechanism and a preceding, repeatable prefill/state numerical difference. The task-quality impact is outside the scope of this diagnostic. A separate four-request intervention changed cold prefill from 1,024 plus 336 tokens to a single 1,360-token pass. Both cold references retained all 128 output tokens, including ID 310 at position 15. On both ranks, committed layer-0 convolution and FP32 recurrent states agreed bitwise across these two cold partitions. Later sampled layers differed without changing the observed output sequence. A newly prefilled 1,353-token checkpoint followed by a seven-token continuation also selected ID 310 at position 15; it first differed from cold execution at position 107. These bounded controls narrow the earlier position-15 discrepancy toward the checkpoint produced by historical prefill/decode execution. 

A single-device layer-0 replay then reproduced the cold and history-conditioned committed recurrent states and convolution windows bitwise on both tensor-parallel ranks. Starting from the same 1,090-token checkpoint and taking the next three accepted tokens, chunk prefill and token-wise decode agreed bitwise on the projections, convolution outputs, Q/K/V, decay gates and update weights. The written FP32 recurrent states already differed at cursor 1,093: their maximum absolute differences were 0.02988 and 0.02778 on the two ranks. The committed convolution history remained bitwise equal. This isolates the first observed discrepancy in the controlled replay to the GDN state-update computation: prefill uses a chunk-wise WY composition, while decode applies fused token-wise updates. The frozen prefill H kernel casts its incoming FP32 persistent state to a BF16 workspace and rounds the decayed residual to BF16 before the final matrix update. Fused decode uses the incoming FP32 state directly. In a separate device intervention, an explicit FP32--BF16--FP32 input round trip left prefill unchanged bitwise. Applying the same input round trip to decode narrowed its $L_2$ discrepancy from prefill by 56.8\% and 52.1\% on the two ranks. An independent FP64 recurrence and triangular WY solve agree mathematically; reconstructing the two prefill casts using the captured operands reproduced the native prefill state to $L_2$ error at most $3.3\times10^{-6}$. These controls identify arithmetic precision in state generation for this example. They do not establish task-quality equivalence or evaluate a numerical product change.

The two ranks recorded 53.18 and 53.13 ms of total hardware memcpy activity in the instrumented CS-off window, with zero overlap with recorded kernels. With CS-on the corresponding copy unions were 51.96 and 51.74 ms, including 1.48 and 1.49 ms concurrent with kernels. In the restored request's own interval neither rank recorded such overlap in either arm. Durations are rank-local unions over the recorded hardware tasks. Identifying individual state payloads or end-to-end time saved requires additional attribution.

\FloatBarrier
\section*{Supplementary Note 23: GLM State-capacity qualification}\addcontentsline{toc}{section}{Supplementary Note 23: GLM State-capacity qualification}
This separate qualification measures the previously unreported quantity for a new deployment, not for the historical runs in Note~20. GenNova uses frozen source \texttt{ff4f38c}; all 426 product Python files and 538 installed wheel payload files match their pinned artifacts. The baseline uses vLLM \texttt{0fc695f} and vLLM-Ascend \texttt{5cb98ca}, with clean source trees. Both run sequentially on one Ascend 910B2 pair with 16 CPUs and 512 GiB RAM, Torch 2.10.0, Torch-NPU 2.10.0.post4, Transformers 5.5.4, CANN 9.1.0 and driver 26.0.rc1. The historical CPU/RAM quota was 40/384 GiB. All 48 weight shards and the model and tokenizer configuration files match the historical lock; ancillary metadata differences remain in the audit.

Both use BF16 weights, TP2, no MTP, context 8,192, request ceiling 256 and prefill/mixed budget 4,096, with no cross-request cache. GenNova automatically fits State; vLLM uses a memory-utilization setting of 0.9. The effective capacities are therefore measured rather than assumed equal. Both ranks agree on the values below; GenNova's two fresh starts also agree.

\begin{table}[!htbp]\centering\small
\begin{tabular}{lrll}\toprule
Engine & Tokens/rank & Backing (GiB/rank) & Allocation scope\\\midrule
GenNova & 461,696 & 30.523 & Shared State\\
vLLM & 513,536 & 25.895 & KV buffers\\
\bottomrule\end{tabular}
\caption{Actual capacity in the separate GLM qualification. The allocation scopes differ: shared State backing and dedicated KV buffers are not interchangeable memory budgets. No timing or quality comparison is inferred.}
\end{table}

GenNova exposes 3,607 pages of 128 tokens; its 94 token-State tensors are actual BF16, with one additional INT64 request State. The shared backing allocation is 32,774,160,384 bytes/rank; logical token payload at the fitted capacity is 24,998,068,224 bytes/rank. Its views overlap and must not be summed as separate allocations. vLLM exposes 4,012 blocks of 128 tokens and 94 actual BF16 cache tensors; deduplicated KV backing is 27,804,893,184 bytes/rank. Source Data retain exact allocation and reservation values, with the observed GenNova graph-pool reservation; a separate vLLM graph-pool value was not recorded. Observation boundaries differ, so these records do not establish matched temporary-memory peaks.

The GenNova observer reads metadata after normal capacity binding; the vLLM observer uses a named worker-extension RPC without overriding a model method. Each engine completes four short requests capped at 16 tokens and exits zero; both devices are verified free of running processes afterwards. The initial HTTP intake and RPC-serialization failures remain archived. These checks are not answer-quality validation. Historical GenNova capacity remains unknown; SGLang accounting and a common byte-budget control remain outstanding.

\paragraph{Layout accounting.}
A CPU replay of the frozen layout compiler reconstructs the measured capacity without allocating device memory. The 512-byte alignment and the 131,072-byte K, 16,384-byte RoPE and 168-byte request units produce a 2,752,512-byte allocation quantum and 8,257,536-byte typed megablocks. The 3,969-megablock pool reserves one for request State; K and RoPE packing then satisfy $P+\lceil P/10\rceil\leq3968$, giving $P=3607$ token pages. Of the 32,774,160,384 backing bytes, 7,776,092,160 are outside logical token payload, including 7,564,427,264 unused K-group bytes, 203,407,360 unused RoPE-group bytes and the request megablock. Both engines' logical token payload is 54,144 bytes/token. Thus this layout loses token capacity to packing despite a larger backing allocation; different automatic budget policies and allocation scopes also remain. The replay explains the recorded layout, not a validated optimized implementation or a matched-memory throughput comparison.

\FloatBarrier
\section*{Supplementary Note 24: Frozen-source full MMLU-Pro paired quality}\addcontentsline{toc}{section}{Supplementary Note 24: Frozen-source full MMLU-Pro paired quality}
This full Qwen3.5-35B-A3B CS-on arm extends the bounded qualification in Note~22. The source is \texttt{88b2c8a}; its product Python is unchanged from \texttt{b56987e}. Before startup, all 390 installed Python payload files (384 product and six generated), 100 native payload files and 27 checkpoint/tokenizer files are rehashed against the locked artifacts. Hardware, numerical path, runtime and capacity settings follow Note~22, on a new two-device allocation. Client concurrency is four. The frozen full input contains 12,032 questions, with five subject-specific demonstrations, thinking disabled, greedy decoding, natural EOS and a 2,048-token cap. No failed request is selectively retried.

All 12,032 requests complete: 9,567 correct (79.512965\%), 1,523 capped, 46 unparsed and zero missing, with 8,812,539 output tokens. Cap stops and unparsed answers remain in the denominator; the categories can overlap. Both ranks drain and both service and client exit zero. This is one completed quality arm, not independent service repetitions or a performance measurement.

A CPU-only audit checks every raw response-event sequence, exact input-token echo, output-token stream, usage count and termination reason, then independently decodes and applies the same frozen answer extractor. All per-question results reconcile. Deliberately changed input echoes, output tokens, scores and event sequence numbers are rejected by the audit. This is reproducible scoring, not independent judging. Source Data provide category counts, while the controlled benchmark archive retains the exact inputs, full responses, source manifests, scripts and hashes.

\paragraph{Completed baseline cohorts and provenance.}
The vLLM and SGLang arms use the same frozen 12,032 input-token sequences and answer extractor as the GenNova arm. Every baseline response is independently decoded and rescored; input echoes, generated token streams, usage counts and termination reasons reconcile. Capped and unparsed answers remain in the denominator. These quality runs use natural termination and the 2,048-token cap, separately from the fixed-256-token serving scans.

Each initial baseline attempt ended after one HTTP disconnection. The original failures remain archived. Continuation retains exactly 4,143 vLLM and 3,323 SGLang successful responses after independent re-decoding and byte/hash checks, then executes the 7,889 and 8,709 outstanding questions, including the previously failed question in each arm. It preserves the original four-question group boundaries, omits already successful questions and uses one fresh HTTP connection per new request with no automatic retry. Every new request records HTTP 200 and a new connection, with no connection reuse or new transport exception. Full-source and raw-response audits pass before the cohorts are combined.

The original vLLM JSON-event format does not retain the final SSE \texttt{[DONE]} sentinel, and the original SGLang format does not separately retain HTTP status. Their original client assertions cannot be independently reconstructed from those legacy fields. The new continuation transport records add these checks for new requests; they do not retroactively supply missing transport metadata for the retained segment. Content, token, termination-reason and scoring checks apply to all responses.

SGLang remains on the original host with driver 25.2.1. The vLLM continuation moves from the host with driver 25.2.1 to a second host with driver 26.0.rc1; the image, model artifacts and engine/native payload identities are checked against the locked manifests. Host, driver and segment identities remain in the archive. These are segmented quality cohorts rather than independent full-service repetitions.

\paragraph{Paired content quality.}
The primary comparison uses the first successful response for every assigned question. Paired score vectors require identical question IDs, gold labels, categories and input-token hashes. All three comparisons retain the full 12,032-question denominator.

\begin{table}[!htbp]
\centering\small
\begin{tabular}{lrrrr}\toprule
Engine & Correct / 12,032 & Accuracy (\%) & Capped & Unparsed\\\midrule
GenNova & 9,567 & 79.5130 & 1,523 & 46\\
vLLM & 9,567 & 79.5130 & 1,519 & 35\\
SGLang & 9,578 & 79.6044 & 1,534 & 38\\
\bottomrule\end{tabular}
\caption{Frozen-source full Qwen3.5-35B-A3B quality. Every assigned question remains in the denominator. Capped and unparsed categories may overlap. Baseline cohorts include explicitly resumed segments.}
\label{tab:current-full-quality-completed}\end{table}
\begin{table}[!htbp]
\centering\small
\begin{tabular}{lrrrr}\toprule
Comparison & Difference (pp) & 95\% interval (pp) & Left/right only & Exact $p$\\\midrule
GenNova - vLLM & +0.0000 & [-0.4737, +0.4488] & 412/412 & 1\\
GenNova - SGLang & -0.0914 & [-0.5652, +0.3740] & 418/429 & 0.7312\\
vLLM - SGLang & -0.0914 & [-0.5652, +0.3657] & 411/422 & 0.729\\
\bottomrule\end{tabular}
\caption{Paired content-quality contrasts over all 12,032 questions. Differences subtract the right engine from the left. Percentile intervals use 10,000 paired-question bootstrap samples (seed 220226); the two-sided exact McNemar $p$ values are unadjusted descriptive comparisons. These are not process-restart intervals or equivalence tests.}
\label{tab:current-full-quality-paired}\end{table}

\paragraph{First-attempt failure sensitivity.}
Counting each historical first-attempt HTTP failure as incorrect, even if the explicit resumed request answers correctly, gives vLLM and SGLang accuracies of 79.5047\% and 79.5961\%. GenNova minus vLLM is +0.008 percentage points (95\% interval -0.474 to +0.457); GenNova minus SGLang is -0.083 percentage points (95\% interval -0.565 to +0.382). No assigned question is removed in either analysis. Both score vectors, discordance counts and uncertainty outputs are preserved. A small or statistically nonsignificant difference is not an equivalence result; no equivalence margin was prespecified. The question bootstrap does not quantify variation across independent server starts.

The historical 9,581-correct Qwen arm used a different implementation and configuration; its difference from this result is not a controlled treatment effect. The present comparisons do not identify the cause of the separate Intern HLE deficit or establish speculative-decoding losslessness.

\paragraph{Full task quality after the cache-progress repair.}
A CS-on pass of the frozen repaired configuration completes all 12,032 MMLU-Pro questions, with 9,576 correct (79.59\%), 1,536 length-capped answers and 44 completed answers without a parsed option. The pass reuses the exact five-shot input tokens and answer extractor, greedy decoding, thinking disabled, natural EOS and a 2,048-token cap, with four concurrent requests and no automatic retries. Every planned question remains in the denominator. An independent audit reconstructs all raw event streams, decodes tokens, recomputes answers and checks both ranks' shutdown and actual native payloads.

The comparators are the previously audited full-task cohorts; they are not rerun or treated as new independent repetitions. Table~\ref{tab:repaired-quality-local} reports question-paired differences. Intervals use 10,000 paired bootstrap resamples with seed 220226; exact McNemar tests are also retained. The bootstrap describes question uncertainty, not process-restart variability. No equivalence margin was prespecified.

\begin{table}[htbp]
\centering\small
\caption{Repaired-cohort task quality against the fixed full-task comparators. Differences and intervals are in percentage points (repaired minus comparator). Every row pairs the same 12,032 questions.}
\label{tab:repaired-quality-local}
\begin{tabular}{lrrl}
\toprule
Comparator & Correct & Difference & 95\% interval \\
\midrule
Original GenNova & 9,567 & +0.075 & [-0.357, +0.490] \\
vLLM-Ascend & 9,567 & +0.075 & [-0.391, +0.532] \\
SGLang & 9,578 & -0.017 & [-0.490, +0.449] \\
\bottomrule
\end{tabular}
\end{table}

The exact McNemar two-sided $p$-values are Original GenNova: 0.7616, vLLM-Ascend: 0.7788, SGLang: 0.9727. A separate sensitivity counts the original failed vLLM-Ascend and SGLang requests as incorrect, retaining the same denominator. This fresh pass measures the frozen cache-progress repair without changing the numerical kernels. It does not qualify the latest development runtime, a GDN numerical intervention, or host-restored task quality. The full-task pass supplies no throughput comparison.

Correct/incorrect outcomes differ on the following numbers of paired questions: Original GenNova: 695, vLLM-Ascend: 811, SGLang: 852. Against original GenNova, the extracted answer changes on 1,262 questions and the generated token sequence on 9,603. These diagnostic counts describe variation in individual responses; the paired correctness intervals above quantify the net task-accuracy contrast.

Two separate small NPU component checks on the fixed development candidate verify partial reclamation after overwriting recycled allocations and compact GDN/KV transfers under disjoint graph writes. They use simulated inference receipts or component operations and no model weights. They briefly share the host with the full-task quality pass on the other device pair, but do not establish full-model quality or a timing benefit for that candidate.

\FloatBarrier
\section*{Supplementary Note 25: Live-history CS repetitions and progress failures}\addcontentsline{toc}{section}{Supplementary Note 25: Live-history CS repetitions and progress failures}
\paragraph{Independent live-history CS repetitions and incomplete N96 block.}
A separate current-runtime campaign plans three paired process blocks at N64 and N96, with fresh TP2 services for CS-on and CS-off. The arms share a 16-CPU, 128-GiB container allocation and use four 910B2 devices, staggered startup and exchanged device placement across waves. Each rank has an 8-GiB pinned budget, 4,096 device pages and 2,048 host pages. The recovered complete traces use seed 42 and actual generated history for later turns. This protocol differs from the historical headline deployment; its ratios are not pooled with the historical engine comparisons. The run plan specifies 12 services and 20,262 requests.

Ten services complete and independently pass raw-response, history, timing, payload-identity and drain audits, covering 16,144 requests. N64 has three complete process pairs. Its CS-on/off throughput ratios are 1.1078, 1.3828, 1.2442, with geometric mean 1.2399 and a paired-log Student-$t$ 95\% interval [0.9413, 1.6332] ($n=3$, two degrees of freedom). This small-sample interval crosses one and does not establish a stable throughput gain. In the first N64 pair, CS-on increases TTFT p95 from 25.76 to 47.69 seconds. All ten complete services miss the prespecified 10-second TTFT-p95 target; higher throughput does not establish SLO attainment.

N96 has only two complete pairs, with throughput ratios 1.3212, 1.2940. Both arms fail in block 3: CS-on completes 1,991 of 2,059 requests, with 10 submitted failures and 58 unattempted turns; CS-off completes 1,871, with 16 submitted failures and 172 unattempted turns. The CS-on log records a nonempty actor unable to make progress; the CS-off log records a peer runtime failure without a preserved owner traceback. The cgroup OOM and OOM-kill counters remain zero. These observations do not establish a hardware fault or a shared root cause. The failed block is retained and is not silently resumed, replaced or treated as a completed timing sample. No complete three-block N96 estimate is reported.

\begin{table}[!htbp]
\centering\small
\begin{tabular}{rrrrrr}\toprule
Sessions & Block & CS & Tokens/s & TTFT p95 (s) & Mean TPOT p50 (s)\\\midrule
64 & 1 & off & 402.13 & 25.76 & 0.06158\\
64 & 1 & on & 445.48 & 47.69 & 0.04357\\
64 & 2 & off & 379.73 & 61.45 & 0.06120\\
64 & 2 & on & 525.10 & 27.43 & 0.03486\\
64 & 3 & off & 402.36 & 43.68 & 0.05794\\
64 & 3 & on & 500.64 & 30.72 & 0.03824\\
96 & 1 & off & 379.24 & 96.34 & 0.05301\\
96 & 1 & on & 501.06 & 97.41 & 0.03927\\
96 & 2 & off & 376.22 & 110.31 & 0.05007\\
96 & 2 & on & 486.82 & 88.65 & 0.03743\\
\bottomrule\end{tabular}
\caption{Complete services from the live-history CS repeat campaign. N96 block 3 fails in both arms and has no completed performance row. Client-observed per-request mean TPOT is not an individual speculative-token timestamp. Timing and byte counters alone do not establish device compute/copy overlap.}
\label{tab:cs-live-repeats-incomplete}\end{table}

\paragraph{Separately qualified progress-repair candidate.}
A subsequent bounded TP2 real-model regression reproduces a no-progress state in the original native scheduler after 33 of 120 successful requests: 12 continuations wait, none is active or pending, and no pinned page or request slot is free. A candidate retains ordinary unqueued LRU eviction as its first choice, then allows a completed, queued session with no execution or transfer borrow to be evicted and recomputed from its preserved, validated history. Active-state and transfer protections and the Store guard remain in place.

The candidate completes 120 of 120 requests, emits 1,922 tokens and drains both ranks. The 33 shared requests have identical actual prompts and identical outputs; this is a local numerical check, not full task-quality validation. The original and candidate native identities, source patch, regression checks, raw responses and failure dump are archived together. This bounded qualification does not replace the failed N96 block, establish its exact unobserved native state or qualify the candidate on the full quality corpus. The full repaired-quality pass reported in the quality study uses the separately identified repaired runtime.

A subsequent CPU regression isolates a second progress policy: reclaiming only the smallest waiter's demand can leave insufficient device space for a larger FIFO head. A second candidate targets the head's additional demand while retaining FIFO admission and ownership guards. The two repairs pass 116 native tests on the frozen experiment branch and 181 on the newer main-branch architecture. Original and intermediate failing regressions, both patches, native identities and XML receipts are preserved. These CPU tests use simulated device/DMA receipts; they neither extend the first candidate's 120-request device result to the second candidate nor qualify the newer runtime on NPU or full task quality.

\paragraph{Complete post-fix N96 progress regression.}
The second candidate is then tested in a new, separate frozen-runtime N96 pair. Only the native host-scheduler payload changes from the original failed campaign; the full seed-42 workload, model, actual State identities, 8-GiB per-rank host budget and other protocol settings are retained. Both CS arms complete 2,059 requests and 393,784 output tokens, totaling 4,118 requests and 787,568 tokens. Independent acceptance checks every raw response sequence, terminal record, actual complete history, plan and latency aggregate, loaded native identity and rank drain. Both services exit cleanly, with zero owner waiting, active or pending work.

CS-on throughput is 474.12 tokens/s versus 389.17 for CS-off, a ratio of 1.2183. TTFT p95 is 100.21 versus 73.38 seconds, respectively; both still fail the prespecified 10-second target. Median request-mean TPOT is 0.03756 versus 0.05135 seconds. This is one fresh process pair and has no process-restart confidence interval. It qualifies complete progress on this repaired frozen configuration, not the newer main-branch runtime or full task quality. It neither replaces the failed original block nor enters the earlier N96 aggregate; counters and client timings do not by themselves prove device overlap. All raw responses, configuration and failure provenance are archived separately.

\paragraph{Live histories after the cache-progress repair.}
Across the single paired 96-session replay, the CS-on and CS-off arms shared the same tokenized input on 130 of 2,059 aligned turns. On those 130, the fixed-length output token sequences agreed on 34. They agreed on 18 of 96 initial turns and 16 of 34 identical-input continuations. All 34 continuations reported a cache hit in both arms. The other 1,929 turns had already diverged in input history. Concurrent batching and placement varied across the two services. The observations establish output disagreement without assigning a cause to restoration or measuring answer correctness.

Both arms received 33,413,024 logical input tokens. Reported cache coverage was 79.95\% with CS on and 87.94\% with it off. With CS on, the service counters recorded 313.49 GB loaded and 135.00 GB offloaded. With CS off, they recorded 373.01 GB loaded and 112.83 GB offloaded (decimal units). The faster on arm therefore had lower reported cache coverage. The counters do not measure device-timeline overlap or exact recomputation.

\paragraph{Five-block serial campaign on the repaired runtime.}
The five-block campaign uses one 16-CPU, 512-GiB container, with both CS arms running sequentially on the same physical two-device pair. It retains the 8-GiB configured pinned budget per rank and fixed 4,096/2,048 device/host pages. Every arm starts a fresh process and captures its graphs before timing; there is no separate workload warmup, and the compilation cache persists. The 20-arm plan alternates the CS order across five blocks per population. It is distinct from the earlier 128-GiB, four-device parallel campaign and does not replace its failures.
The separately frozen repaired campaign completed five matched restart blocks per population. Its geometric mean CS-on/off throughput ratios were N64: 1.327 (95\% CI [1.231, 1.431]) and N96: 1.180 (95\% CI [1.130, 1.232]). The prespecified latency target passed in 0 of 20 arms. These are finite replay results under the recorded resource limits. The confidence intervals use Student-$t$ on five paired log ratios (four degrees of freedom). N64 completed 1,318 turns per arm. Across its five blocks, TTFT p95 spanned 44.50--66.22 s on and 16.05--18.89 s off, increasing with CS-on in all five blocks. Request-mean TPOT p50 spanned 33.06--43.82 ms on and 73.08--89.57 ms off. The combined latency target passed in 0 of 10 arms. N96 completed 2,059 turns per arm. Across its five blocks, TTFT p95 spanned 94.40--100.18 s on and 92.10--181.58 s off, increasing with CS-on in one of five blocks. Request-mean TPOT p50 spanned 38.80--46.12 ms on and 53.79--74.50 ms off. The combined latency target passed in 0 of 10 arms.

\begin{table}[tbp]
\centering
\small
\caption{All five paired restarts per population, evaluated with the frozen repaired CS candidate. The throughput ratio compares the two arms within each block. TTFT columns report p95.}
\label{tab:cs-five-blocks}
\begin{tabular}{rr rrr rr}
\toprule
Population & Block & On tok/s & Off tok/s & Ratio & On TTFT (s) & Off TTFT (s) \\
\midrule
64 & 1 & 396.41 & 298.28 & 1.329 & 48.97 & 18.29 \\
64 & 2 & 418.37 & 339.90 & 1.231 & 44.50 & 18.89 \\
64 & 3 & 427.79 & 298.89 & 1.431 & 66.22 & 16.17 \\
64 & 4 & 410.10 & 322.11 & 1.273 & 62.34 & 16.05 \\
64 & 5 & 410.21 & 297.15 & 1.380 & 48.41 & 17.03 \\
96 & 1 & 404.26 & 347.01 & 1.165 & 98.46 & 151.03 \\
96 & 2 & 409.97 & 354.19 & 1.157 & 96.89 & 92.10 \\
96 & 3 & 424.01 & 366.27 & 1.158 & 100.18 & 112.23 \\
96 & 4 & 420.34 & 334.69 & 1.256 & 94.40 & 134.85 \\
96 & 5 & 399.87 & 342.72 & 1.167 & 96.69 & 181.58 \\
\bottomrule
\end{tabular}
\end{table}

\FloatBarrier
\section*{Supplementary Note 26: Llama request timeline and prefill intervention}\addcontentsline{toc}{section}{Supplementary Note 26: Llama request timeline and prefill intervention}
\paragraph{Protocol and perturbation controls.}
A separate Llama C256 diagnostic uses one fresh TP2 service with the full shared-container 16-CPU quota. It retains two 600-request warmups, an unprofiled 600-request control, a profiled case with up to 60 seconds of CPU/NPU tracing, two excluded profiler-finalization requests and a final unprofiled control. Independent acceptance reconciles all 3,004 responses. The fixed 256-token outputs are a performance workload, not task-quality validation.

The unprofiled controls delivered 1,625.54 tokens/s before tracing and 1,585.45 afterward. The profiled run delivered 952.81 tokens/s including synchronous trace export. Per-rank SQLite files, normalized timelines, host events, raw responses and the earlier startup failure are in the archive.

\paragraph{Request completion and the next wave.}
The approximately 60.4-second rank windows contain kernel-or-copy activity for 85.46\% and 85.31\% of their durations. Both contain one approximately 8.2-second internal gap without a recorded kernel or copy. Joining client response identities to host task records places this interval between completion of the first 256 model requests and the next prefill wave; no recorded planned task remains uncompleted at that boundary. The first replacement request is dispatched 3.361 s after the gap begins, and its response-created event reaches the client at 7.625 s. The model worker records an 8.180 s interval between its last empty plan and the next prefill plan. For the first wave, final model-task completion precedes client response end by 4.719--8.803 s. Thus the 253--256 outstanding HTTP requests during the gap include responses whose model work has already finished. These observations locate a result-delivery and workload-replenishment boundary, but do not distinguish HTTP-child scheduling, serialization, socket delivery or validation/ingress delays. A response-created timestamp is measured at the client after HTTP submission, not at actor enqueue. Client and worker clocks agree within eight microseconds at the recorded timestamps. The gap remains in the recorded-action coverage denominator. A synthetic, non-worker trace entry named \texttt{Free} with empty arguments does not establish a host memory-free call. AllReduce, MatMulV3 and paged attention lead summed kernel durations, but overlapping streams and communication waiting prevent interpreting those sums as exclusive cost fractions. The trace does not establish a complete bottleneck attribution or explain the full high-concurrency performance reversal.

\paragraph{Variation across fresh services.}
Across three process starts per engine at Llama concurrency 256, marginal 95\% intervals for geometric-mean throughput are 1,601--1,667, 1,760--1,776, 1,776--1,990 tokens/s for GenNova, vLLM and SGLang, respectively. The intervals use log throughput and two Student-$t$ degrees of freedom. Each service supplies one observation at each concurrency. The headline uses ratios of medians. The original Qwen scan has one archived start per engine; the revised three-start cohort is reported with the model-serving study.

\paragraph{Prefill-budget intervention.}
One concurrent pair of fresh services compares prefill budgets 8,192 and 4,096, with eight CPU cores per arm. Both retain TP2, 4,096 KV pages, bfloat16, decode population 256, context 8,192, fixed 256 output tokens, disabled task queue, and identical input and native identities. Each arm has two preflight requests, two excluded 600-request warmups and one measured 600-request case; independent acceptance reconciles all 3,604 responses.

Halving the prefill budget changed throughput from 1,578.54 to 1,574.18 tokens/s (ratio 0.9972). The p95 TTFT ratio was 1.0604 and the median request-average TPOT ratio was 0.9210. Each setting was measured in one service start.

\paragraph{Profiler finalization.}
For Llama, the largest gap between any two positive client chunks was 0.924 s in the first unprofiled control, 63.712 s in the profiled run and 0.796 s in the second unprofiled control. During the 63.712 s gap all 256 requests remained outstanding. It occurred later than the 8.2 s internal gap in the hardware trace. The later client pause overlaps more than 99\% of its duration with each rank's interval from the last recorded host event to profiler finalization. The frozen submission wrapper calls profiler stop synchronously at its 60 s deadline, before advancing submission, and then writes its host journal. This alignment supports profiler finalization as the explanation for the long client pause. The earlier 8.2 s hardware interval has no such finalization marker. Its request-identity join locates the response-delivery and next-wave admission boundary described above; the individual blocking stage remains unresolved.

\FloatBarrier
\section*{Supplementary Note 27: Software versions and measurement scope}\addcontentsline{toc}{section}{Supplementary Note 27: Software versions and measurement scope}
\paragraph{Source data for figures and tables.}
The data catalogue links each empirical display to its Source Data or original audit, with the software revision and comparison cohort. The original audit covers 65 Source Data files and reconstructs all 72 aggregates in Fig.~5 from the three independent starts per engine. At each concurrency, the plot divides the engine median by the vLLM median. Where physical allocation was not measured, the catalogue records that field as unknown. The original historical capacity comparison is missing its aggregate receipt. Its frozen CSV and four individual point audits are available.

\paragraph{CS experiments and scheduler versions.}
The fixed-history factorial diagnostic comprises 16 starts and 304 exact-input requests. The fixed diagnostic uses scheduler SHA-256 prefix \texttt{0fff6448}. The repaired profile and live runs use \texttt{483ac1b4}. The latter belong to the frozen repaired composite, whose source and Python identities are \texttt{a8ba40a} and \texttt{88b2c8a}. The scheduler difference precludes treating all three campaigns as one unchanged executable. Re-auditing the fixed requests checks input and output hashes, cache reports and response IDs. Request and rank inventories identify the serving processes; they do not provide a per-request engine-to-device dependency graph. The factorial replay supplies a fixed-input correctness/control observation, the repaired profile supplies device intervals, and the five-block campaign supplies the live process-level effect. Their speedups are not divided to assign an explained fraction.

\paragraph{Physical State budgets.}
Actual rank inventories deduplicate storage identities before counting bytes. The fixed diagnostic/profile State backing is 1,793,064,960 bytes per rank, whereas the live CS configuration has 18,874,368,000 bytes per rank. These are shared physical State allocations, not sums of tensor-view shapes, KV-token capacities, total device peaks or host budgets. The observed Qwen key/value and convolution States use BF16 and recurrent States use FP32. Preparation/capture memory peaks retain their observation scope. Separate graph backing, serving temporary high-water marks and actual host backing remain unknown where the archive did not sample them. Previously measured baseline host allocations apply only to their own recovery configuration and do not establish a common byte budget for historical curves.

\paragraph{Device-window association.}
The repaired diagnostic provides 38 fixed requests and 76 request/rank windows. Only 24 windows intersect recorded device tasks; the other 52 have no captured task interval and their physical durations remain unknown. An interval join retains actual device task IDs and both rank-local compute and memcpy unions; it associates tasks intersecting a client's observed request window. It does not identify the physical state payload or prove an exact causal request-to-task mapping. The full-capture strict kernel/copy overlaps remain zero in CS-off and approximately 1.48 and 1.49 ms in CS-on on the two ranks. The previously identified restored-request intervals have no such overlap. Memcpy direction/bytes, actual recomputation, restoration waiting, checkpoint-transfer bytes and live-load device overlap are unmeasured by this join. Logical cache counters cannot fill these fields. Accordingly the live speedup is an end-to-end scheduling effect, without a quantified restoration-efficiency attribution.

A separate accepted 24-request finite restoration diagnostic supplies physical payload evidence for two restored targets. On each rank, targets at lengths 2,305 and 8,193 have 61,030,400 and 127,352,832 verified H2D payload bytes, with prior-store coverage and sampled payload agreement at retirement. The maximum observed host backing is 7,990,149,120 bytes per rank in that configuration. These observations establish a bounded actual restore; sampling is not exhaustive bitwise state equality. Their synchronized observer, 16k capacity and engine-dependent histories preclude throughput, full-task quality or 65k-context qualification. They are not substituted for missing per-request physical bytes in the live CS campaign.

\paragraph{Model files and quality cohorts.}
The repaired Qwen and archived baseline model manifests agree on all 24 content-critical model/tokenizer files, including all 14 weight shards. The baseline manifests contain three additional metadata files; manifest identity is therefore not asserted from a whole-file hash. The repaired 9,576/12,032 result is separate from the original 9,567/12,032 Qwen result, historical integration results of 9,581/12,032 for Qwen3.5 and 9,491/12,032 for Qwen3.8, and the aligned-page single-arm result of 9,606/12,032. The historical Intern comparison remains 9,856 versus 9,832 out of 12,032, with its original frontend and native-build identities. Missing historical weight-content evidence remains unknown. The 200-question serving subsets, bounded CS correctness checks, common-judge unresolved bounds and censored SWE application observations retain their own task sets, denominators and scoring protocols. The repeated Qwen serving scan (\texttt{d0d6b39f}), Intern service scan (\texttt{c49739c7}), GLM scan (\texttt{ff4f38cf}) and Llama scan (\texttt{3d4123bd}) retain separate source identities. A shared checkpoint name does not transfer the paired repaired quality qualification to those implementations. Fixed-length performance scans of GLM or Llama acquire no full-task quality qualification from Qwen or Intern. No result establishes equivalence, noninferiority or correctness of a later development/numerical path.

The catalogue, score checks, request-window joins and byte counts were reconstructed from archived data. The r8 restart study and externally clocked arrivals below report new measurements under their own deployment settings.

\FloatBarrier
\section*{Supplementary Note 28: vLLM restart study}\addcontentsline{toc}{section}{Supplementary Note 28: vLLM restart study}
The preregistered r8 schedule completes six independent service starts: N64, N96, N96, N64, N64, N96. N64 has 1,318 requests and 257,638 output tokens per start; N96 has 2,059 requests and 393,784 tokens. All 10,131 requests complete, producing 1,954,266 tokens, without retries, failed requests or unattempted r8 slots. Performance excludes the separate 1,318-request pressure qualification and four cold/resident exact-token checks. Those checks do not constitute full task-quality or long-soak acceptance.

\begin{table}[!htb]
\centering\small
\begin{tabular}{rrrrr}
\toprule
Sessions & Start & tokens/s & TTFT p95 (s) & TPOT p50 (s)\\
\midrule
64 & 1 & 320.328 & 17.653 & 0.16350\\
96 & 2 & 316.748 & 42.512 & 0.14303\\
96 & 3 & 296.595 & 43.388 & 0.15551\\
64 & 4 & 307.063 & 18.332 & 0.17268\\
64 & 5 & 300.446 & 17.701 & 0.18593\\
96 & 6 & 315.620 & 42.278 & 0.14295\\
\bottomrule
\end{tabular}
\caption{All six r8 performance starts, in registered order. TPOT is the median request-mean time per output token. All fail the TTFT p95 target of 10 s; each satisfies the TPOT target of 0.2 s.}
\label{tab:r8-starts}
\end{table}

Across three starts, N64 throughput has median 307.063 tokens/s and range 300.446--320.328; N96 has median 315.620 and range 296.595--316.748. The median per-start TTFT p95 is 17.701 s (range 17.653--18.332) and 42.512 s (42.278--43.388), respectively. The 95\% Student-$t$ intervals for \emph{mean} throughput are [284.128, 334.430] and [281.525, 337.783] tokens/s, using two degrees of freedom. These intervals are not median intervals; they assume roughly normal restart variation and are unstable at $n=3$. No request-level bootstrap, cross-engine paired effect or SLO-positive subset is used.

\begin{figure}[!htb]
\centering\includegraphics[width=\textwidth]{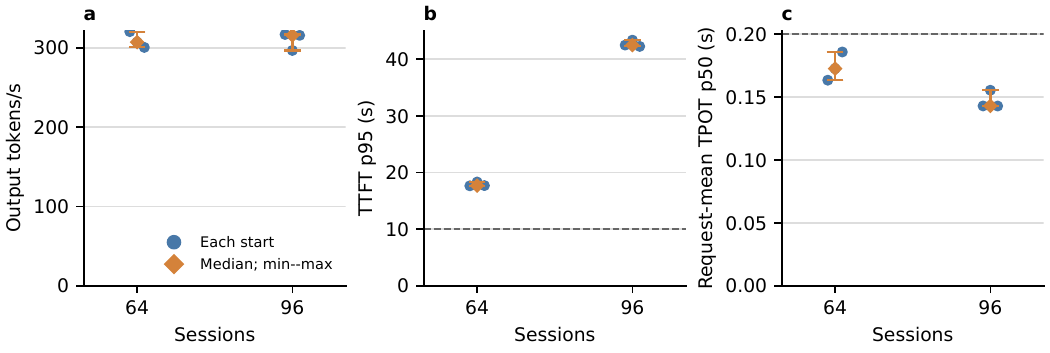}
\caption{Independent vLLM restarts (r8). Dots show individual process observations, diamonds their medians and whiskers min--max, not confidence intervals. Dashed lines mark registered latency targets. The panels contain only r8; historical engine curves are not pooled or used as speedup denominators.}
\label{fig:s-r8-restarts}
\end{figure}

The r8 services use vLLM and vLLM-Ascend 0.23.0. Their revisions are \texttt{0fc695f} and \texttt{5cb98ca}, respectively. The external pending-transfer guard and fresh-connection transport distinguish r8 from r5--r7. The frozen performance adapter excludes the qualification-only tracing subclass; all six starts share the same 11 loaded critical native-library hashes and actual per-rank host backing of 137,183,543,296 bytes. Model identity is anchored by 24 content-critical hashed files. Forty-CPU affinity is within an 80-CPU/768-GiB cgroup. This differs from a dedicated 40-CPU quota and from historical software stacks; no new cross-machine matched ratio is inferred. A configured context ceiling of 65,536 is not a complete long-trace/open-loop qualification.

The planned/attempted/valid/failed/unattempted start counts are 6/2/1/1/4 for r5, 5/1/0/1/4 for r6, 6/4/3/1/2 for r7 and 6/6/6/0/0 for r8. Startup qualification has a separate record. Each cohort's timing statistics use its own completed service starts.

\FloatBarrier
\section*{Supplementary Note 29: Baseline State inventories and clock calibration}\addcontentsline{toc}{section}{Supplementary Note 29: Baseline State inventories and clock calibration}
\paragraph{Bound state in two prospective vLLM services.}
Both tensor-parallel ranks retained 30 Gated DeltaNet layers with BF16 convolution buffers and FP32 recurrent matrices and 11 attention modules with BF16 keys and values. Observations before and after four fixed prompts agreed in each service. In the quality configuration, 913 blocks occupied 21,473,058,816 unique cache bytes per rank. With the Figure~5 serving limits and utilization setting, 909 blocks occupied 21,378,981,888 bytes per rank. These measurements describe fresh services. The original timed processes lack bound-tensor snapshots.

\paragraph{Historical external-clock transport calibration.}
A separate device-prefix vLLM calibration scheduled 24 sessions independently of responses at 0.10 sessions/s. The first replay completed 496 of 504 turns; one connection failed, leaving seven later turns unattempted. A fresh process using one connection per request completed the identical schedule and all 92,649 output tokens. Input echoes, generated histories, output streams and per-turn eligibility times reconciled. The last intended session arrived at 230.26 s, followed by 596.02 s of drain. Across completed turns TTFT p95 was 12.64 s and median request-mean TPOT was 124.79 ms. Steady-state capacity under host offload remains unmeasured by this calibration.

\FloatBarrier
\section*{Supplementary Note 30: Complete traces under externally clocked arrivals}\addcontentsline{toc}{section}{Supplementary Note 30: Complete traces under externally clocked arrivals}
\label{sec:openloop-complete-traces}
\paragraph{Scope and fixed resources.}
This experiment separates complete-trace qualification, load selection and formal arrival measurements. All use Qwen3.5-35B-A3B with tensor parallelism two on the same pair of Ascend 910B2 devices, within a 16-CPU, 128-GiB container. This resource configuration differs from the 512-GiB paired CS control and the 768-GiB r8 baseline study. Model identity is bound to 24 hashed content-critical files, including all 14 weight shards. Before each service starts, the controller checks the fixed source, model identity anchor, native payloads and device mapping. Services run sequentially. The machine is shared with other work; the experiment does not claim exclusive use of the entire host.

GenNova uses source \texttt{a8ba40a}, Python \texttt{88b2c8a} and the repaired native scheduler payload with SHA-256 prefix \texttt{483ac1b4c93e}. vLLM and vLLM-Ascend use \texttt{0fc695f} and \texttt{5cb98ca}; SGLang uses \texttt{baa9bef}. The latter two retain their supported host-cache paths. Each engine has a 65,536-position ceiling and an 8,192-token mixed/prefill budget. GenNova and vLLM allow 32 concurrent requests. SGLang requests 32 but its speculative-decoding configuration reduces the effective limit to 25; its token pool is 131,072 and its recurrent-state cache limit is 128. A common per-rank ceiling of 8 binary GiB bounds configured host-state memory. Within this ceiling, SGLang uses \texttt{hicache-size=4}, whose unit is decimal GB. Observed host cache-data backing is 8,587,837,440 bytes per rank for GenNova, 8,569,569,280 for vLLM and 4,017,111,040 for SGLang, with another 993,539 CPU-bookkeeping bytes per SGLang rank. These observations do not equate effective capacities. SGLang's recurrent state is BF16, whereas GenNova uses an FP32 recurrent path. This is a comparison of fixed, qualified engine profiles; it does not isolate the causal effect of CS, cache capacity or numerical precision.

\paragraph{Complete-trace context qualification.}
Each engine completes all eight unchanged source tasks, totaling 168 model turns and 30,883 prescribed output tokens. The check reconstructs actual generated histories, input echoes, output IDs, usage counters and terminal records. GenNova's primary session-prefix namespace is shorter, reaching 58,389 input-plus-output positions; a separate complete 21-turn longest-task extension with the canonical prefix reaches 58,406 and adds 8,024 output tokens. The two baselines reach 58,406 in their eight-task checks. Thus the services execute the full source traces under the configured 65,536-position ceiling; they do not test a synthetic request occupying exactly 65,536 positions. In total these checks verify 525 requests and 100,673 output tokens. They supply transport and context evidence, without performance repetitions or semantic task scoring.

All preliminary failures remain in the record. GenNova's primary request check passes, but the first controller's shutdown selection produces API exit 1; its extension exits 0. The vLLM API exits 0 after an internal worker-shutdown escalation. Three earlier SGLang starts stop before the qualification client runs: a missing CANN Python search path, pinned allocation with the larger decimal-GB cache setting, and our observation adapter's use of an absent scheduler attribute. The corrected adapter uses the engine's parallel-rank accessor. The subsequent SGLang service completes all 168 turns and exits 0. Its original auditor rejects an additional legitimate \texttt{reasoning\_tokens=0} usage field; a corrected auditor independently accepts the unchanged raw streams, checking the required integer counters and the extension's bounds. The completed model work is not repeated to repair that auditor. All services release the assigned device pair. API exit status, internal worker termination and request validity remain separate observations.

\paragraph{Planning pilots and frozen loads.}
One fresh pilot service per engine receives 24 sessions: three seeded permutations of the same eight complete tasks, with intended arrivals spaced by $10/3$ seconds over an 80-second horizon. All three complete 504 turns and 92,649 output tokens, with no failed or unattempted turns. The time from first eligibility to final termination is 307.442 seconds for GenNova, 600.129 for vLLM and 1,023.169 for SGLang. Dividing validated token rate by mean prescribed output per task gives planning rates of 4.684, 2.399 and 1.407 sessions/min, respectively. These finite, draining pilots select loads; they are not steady-capacity estimates. Actual arrival records show all 24 sessions arriving within the horizon; maximum arrival lateness is 1.220, 1.268 and 0.311 seconds, respectively. Eligibility-based latency retains this client delay.

Before observing any pilot, the rule fixes the common formal loads from the minimum planning rate: one third rounded down to the nearest half session/min, the rate rounded to the nearest half, and three times the rate rounded up to the nearest half. The rule also enforces a minimum low rate of 0.5 and at least 0.5 spacing. It yields nominal rates of 0.5, 1.5 and 4.5 sessions/min. The three complete arrival plans, windows, latency targets, stop rules and all 27 service slots are frozen before the first formal service starts. Poisson interarrival times use seed 42; task identities follow seeded shuffled cycles. All engines and all three starts at a rate share the same frozen arrival realization. Replication therefore measures service-start variation conditional on these schedules, rather than uncertainty across arrival traces. Intended sessions over the complete 20-minute horizon are 15, 33 and 96. Within the 15-minute measurement window the scheduled counts are 11, 22 and 67: realized offered rates of 0.733, 1.467 and 4.467 sessions/min, distinct from the nominal Poisson parameters.

\paragraph{Formal windows and accounting.}
The balanced order rotates both rates and engines across three repetitions, with a fresh service for every engine--rate cell and repetition. Each service has a fixed 300-second warmup followed by a 900-second measurement window; arrivals continue throughout both. Startup and compilation before the clock origin are excluded. Per-engine compilation caches are reused across services. A further 1,200 seconds is allowed for drain after the arrival horizon. Requests have a 1,800-second timeout. No request retries or replacements selected by positive latency outcomes are allowed. A validly audited request-failure run remains in the denominator; unsafe cleanup, resource failure or identity corruption stops the campaign and leaves remaining slots explicitly unattempted.

A session's first turn becomes eligible at its intended arrival time. Each later turn becomes eligible when the preceding response ends plus the recorded tool wait. Generated tokens, rather than source answer text, form the subsequent history. Session arrivals are independent of service responses, while the dependent turns of one session retain this causal order. TTFT starts at eligibility, including client-dispatch lateness. Request-mean TPOT is the interval from first to last observed output chunk divided by output tokens minus one; it is unobservable for a single output chunk and never replaced by zero. A service passes the joint target only when every turn eligible during measurement completes, all of those TPOT observations exist, TTFT p95 is at most 10 seconds and median request-mean TPOT is at most 0.2 seconds. The eligibility cohort retains responses completing after the window.

Window throughput counts independently validated successful output tokens by observed chunk time. Goodput credits the full output of an individually qualifying request at its completion time. These use different time-attribution rules, so their window totals need not be ordered. Failed partial output is archived but excluded from validated throughput. Failed turns, subsequent unattempted turns and unknown downstream eligibility remain explicit. Minute accounting distinguishes scheduled and actual arrivals, eligible and dispatched turns, actual software scheduler admissions, completion, outstanding client requests and active sessions. Session conservation checks offered minus completed minus failed against change in active sessions. Active client sessions include tool waits and differ from a server execution or waiting queue.

\paragraph{Server observations and interpretation.}
Baseline queue/cache metrics and native software counters are sampled without synchronized device-transfer observers. They remain engine-specific; tensor-parallel counters are kept by rank rather than summed as independent requests. HTTP metric timestamps mark query start, not exact server event times. Loaded library identities, startup state inventories, raw streaming responses, per-minute client records, service shutdown and pair-idle cleanup are retained separately. Engine-internal synchronous fallback paths remain part of the measured implementation. They do not constitute an external diagnostic observer or establish a physical transfer-efficiency effect.

Auxiliary progress reporting reads client logs at low priority on one CPU. During formal slot 20, its read-only reader changes from full-file scans to incremental parsing; the prior reader and change record are retained. This changes neither the serving implementation nor the frozen requests, arrival rates or windows. The reporting overhead is not separately measured.

One-off device-management snapshots during formal warmup retain HBM and owned-process memory in the tool's printed MB units, together with query offsets and missing observations. These readings include driver/allocator scope and are separate from bound tensor-storage inventories. They do not supply peak memory, exact graph/temporary bytes or physical transfer volume.

Process starts are the replication units. Final cell summaries use the median and complete observed range of three planned starts, retaining negative and failed observations; no confidence interval for the median is inferred from three starts. The frozen 15-minute windows test sensitivity to offered load. Assessing sustainable service additionally requires the latency target, completion versus offered rates and queue trends together, with longer observation if trends remain ambiguous. These fixed-length streams establish neither natural-EOS behavior, independent task accuracy, numerical equivalence nor a hardware capacity bound.

\paragraph{All formal starts.}
All 27 frozen service slots are attempted. Complete-request starts number 24; 3 starts retain request failures or unattempted turns. Across all planned work, 25,465 of 27,153 turns complete, with 120 failed and 1,568 unattempted. Of 5,051,772 prescribed output tokens, 4,701,290 are independently validated in successful complete responses. Failed partial output remains archived outside this validated total. The joint latency target is met in 24 of 27 starts. Table~\ref{tab:openloop-starts} reports every start in frozen order; Table~\ref{tab:openloop-cells} summarizes all three planned starts per cell. The cell ranges describe process variation conditional on the shared arrival trace, without a confidence interval for the median. No failed start or latency-negative start is dropped.

\begin{figure}[!htb]
\centering\includegraphics[width=\textwidth]{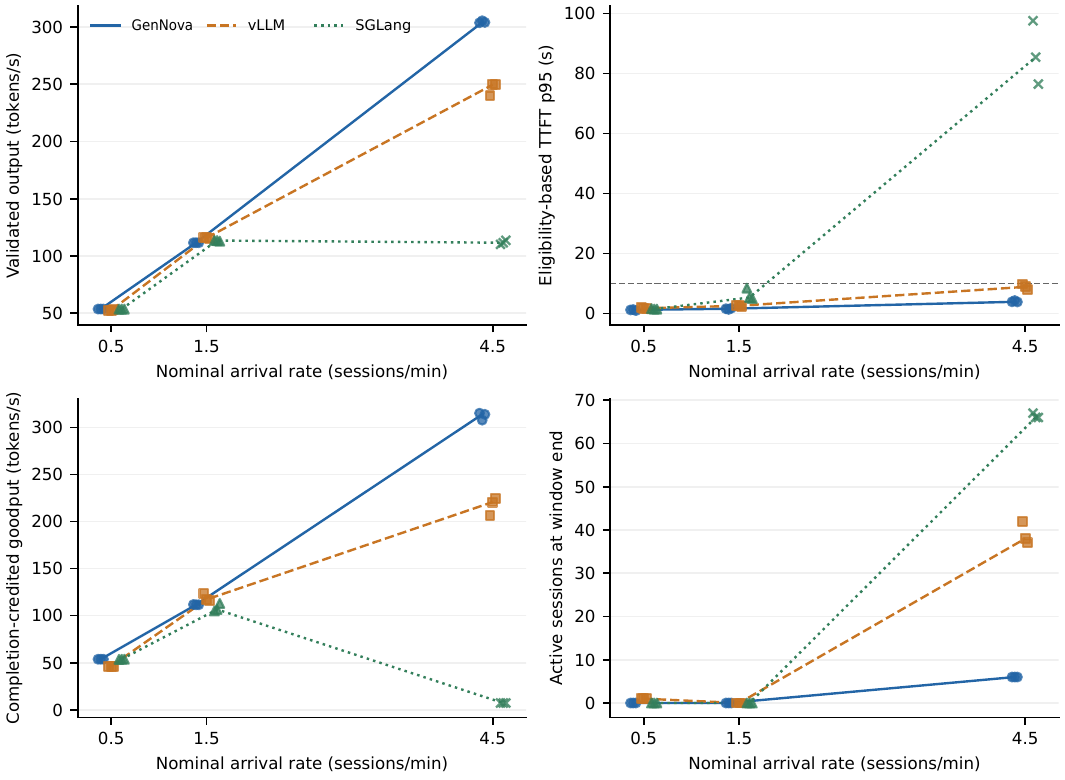}
\caption{Externally clocked complete-trace sensitivity to nominal session arrival rate. Points retain individual starts; lines connect cell medians. Small horizontal offsets separate engines and repeats. A cross marks a start with failed or unattempted turns. The dashed TTFT line marks 10 seconds. Validated output uses observed chunk times, whereas goodput credits complete individually qualifying requests at completion. Active client sessions include tool waits. Rates use the same frozen arrival realization for all engines and starts; the result does not isolate hardware capacity, precision or a specific cache mechanism.}
\label{fig:s-openloop-load}
\end{figure}

\begin{figure}[!htb]
\centering\includegraphics[width=\textwidth]{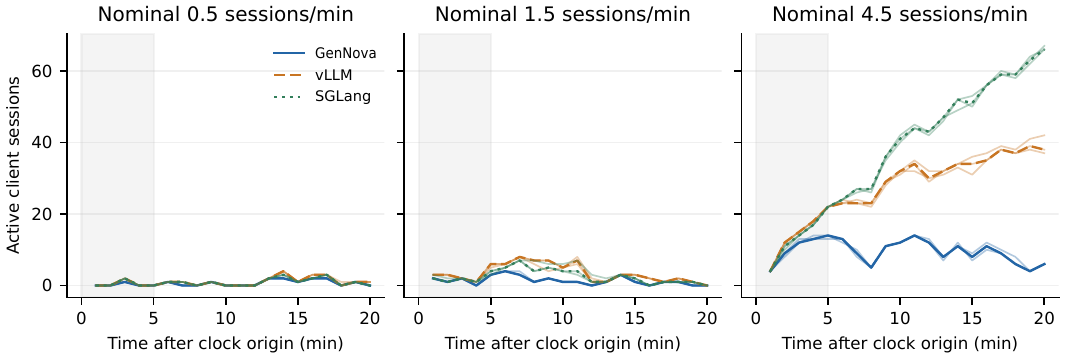}
\caption{Active client sessions throughout the complete fixed arrival horizon. Thin lines retain all starts and thick lines their pointwise medians; the shaded first five minutes are warmup. All sessions share the nominal-rate plan, while response-dependent tool continuations and completions differ across services. The curves include tool waits and are not interchangeable with server execution or waiting queues. Full offered, completed, failed and server-sample records are retained with the numerical Source Data.}
\label{fig:s-openloop-backlog}
\end{figure}

\paragraph{Load, completion and backlog.}
Figure~\ref{fig:s-openloop-load} reports token throughput, latency from eligibility, goodput credited at completion and active client sessions at the measurement end. Figure~\ref{fig:s-openloop-backlog} retains the entire minute trajectory, including warmup. The numerical files additionally retain all observed server queue/cache samples by engine and rank, and minute client conservation and backlog changes. The slope in the cell table is a descriptive least-squares trend over minute endpoints from the warmup boundary at 300 seconds through 1,200 seconds. It is not a confidence interval or a steady-capacity criterion; active sessions include recorded tool waits. Offered and completed sessions must be read alongside this trend and the complete latency cohort. At the highest nominal rate, starts meeting the joint latency target while ending with more active client sessions than at the warmup boundary number 0/3 for GenNova, 3/3 for vLLM and 0/3 for SGLang. Thus a positive latency result can coexist with accumulation over this fixed window. This client-session observation includes tool waits; it complements actual server queues rather than replacing them.

\paragraph{Independent audit and service cleanup.}
Each raw streaming response and generated history is independently reconstructed, then the final accountant recomputes all start and minute summaries from the originals. A separate event-based implementation also checks all 27 services and all 540 minute windows, including cross-window output/completion credit, latency, failed or unknown downstream eligibility, session conservation and final drain. All assigned device pairs are idle after cleanup. All API launchers exit with code zero; internal worker-shutdown escalation occurs in 3 starts and is recorded separately. Neither API exit 0 nor an idle pair is used as evidence of graceful exit of every worker. The original records and archived numerical summaries preserve the same planned denominator.

\begin{table}[!htb]
\centering\footnotesize
\setlength{\tabcolsep}{3pt}
\begin{tabular}{rlrrrrrrrrr}
\toprule
Slot & Engine & $\lambda$ & Done/plan & F/U & tokens/s & TTFT (s) & TPOT (ms) & Goodput & Active & Drain (s)\\
\midrule
1 & GenNova & 0.5 & 308/308 & 0/0 & 53.69 & 1.18 & 5.35 & 53.69 & 0 & 0.00\\
2 & vLLM & 0.5 & 308/308 & 0/0 & 52.34 & 1.98 & 10.76 & 46.34 & 1 & 14.20\\
3 & SGLang & 0.5 & 308/308 & 0/0 & 53.69 & 1.60 & 8.35 & 53.59 & 0 & 0.00\\
4 & vLLM & 1.5 & 693/693 & 0/0 & 116.05 & 2.71 & 22.50 & 123.83 & 0 & 0.00\\
5 & SGLang & 1.5 & 693/693 & 0/0 & 113.57 & 8.45 & 12.36 & 105.01 & 0 & 0.00\\
6 & GenNova & 1.5 & 693/693 & 0/0 & 111.58 & 1.56 & 7.12 & 111.87 & 0 & 0.00\\
7$^{*}$ & SGLang & 4.5 & 1458/2016 & 40/518 & 110.18 & 97.63 & 59.72 & 7.12 & 67 & 1,200.48\\
8 & GenNova & 4.5 & 2016/2016 & 0/0 & 303.59 & 3.88 & 20.53 & 315.34 & 6 & 70.74\\
9 & vLLM & 4.5 & 2016/2016 & 0/0 & 239.75 & 9.83 & 107.65 & 206.69 & 42 & 429.26\\
10 & SGLang & 1.5 & 693/693 & 0/0 & 113.49 & 5.32 & 11.80 & 106.60 & 0 & 0.00\\
11 & GenNova & 1.5 & 693/693 & 0/0 & 111.62 & 1.35 & 6.89 & 111.63 & 0 & 0.00\\
12 & vLLM & 1.5 & 693/693 & 0/0 & 115.81 & 2.55 & 21.51 & 117.18 & 0 & 0.00\\
13 & GenNova & 4.5 & 2016/2016 & 0/0 & 305.35 & 4.29 & 21.45 & 307.93 & 6 & 72.55\\
14 & vLLM & 4.5 & 2016/2016 & 0/0 & 250.09 & 8.86 & 101.45 & 220.79 & 38 & 389.71\\
15$^{*}$ & SGLang & 4.5 & 1450/2016 & 40/526 & 111.57 & 85.47 & 52.89 & 7.12 & 66 & 1,200.46\\
16 & vLLM & 0.5 & 308/308 & 0/0 & 52.64 & 1.63 & 10.99 & 46.34 & 1 & 11.09\\
17 & SGLang & 0.5 & 308/308 & 0/0 & 53.69 & 1.45 & 8.38 & 53.69 & 0 & 0.00\\
18 & GenNova & 0.5 & 308/308 & 0/0 & 53.69 & 1.28 & 5.37 & 53.69 & 0 & 0.00\\
19 & vLLM & 4.5 & 2016/2016 & 0/0 & 249.49 & 7.85 & 100.56 & 224.25 & 37 & 375.61\\
20$^{*}$ & SGLang & 4.5 & 1452/2016 & 40/524 & 113.67 & 76.50 & 48.31 & 7.12 & 66 & 1,200.47\\
21 & GenNova & 4.5 & 2016/2016 & 0/0 & 303.93 & 3.84 & 19.49 & 314.04 & 6 & 72.33\\
22 & SGLang & 0.5 & 308/308 & 0/0 & 53.69 & 1.45 & 8.22 & 53.69 & 0 & 0.00\\
23 & GenNova & 0.5 & 308/308 & 0/0 & 53.69 & 0.95 & 5.34 & 53.69 & 0 & 0.00\\
24 & vLLM & 0.5 & 308/308 & 0/0 & 53.00 & 1.72 & 10.25 & 46.34 & 1 & 7.65\\
25 & GenNova & 1.5 & 693/693 & 0/0 & 111.58 & 1.74 & 6.80 & 111.58 & 0 & 0.00\\
26 & vLLM & 1.5 & 693/693 & 0/0 & 115.30 & 2.44 & 20.31 & 116.48 & 0 & 0.00\\
27 & SGLang & 1.5 & 693/693 & 0/0 & 112.98 & 4.99 & 11.39 & 113.00 & 0 & 0.00\\
\bottomrule
\end{tabular}
\caption{All 27 starts in frozen order. $\lambda$ is nominal sessions/min; Done/plan, failed/unattempted (F/U) and drain use the complete run. Other metrics use the fixed 900-second measurement window or its eligibility cohort, including later completions. TTFT is p95; TPOT is median request-mean TPOT. Goodput is tokens/s credited at completion; Active counts client sessions at window end, including tool waits. Missing values remain dashes. An asterisk after the slot marks an unmet joint latency target. Raw Source Data retain unrounded values, cohort observability, SLO flags and actual session counts.}
\label{tab:openloop-starts}
\end{table}
\begin{table}[!htb]
\centering\footnotesize
\setlength{\tabcolsep}{3pt}
\begin{tabular}{lrrrrrrr}
\toprule
Engine & $\lambda$ & Complete & SLO & tokens/s & TTFT p95 (s) & Goodput & Active slope\\
\midrule
GenNova & 0.5 & 3/3 & 3/3 & \shortstack[r]{$53.69$\\$[53.69, 53.69]$} & \shortstack[r]{$1.18$\\$[0.95, 1.28]$} & \shortstack[r]{$53.69$\\$[53.69, 53.69]$} & \shortstack[r]{$0.06$\\$[0.06, 0.06]$}\\
GenNova & 1.5 & 3/3 & 3/3 & \shortstack[r]{$111.58$\\$[111.58, 111.62]$} & \shortstack[r]{$1.56$\\$[1.35, 1.74]$} & \shortstack[r]{$111.63$\\$[111.58, 111.87]$} & \shortstack[r]{$-0.19$\\$[-0.20, -0.19]$}\\
GenNova & 4.5 & 3/3 & 3/3 & \shortstack[r]{$303.93$\\$[303.59, 305.35]$} & \shortstack[r]{$3.88$\\$[3.84, 4.29]$} & \shortstack[r]{$314.04$\\$[307.93, 315.34]$} & \shortstack[r]{$-0.37$\\$[-0.39, -0.33]$}\\
vLLM & 0.5 & 3/3 & 3/3 & \shortstack[r]{$52.64$\\$[52.34, 53.00]$} & \shortstack[r]{$1.72$\\$[1.63, 1.98]$} & \shortstack[r]{$46.34$\\$[46.34, 46.34]$} & \shortstack[r]{$0.09$\\$[0.09, 0.11]$}\\
vLLM & 1.5 & 3/3 & 3/3 & \shortstack[r]{$115.81$\\$[115.30, 116.05]$} & \shortstack[r]{$2.55$\\$[2.44, 2.71]$} & \shortstack[r]{$117.18$\\$[116.48, 123.83]$} & \shortstack[r]{$-0.49$\\$[-0.49, -0.42]$}\\
vLLM & 4.5 & 3/3 & 3/3 & \shortstack[r]{$249.49$\\$[239.75, 250.09]$} & \shortstack[r]{$8.86$\\$[7.85, 9.83]$} & \shortstack[r]{$220.79$\\$[206.69, 224.25]$} & \shortstack[r]{$1.14$\\$[1.11, 1.35]$}\\
SGLang & 0.5 & 3/3 & 3/3 & \shortstack[r]{$53.69$\\$[53.69, 53.69]$} & \shortstack[r]{$1.45$\\$[1.45, 1.60]$} & \shortstack[r]{$53.69$\\$[53.59, 53.69]$} & \shortstack[r]{$0.06$\\$[0.06, 0.06]$}\\
SGLang & 1.5 & 3/3 & 3/3 & \shortstack[r]{$113.49$\\$[112.98, 113.57]$} & \shortstack[r]{$5.32$\\$[4.99, 8.45]$} & \shortstack[r]{$106.60$\\$[105.01, 113.00]$} & \shortstack[r]{$-0.37$\\$[-0.45, -0.35]$}\\
SGLang & 4.5 & 0/3 & 0/3 & \shortstack[r]{$111.57$\\$[110.18, 113.67]$} & \shortstack[r]{$85.47$\\$[76.50, 97.63]$} & \shortstack[r]{$7.12$\\$[7.12, 7.12]$} & \shortstack[r]{$3.00$\\$[2.96, 3.02]$}\\
\bottomrule
\end{tabular}
\caption{All three planned starts per engine--rate cell. Complete and SLO count starts, not requests. Continuous summaries are medians [minimum, maximum] of observed starts. Active slope is client sessions/min from descriptive within-service minute trends; it does not by itself establish queue stability. No confidence interval is inferred from the three starts. Numerical and effective cache capacities differ across engine profiles.}
\label{tab:openloop-cells}
\end{table}

\FloatBarrier
\section*{Supplementary Note 31: Restoration diagnostics and runtime checks}\addcontentsline{toc}{section}{Supplementary Note 31: Restoration diagnostics and runtime checks}
\label{sec:later-bounded-diagnostics}
\paragraph{Fixed vLLM short-target limit and exit correction.}
A separate 24-request diagnostic retains the fixed vLLM 0.23.0, MTP and 2,048-token block policy. The short history grows from 2,305 to 2,465 and 2,625 input tokens. Request-linked scheduler records show no complete recurrent checkpoint for this history: the initial store has group sizes $[1,0,0,0]$, and restoration finds zero resident and zero host-prefix tokens. The 2,625-token restore prompt is recomputed in full during prefill, with no verified H2D. The longer history produces a checkpoint at 6,144 tokens and restores 101,892,096 bytes on each TP rank, with earlier completed D2H coverage and matching sampled payloads. All 24 request streams, echoed inputs, output budgets and dependent histories pass. The original two-target restoration criterion remains unmet because the fixed checkpoint policy cannot restore this short history. This trace establishes recomputation in this configuration, rather than inferring recomputation from every missing H2D observation.

The external diagnostic connector allows up to 60 seconds for worker drain before delegating signal escalation to the original executor. In this finite run, both workers finish teardown and exit with code zero, without executor escalation, residual owned processes or increased OOM counts. The earlier cancelled registration, original failed restoration audit and shutdown failures remain. This exit correction is distinct from the adapters in r8 and the prospectively frozen open-arrival comparison; their recorded worker escalations are retained. Synchronized diagnostic timing is excluded from performance results.

\paragraph{SGLang restoration under a revised pressure protocol.}
A separately registered diagnostic retains SGLang 0.5.22, its numerical path and host budget, while changing each of the sixteen pressure prompts from 8,193 tokens to the first 3,073 of the original token IDs. It preserves the two target histories, cold reference isolation and 24-request structure. The aligned pressure demand falls from 131,072 to 49,152 attention-token writes. The original host-pressure audit records that the longer pressure overwrote both targets' host attention copies; the revised protocol is a new input cohort and does not convert that earlier failure into a pass.

All 24 revised requests complete. Request IDs and salt hashes reach the actual cache keys. The two restore prompts contain 2,625 and 8,513 input tokens: each has zero device-prefix tokens, host attention prefixes of 2,432 and 8,320 tokens, respectively, and one host recurrent-state hit. Matching-node load-back succeeds on both ranks. The two targets have 61,308,928 and 127,631,360 verified H2D payload bytes per rank, respectively, with three completed attention/recurrent samples per target and prior-store coverage. Peak observed host backing is 8,012,112,117 bytes per rank. Client and server exit with code zero, without forced stop, residual processes or an increased OOM count. These are sampled finite restores under a 16k-context diagnostic profile. They neither qualify the different full-trace host-cache profiles nor measure restoration efficiency, full-task quality or sustainable arrivals.

\paragraph{Later development implementation.}
A later development revision restores the CS-off control for ordinary TP execution: the next submitted round waits for the final receipt of every participating rank while ingress, partial progress and shutdown continue. An independent rank-owner/DP configuration rejects CS-off. On the tested development source, CS-on and CS-off each complete 26 requests and 208 output tokens, with all 26 input/output pairs equal. Each arm records 25 device evictions and 612,204,544 logical-owner load bytes; these logical counters are not a rank-level physical-copy audit. Twenty-two guarded State-commit checks cover rows 1, 2 and 200 using eager/graph paths and a CPU reference. Of three model starts, the first fails a checkpoint-path containment check before requests, retaining 52 registered but unattempted requests; the two corrected-path starts use the same model bytes and complete. This later revision differs from the frozen implementations used for performance and full-task quality; the finite fixture does not extend those results to it. It supplies neither an independent full-model answer oracle nor a performance, long-stability, CUDA/Hygon or production qualification.

Numerical Source Data keep these diagnostic and development records separate from all 27 formal arrival starts. Archived streams and transfer samples have been checked against their registered input and source identities.